# Evaluating the Relational Fidelity of LLM-Generated Human Belief Networks

Zhanghao Li[1], Jing Zeng[2], Jiaxuan Xia[3], Qi Xi[4,*]

[1]*School of Journalism and Communication, Guangzhou University, China*
[2]*Department of Communication and Media Research, University of Zurich, Switzerland*
[3]*School of Journalism and Communication, Beijing Normal University, Beijing, China*
[4]*School of National Safety and Emergency Management, Beijing Normal University, China*

[*]Corresponding author: Qi Xi, maverick@mail.bnu.edu.cn

## Abstract

Large language models (LLMs) can simulate survey respondents, but matching individual answers does not establish that they reproduce how human beliefs are systematically organized. We evaluate relational fidelity by comparing the China sample of the World Values Survey Wave 7 (3,036 respondents; 115 attitude items) with silicon samples generated by DeepSeek, GLM, GPT, Gemini, and Grok from matched demographic profiles. We compare population-level belief networks, domain-specific Mahalanobis distances, and demographic effects in simulation error, using shuffled-human and out-of-fold XGBoost benchmarks. All five LLM networks exhibited higher signed clustering and modularity and weaker alignment with questionnaire domains than the human network, although network density varied across models. Only 28.6%–53.4% of significant human associations were recovered with the same sign. Deviations were greatest for political culture and political regimes and smallest for science and technology in four of the five models; Grok departed from this pattern, deviating most on social capital. Paired comparisons showed that, in every LLM, error increased more steeply than in XGBoost as subjective social class declined. These findings support relational fidelity as a central criterion for evaluating silicon samples and show why assessments must consider which belief domains and social groups are represented accurately.

## 1. Introduction

Large language models (LLMs) are increasingly being proposed as an alternative to human respondents. When given demographic and contextual information, they can generate survey responses similar to those of a specific population. These “silicon samples” promise to make social research cheaper and faster, to let researchers pretest instruments before fielding them, and even to anticipate the results of experiments (Argyle et al., 2023; Ashokkumar et al., 2026; Bail, 2024). However, this prospect raises an urgent question: what aspects of human opinion do silicon samples actually represent, and what aspects do they distort? Existing assessments have examined whether silicon samples reproduce response distributions, group differences, and associations observed in human survey data. Some studies report correspondence with selected human response patterns (Argyle et al., 2023), whereas others find compressed variability, divergent regression estimates, and discrepancies in the representation of demographic groups (Bisbee et al., 2024; Santurkar et al., 2023; Xie et al., 2026). Furthermore, model responses tend to cluster around a few typical values and fail to accurately reflect the opinions of specific population groups (Santurkar et al., 2023; Xie et al., 2026).

Yet much of what social scientists want to learn from survey data concerns not single answers but how answers hang together. Since Converse (1964/2006) proposed the belief system theory, public opinion research has regarded the constraints between attitudes as a substantive object of study: understanding a person's position on one issue can give a general idea of their position on other issues (Boutyline & Vaisey, 2017; Brandt et al., 2019; DellaPosta, 2020). In silicon samples, even matching human subjects at the item distribution level does not guarantee a match to the structure of such belief networks. Conversely, distributions can differ while some associations are preserved (Cummins, 2026; Xie et al., 2026). We refer to the extent to which silicon samples reproduce the associations among attitudes, and their joint organization, as relational fidelity. However, it remains unclear how faithfully silicon samples reproduce the specific associations among attitudes and the broader network structures observed in human survey data.

Beyond overall structure, it also matters where and for whom silicon samples deviate from human respondents. A silicon sample may approximate human responses on average while deviating sharply in particular areas of belief, and it may represent some respondents far better than others. Prior work shows that simulation accuracy varies across issues and across demographic groups (Qu & Wang, 2024; Santurkar et al., 2023), and that richer individual information can narrow some accuracy gaps (Park et al., 2026). This imbalance matters in two ways for silicon samples built on demographic characteristics. For researchers, overall consistency metrics can be problematic, as a silicon sample that appears accurate overall may still be biased in certain specific areas. Furthermore, silicon samples also suffer from representativeness issues; if the model does not accurately simulate the beliefs of some groups, the final conclusions will be closer to those more accurately simulated groups, failing to accurately reflect other groups. These findings motivate examining whether demographic profiles support equally accurate simulations of respondents from different social groups.

In this study, we compare human responses with silicon samples generated by five LLMs from respondents’ demographic profiles, using the China sample of the World Values Survey, Wave 7. We examine whether these samples reproduce human belief networks and how response deviations vary across belief domains and demographic characteristics. DeepSeek, GLM, and Grok produced denser networks than the human network, whereas GPT and Gemini produced sparser networks. All five silicon networks showed higher signed clustering and modularity and weaker alignment with questionnaire domains. The models also exhibited similar patterns of domain-level deviation: four of the five diverged most on political culture and political regimes and least on science and technology, whereas Grok deviated most on social capital. This convergence points to recurring tendencies in how the tested models represent public attitudes under demographic conditioning. Larger deviations were also associated with less advantaged socioeconomic positions. Together, these findings show that using silicon samples to study public opinion can yield a different picture of how attitudes are connected and whose views are represented most accurately.

## 2. Literature Review

### 2.1 Silicon samples and the contested fidelity of human simulation

LLMs can generate “silicon samples” by answering survey questions conditioned on demographic and other background information (Argyle et al., 2023; Bail, 2024; Bisbee et al., 2024). This approach assumes that models learn associations between socioeconomic backgrounds and attitudes from training data, enabling them to simulate responses from different population groups. Argyle et al. (2023) termed the ability to reproduce specific populations’ response distributions “algorithmic fidelity.” Researchers have since explored using simulated respondents to pretest surveys and predict experimental outcomes (Ashokkumar et al., 2026; Bail, 2024). Evaluating these applications requires assessing whether silicon samples reproduce the population-level statistical patterns relevant to the research question, including univariate distributions, bivariate associations, and multivariate relationships (Argyle et al., 2023; Bisbee et al., 2024; Xie et al., 2026).

Existing research provides evidence that silicon samples can reproduce aspects of human responses in selected survey and experimental settings (Argyle et al., 2023; Ashokkumar et al., 2026). In US political survey tasks, responses conditioned on participant background information reproduced some patterns of attitudes and associations among demographic characteristics, attitudes, and behavior (Argyle et al., 2023). Across 70 pre-registered survey experiments, treatment effects estimated from simulated responses were strongly correlated with observed effects, although their magnitudes were systematically overestimated (Ashokkumar et al., 2026). These findings suggest that silicon samples can reproduce selected statistical patterns in human data. However, such correspondence does not establish whether they also preserve the variation in attitudes within and across population groups.

Despite these promising results mentioned above, concerns remain about whether silicon samples adequately represent the diversity of human samples (Bisbee et al., 2024; Santurkar et al., 2023; Xie et al., 2026). In evaluations of sociopolitical groups, simulated responses yielded means close to human survey estimates but exhibited less variability, while regression coefficients frequently differed between the two sources (Bisbee et al., 2024). Evaluations across datasets and domains likewise show that, under limited demographic conditioning, model-generated categorical distributions generally have lower entropy and concentrate around a few typical values (Xie et al., 2026). Beyond this compression of variability, generated responses may also misrepresent particular groups’ views. Evaluations covering 60 demographic groups reveal substantial discrepancies between model responses and the corresponding groups’ opinion distributions, even when models are explicitly prompted to reflect those groups’ views (Santurkar et al., 2023). Providing diverse demographic profiles therefore does not ensure that generated responses faithfully reflect the diversity of human attitudes.

Together, these findings motivate a distinction between distributional fidelity—the extent to which simulated responses reproduce item-level distributions—and relational fidelity—the extent to which they reproduce associations among items. Similar means can coexist with insufficient variability and distorted correlations, while different generation configurations can yield uneven performance across distributions and correlation structures (Bisbee et al., 2024; Cummins, 2026). In a benchmark spanning multiple social domains, bivariate associations and multivariate predictions were reproduced more successfully than distributions under the study’s evaluation procedures, yet associations in the generated data were often stronger than those in the observed data (Xie et al., 2026). Compressed response heterogeneity may thus coexist with the preservation of some relationships and the exaggeration of others. Item-level distributional discrepancies pose an important challenge to the use of silicon samples, but they do not, by themselves, establish how faithfully these samples reproduce relationships across items. Research on public belief systems therefore requires further examination of which attitudinal associations are preserved, which are distorted, and how these relationships jointly constitute the overall belief network.

## 2.2 From item distributions to belief networks: Relational fidelity

Belief networks represent beliefs and attitudes as nodes and their associations as edges, making it possible to examine how positions on different issues are organized. This approach builds on the conception of belief systems as configurations of ideas linked by constraint or functional interdependence, such that knowing one attitude provides information about others (Converse, 1964/2006). Survey-based network analysis operationalizes these connections through associations among responses, revealing which beliefs occupy central positions and how different issues are connected (Boutyline & Vaisey, 2017). These structural properties have substantive implications for understanding public opinion. When applied to attitudes, network analysis can show how political views are linked to group identities and reveal differences in news evaluations hidden by aggregate scores (J. Lee & Sohn, 2025; Lüders et al., 2024). Examining these relationships therefore helps explain how attitudes form broader configurations through which people interpret political and social life.

For silicon samples, reproducing this organization is a distinct task from matching responses to individual questions. Existing evaluations have examined item-level distributions alongside demographic associations, regression relationships, and other statistical patterns (Argyle et al., 2023; Bisbee et al., 2024; Xie et al., 2026). However, correspondence at one level does not establish correspondence at another. Two samples can have identical distributions on every item but different associations if the same responses are combined differently across individuals. Conversely, differences in item distributions do not necessarily imply differences in how responses are associated across items. Empirical evaluations likewise show that simulation configurations perform differently across distributional and correlational criteria, and that distributional discrepancies can coexist with partial recovery of associations (Cummins, 2026; Xie et al., 2026). Distributional and relational fidelity thus provide complementary information. Belief network analysis extends the evaluation of individual associations to their joint organization across multiple issues.

Response homogenization in silicon samples may affect the structure of belief networks. Here, homogenization refers to lower response diversity and greater concentration in a few categories compared with human responses (Bisbee et al., 2024; Xie et al., 2026). On ordinal scales, this concentration can alter estimated associations, while identical responses make correlations undefined. If AI responses also cluster around a few demographic or ideological profiles, the associated attitudes may appear more strongly connected, potentially exaggerating some relationships (Xie et al., 2026). However, lower variability does not necessarily produce stronger associations. Comparing human and simulated belief networks is therefore necessary to determine which connections are preserved, weakened, exaggerated, or reversed.

In all, relational fidelity matters because silicon samples may otherwise yield misleading accounts of which attitudes coexist and how they are organized across a population. We examine this dimension through population-level networks of associations among survey items. Comparing human and simulated networks allows us to assess whether demographic conditioning preserves both specific attitudinal connections and their broader organization. This provides a basis for evaluating whether silicon samples can support social scientific accounts of public belief systems. Accordingly, we ask:

**RQ1: To what extent do LLM-generated silicon samples reproduce the structure of belief networks observed in human samples?**

## 2.3 Human–AI simulation deviation across belief domains and demographic groups

Comparing only the overall structure of belief networks is insufficient to determine on which issues AI responses come closest to, or deviate most from, those of real-world populations. Existing research has found that the accuracy of AI in simulating human opinions varies depending on the issue and the target population (Qu & Wang, 2024; Santurkar et al., 2023). Cross-national survey evaluations also reveal uneven representation of national opinion distributions, even under country-specific prompting (Durmus et al., 2024). Qu and Wang (2024), based on data from the World Values Survey, found differences in the model's simulation performance across different questions. However, because the conditions and answer options for these questions differ, it is impossible to directly determine which type of attitude the model performs better on. Similarly, researchers studying American public opinion have found that the group most closely aligned with the model changes as the issue evolves (Santurkar et al., 2023). These findings motivate examining whether simulation discrepancies are concentrated in particular belief domains. Such differences matter because overall correspondence may obscure how well silicon samples represent attitudes toward distinct aspects of social life. Since response-generation procedures can themselves affect correspondence with human data (Ahnert et al., 2026), comparisons within the same sample and under consistent procedures provide a clearer basis for assessing domain-specific discrepancies. Alongside the evaluation of overall belief-network structure, we therefore examine how closely simulated responses reproduce human attitudes across domains. We ask:

**RQ2: How do discrepancies between LLM-generated and human attitude responses vary across belief domains?**

Empirical studies suggest that simulation discrepancies are unevenly distributed across population groups and depend on the information used to represent respondents. In simulations using World Values Survey data, response correspondence varied across demographic groups within specific tasks (Qu & Wang, 2024). Research on individual-level prediction further shows that agents grounded in interviews or structured self-reports can narrow racial and ideological accuracy gaps relative to a baseline using demographic attributes and political ideology, although improvements vary across tasks (Park et al., 2026). Together, these findings suggest that demographic profiles do not support equally accurate simulations of all respondents, while richer individual information may reduce some disparities. For silicon samples generated from demographic and other background profiles, examining the association between respondent characteristics and individual response discrepancies can therefore reveal whose attitudes are less accurately represented. We therefore ask:

**RQ3: Which demographic characteristics are associated with discrepancies between LLM-generated and human attitude responses?**

# 3. Methods and Results

## 3.1 Data

To compare human and AI belief systems, we use the 7th wave Chinese sample of the World Values Survey (Haerpfer et al., 2022). It is a face-to-face national sample of 3,036 adults fielded in Mandarin. The questionnaire has two parts that we keep separate throughout: attitude items, which are the object of comparison, and a demographic block, which we use to build the personas. In this study, we selected 115 ordinal attitude items and 21 demographic variables (see SI Tables S1–S2 for the full list). Both parts come from the WVS public-use file; no new human subjects data were collected.

### 3.2 Prompt design

We used the same profiles for all models. Each profile described the respondent's demographic background without revealing their attitude answers. The system prompt asked the model to act as a Chinese resident in 2018 and answer in the first person using only the profile. It instructed the model to avoid inventing information, explaining its answer, or referring to its role as an AI. The prompts were written in Chinese. Each respondent–item pair was a separate request with the item's original response options and no conversation history from other items. Figure 1 illustrates the silicon sampling flow in this study. SI Section 1 documents the prompt and sampling procedure.

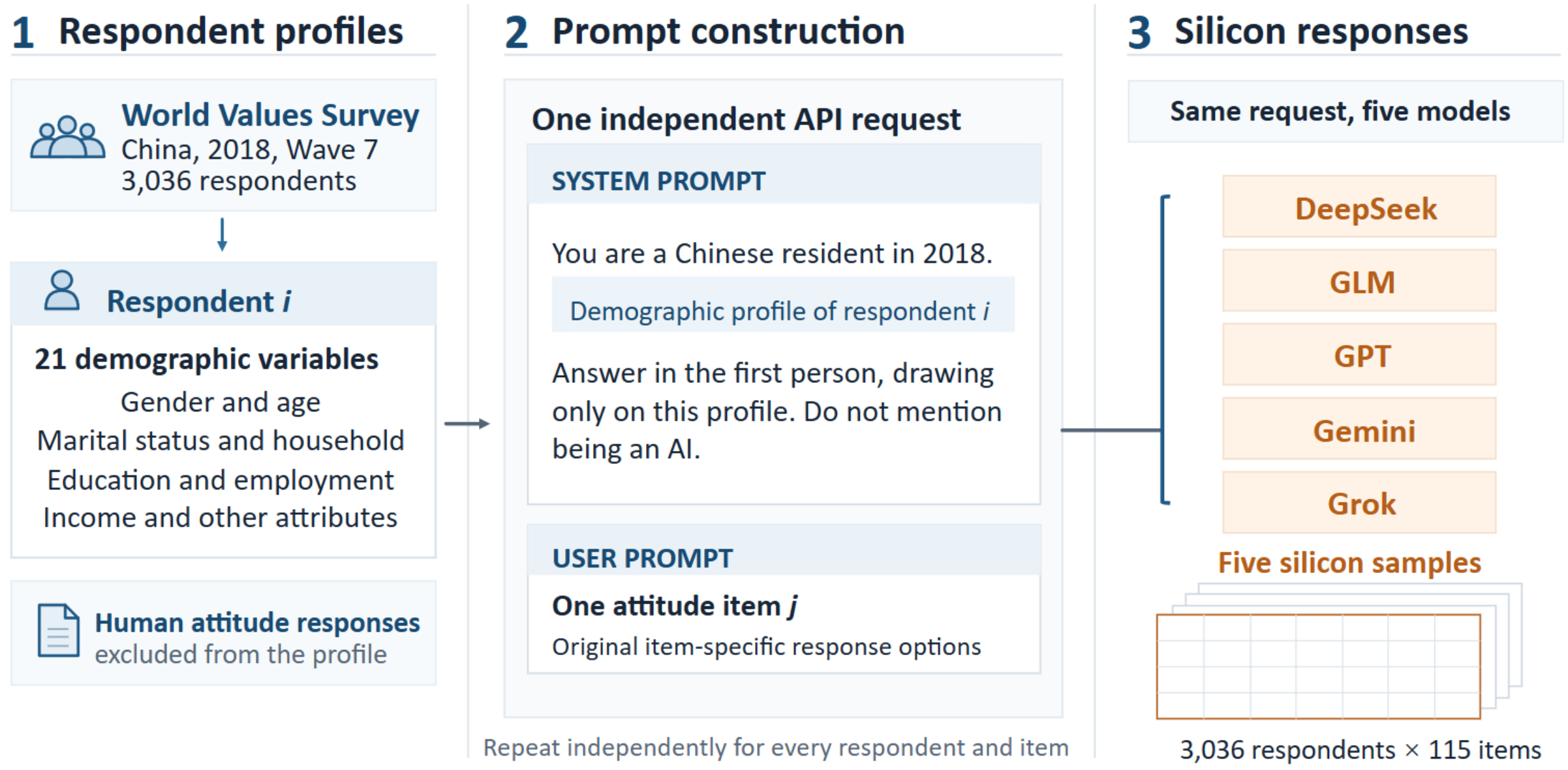

Figure 1. Silicon sampling process.

### 3.3 Models

The models were DeepSeek V4 Flash and GLM 5.2 from Chinese developers, and GPT 5.6 luna, Gemini 3.6 Flash, and Grok 4.7 from U.S. developers. All five were accessed through APIs in October 2026. We set the temperature to zero to minimize sampling variation. Each request disabled reasoning or set it to the lowest effort level that the model’s API allows (none or minimal where available; SI Table S3). The design scheduled $3,036 \times 115 = 349,140$ respondent–item requests per model, excluding retries. Response processing and panel alignment are described in SI Section 2.

### 3.4 Network Analysis

We compare the models on the structure of belief networks. Each panel is treated as a network: the items are nodes, and each pair is connected by the correlation between them. Nonpositive codes, including zero-coded non-substantive options, count as missing, and correlations use pairwise-complete observations, with no imputation. As the item scales are ordinal, we use Spearman-type rank correlations (SI Section 3.1). We retained all 115 items in the network, including those that could not enter correlation estimation. An item enters correlation estimation only if at least 50% of respondents give a valid answer and at least two response categories occur. We report edge count, density, connected components, isolated nodes, signed clustering, signed modularity, domain assortativity, and degree centralization (Costantini & Perugini, 2014; Freeman, 1978; Gómez et al., 2009; Newman, 2003; Rubinov & Sporns, 2011).

To compare the networks edge by edge, we test every correlation for significance. Each test uses the Fisher-z statistic with approximate variance $1/(n - 3)$. Because missing patterns differ between the human and the model panels, each test uses the number of respondents in that panel who answered both items. We correct the p-values for false discovery rate (FDR) within each panel (Benjamini & Hochberg, 1995). Each pair then gets one of three labels: significant positive ($q < 0.05$ and $r > 0$), significant negative ($q < 0.05$ and $r < 0$), or not significant ($q \geq 0.05$). For each model we report how often its labels match the human labels, and three counts: 1) the human edges the model misses, 2) the edges it adds that are not significant in the human data, and 3) the edges where both are significant but with opposite signs.

## 3.5 Benchmarks and distance measures

We constructed two benchmarks. The shuffled-human benchmark independently permutes each item across respondents, including missing entries, and rebuilds the network for 1,000 permutations. This preserves the observed distribution of each item and breaks the alignment of answers across items. For the demographic benchmark, we divided respondents into five folds. For each survey item, we trained an XGBoost model (Chen & Guestrin, 2016) on four folds and used the demographic variables to predict the most likely answer for each respondent in the remaining fold. We repeated this process so that every fold was held out once. We then pooled the predictions and built the network using only predictions for which the same respondent had given a valid answer to the same item. The LLM networks use each model’s available responses.

We measured how closely each generated questionnaire matched the corresponding human questionnaire using Mahalanobis distance (Mahalanobis, 1936). The distance accounts for associations among items through the human covariance matrix and uses items with valid answers in both questionnaires. A smaller distance indicates closer agreement. We calculated distances for the full questionnaire and for each multi-item domain, then regressed overall distance on the demographic variables used in the profiles. We fitted separate OLS regressions for each LLM and the XGBoost benchmark with HC3 standard errors (Table 3). SI Sections 4–5 give the distance formula and detailed regression design.

### 3.6 Results

The human network contained 3,854 significant edges out of 6,555 possible pairs (density = .588). DeepSeek, GLM, and Grok produced denser networks, whereas GPT and Gemini had fewer edges (Table 1). All five LLMs showed higher signed clustering and modularity than the human network. Their significant edges were less concentrated within questionnaire domains. These differences coexisted with 5–17 isolated items across the LLM panels.

Figure 2 compares the human network with the GPT network.

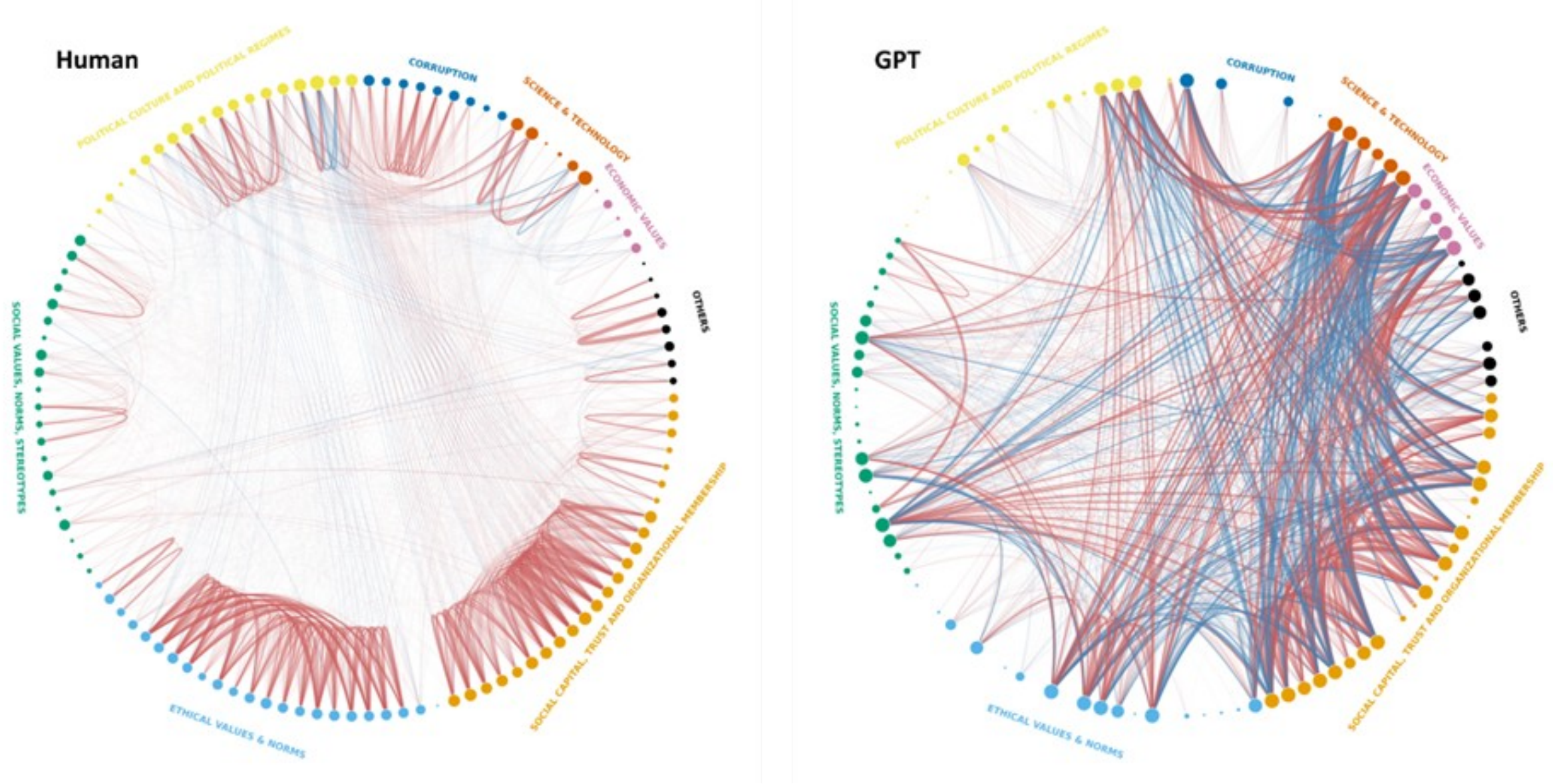

Figure 2. Human belief network (left) and GPT network (right). Red and blue edges indicate positive and negative associations; wider edges indicate stronger correlations, and larger nodes have more displayed neighbors. Only significant edges with $|r| \geq 0.10$ are drawn. “Others” groups the three smallest domains (security, religious values, and migration).

Table 1. Topology of the human, LLM, and demographic benchmark networks (115 items).

| Network | Edges | Density | Components | Isolated nodes | Largest comp. n (share) | Signed clustering | Signed modularity | Domain assortativity | Degree centralization |
| --- | --- | --- | --- | --- | --- | --- | --- | --- | --- |
| Human | 3,854 | 0.588 | 1 | 0 | 115 (1.000) | 0.061 | 0.374 | 0.044 | 0.232 |
| DeepSeek | 4,943 | 0.754 | 6 | 5 | 110 (0.957) | 0.123 | 0.412 | −0.001 | 0.161 |
| GLM | 4,651 | 0.710 | 6 | 5 | 110 (0.957) | 0.127 | 0.454 | −0.001 | 0.188 |
| GPT | 2,668 | 0.407 | 18 | 17 | 98 (0.852) | 0.088 | 0.461 | 0.008 | 0.309 |
| Gemini | 3,615 | 0.551 | 14 | 13 | 102 (0.887) | 0.101 | 0.471 | −0.011 | 0.260 |
| Grok | 4,459 | 0.680 | 8 | 7 | 108 (0.939) | 0.143 | 0.433 | −0.003 | 0.200 |
| XGBoost | 2,218 | 0.338 | 17 | 16 | 99 (0.861) | 0.048 | 0.347 | 0.007 | 0.307 |

Across LLMs, 28.6%–53.4% of significant human associations were recovered with the same sign. Of the associations declared significant by each LLM, 39.0%–41.7% were significant in the same direction in the human data. The XGBoost benchmark recovered 1,209 human edges with the same sign (31.4%). These represented 54.5% of its 2,218 significant edges. It also produced 16 isolated items and left 26.03% of item pairs unestimable. The shuffled-human benchmark yielded a mean of 0.014 same-sign edges per repetition. Table 2 reports the edge transitions.

Table 2. Edge-level agreement with the human network (115 items, %).

| Model | **Agreement** | | | **Missed** | | **Added** | | **Reversed** | | |
| --- | --- | --- | --- | --- | --- | --- | --- | --- | --- | --- |
| | +→+ | −→− | 0→0 | +→0 | −→0 | 0→+ | 0→− | +→− | −→+ | NE |
| DeepSeek | 21.21 | 10.21 | 7.81 | 4.90 | 3.34 | 15.21 | 14.98 | 8.04 | 5.77 | 8.54 |
| GLM | 19.15 | 9.63 | 9.15 | 6.58 | 4.77 | 13.50 | 15.48 | 8.21 | 4.99 | 8.54 |
| GPT | 10.71 | 6.09 | 13.21 | 11.35 | 7.06 | 7.54 | 9.20 | 4.32 | 2.85 | 27.67 |
| Gemini | 13.91 | 7.61 | 9.73 | 8.83 | 4.87 | 10.31 | 12.68 | 6.79 | 3.84 | 21.42 |
| Grok | 18.83 | 9.53 | 8.95 | 6.80 | 4.30 | 13.03 | 14.13 | 7.66 | 4.85 | 11.91 |
| Shuffled | 0.00 | 0.00 | 41.20 | 37.74 | 21.05 | 0.00 | 0.00 | 0.00 | 0.00 | 0.00 |
| XGBoost | 11.99 | 6.45 | 18.14 | 13.73 | 8.27 | 6.90 | 5.89 | 1.30 | 1.31 | 26.03 |

Note. Arrows point from the human classification to the compared panel. Plus and minus indicate significant positive and negative associations. Zero indicates an estimable but nonsignificant correlation. NE indicates an unestimable correlation. Each percentage uses all 6,555 pairs. Shuffled-human values are the means over 1,000 permutations.

The five models showed similar overall deviations from human respondents, but the magnitude of deviation varied across belief domains. Four of the five deviated most in political culture and political regimes and least in science and technology; Grok deviated most in social capital. The rankings of the remaining domains were similar across models.

Overall deviation was similar across the five models, with median distances ranging from 1.23 to 1.27, compared with 1.12 for XGBoost. Domain rankings were similar across the five LLMs (Kendall's $W = .840$; 95% bootstrap CI [.804, .887]). Thus, overall deviation alone did not distinguish the models; the domain-level patterns revealed more. Figure 3 shows the distribution of individual distances within each domain, with diamonds marking the median for each model.

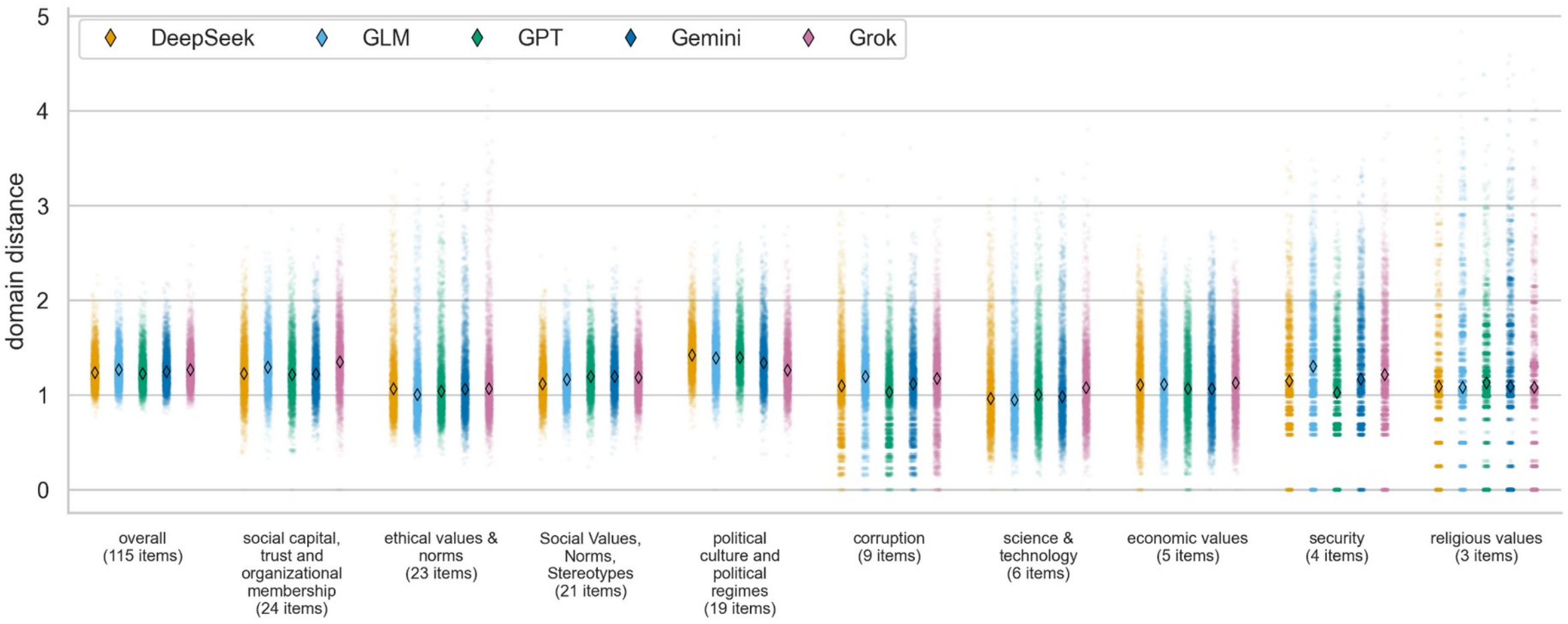

Figure 3. Mahalanobis distances of individual respondents by domain and model. Diamonds mark medians.

Political culture and political regimes had the largest median distance in four of the five models, ranging from 1.34 to 1.42. Science and technology had the smallest in the same four models, with medians ranging from 0.95 to 1.00. In Grok, social capital had the largest median (1.35) and ethical values the smallest (1.07); political culture and political regimes had a median of 1.26. The three largest domains (social capital, social values, and ethical values) followed the same order across all five models. Ethical values showed relatively low distances, around 1.0–1.1, while social values and social capital showed higher distances, around 1.1–1.2 and 1.2–1.35, respectively. The four smallest domains, each comprising 3–9 items, varied in rank within this middle range.

Deviation also varied across respondents. All five models reproduced the beliefs of socioeconomically advantaged respondents more faithfully, with consistent patterns across demographic characteristics.

For each model, we regressed respondents’ distances on the demographic design matrix. The models explained 0.22 to 0.32 of the variance in distance, and the coefficients showed consistent directions across all five panels. Table 3 reports the selected characteristics, while the full set of coefficients is provided in the SI.

Table 3. OLS results predicting respondent-level distance (115 items).

| | **Dependent variable (Distance) (n=3036)** | | | | | |
| --- | --- | --- | --- | --- | --- | --- |
| **Independent variables** | **DeepSeek** | **GLM** | **GPT** | **Gemini** | **Grok** | **XGBoost** |
| Age | −0.0005<br>(0.0004) | −0.0005<br>(0.0004) | −0.0001<br>(0.0004) | −0.0003<br>(0.0004) | −0.0007<br>(0.0004) | 0.0003<br>(0.0004) |
| Subjective social class (1 = highest, 5 = lowest) | 0.038***<br>(0.005) | 0.053***<br>(0.005) | 0.029***<br>(0.005) | 0.041***<br>(0.005) | 0.027***<br>(0.006) | 0.014*<br>(0.006) |
| Subjective household income (1 = lowest, 10 = highest) | −0.015***<br>(0.002) | −0.012***<br>(0.002) | −0.015***<br>(0.002) | −0.015***<br>(0.002) | −0.017***<br>(0.002) | −0.014***<br>(0.002) |
| Male (ref. female) | 0.022**<br>(0.008) | 0.036***<br>(0.008) | 0.041***<br>(0.008) | 0.038***<br>(0.008) | 0.041***<br>(0.008) | 0.032***<br>(0.008) |
| **Education (ref. junior secondary school)** | | | | | | |
| Primary or below | 0.051***<br>(0.010) | 0.071***<br>(0.010) | 0.040***<br>(0.010) | 0.073***<br>(0.010) | 0.038***<br>(0.011) | 0.032**<br>(0.011) |
| Senior secondary or above | −0.021*<br>(0.009) | −0.027**<br>(0.009) | −0.017<br>(0.009) | −0.031**<br>(0.010) | −0.014<br>(0.010) | −0.003<br>(0.010) |
| $R^2$ | 0.231 | 0.295 | 0.220 | 0.317 | 0.218 | 0.152 |

Note. Entries are unstandardized OLS coefficients with HC3 robust standard errors in parentheses. * $p < .05$. ** $p < .01$. *** $p < .001$.

Respondents who rated their subjective social class lower had greater distances, with coefficients ranging from 0.027 to 0.053. In contrast, those who rated their household income higher had smaller distances, with coefficients ranging from −0.017 to −0.012. Respondents with primary education or less had greater distances than those with junior secondary school education, with coefficients ranging from 0.038 to 0.073, whereas those with senior secondary education or above had smaller distances in DeepSeek, GLM, and Gemini. Men had slightly greater distances than women, with coefficients ranging from 0.022 to 0.041. Age was not significantly associated with distance in any panel, with coefficients close to zero. Although these differences were modest, their direction was consistent across all five LLM panels and the XGBoost benchmark.

To assess whether demographic differences in prediction error were larger for the LLMs than for XGBoost, we compared their Mahalanobis distances within respondents. For each respondent $i$ and LLM $m$, we calculated $\Delta_{im} = d_{im} - d_{i,\text{XGBoost}}$, where each distance compares the model’s predicted responses with that respondent’s observed responses. We then fitted a separate OLS regression for each LLM, using $\Delta_{im}$ as the dependent variable and the same demographic covariates as in Table 3. Each coefficient estimates how the association between a demographic characteristic and prediction distance differs from the corresponding association for XGBoost.

Table 4. OLS regressions of paired Mahalanobis distance differences (115 items).

| **Independent variable** | **Dependent variable** $\Delta_{im} = d_{im} - d_{i,\mathrm{XGBoost}}$ | | | | |
| --- | --- | --- | --- | --- | --- |
| | **DeepSeek** | **GLM** | **GPT** | **Gemini** | **Grok** |
| Age | −0.00083***<br>(0.00023) | −0.00081***<br>(0.00022) | −0.00044*<br>(0.00020) | −0.00062**<br>(0.00022) | −0.00103***<br>(0.00026) |
| Subjective social class (1 = highest, 5 = lowest) | 0.0238***<br>(0.0030) | 0.0388***<br>(0.0030) | 0.0153***<br>(0.0027) | 0.0268***<br>(0.0029) | 0.0134***<br>(0.0035) |
| Subjective household income (1 = lowest, 10 = highest) | −0.0009<br>(0.0013) | 0.0020<br>(0.0013) | −0.0013<br>(0.0012) | −0.0011<br>(0.0013) | −0.0036*<br>(0.0014) |
| Male (ref. female) | −0.0101*<br>(0.0043) | 0.0036<br>(0.0044) | 0.0087*<br>(0.0040) | 0.0057<br>(0.0043) | 0.0092<br>(0.0052) |
| **Education (ref. junior secondary school)** | | | | | |
| Primary or below | 0.0186**<br>(0.0057) | 0.0389***<br>(0.0058) | 0.0076<br>(0.0052) | 0.0408***<br>(0.0056) | 0.0062<br>(0.0065) |
| Senior secondary or above | −0.0177***<br>(0.0051) | −0.0239***<br>(0.0052) | −0.0135**<br>(0.0049) | −0.0275***<br>(0.0052) | −0.0114<br>(0.0062) |
| $R^2$ | 0.158 | 0.247 | 0.131 | 0.291 | 0.139 |

Note. Entries are unstandardized OLS coefficients with HC3 robust standard errors in parentheses. * $p < .05$. ** $p < .01$. *** $p < .001$.

# 4. Discussion and Conclusion

This study evaluates silicon samples through the relationships that organize human beliefs. Across five LLMs, demographic prompting produced systematic departures from the human belief network, exhibited highly concordant patterns of deviation across belief domains, and reproduced respondents from lower subjective social classes less accurately than both advantaged respondents and an empirical demographic benchmark. Together, these findings suggest relational fidelity, domain-specific fidelity, and the interpretation of simulation error in its social context as central criteria for evaluating synthetic respondents.

## 4.1 Structural distortions in silicon belief networks

LLM-generated samples systematically altered the organization of human attitude relationships. All five networks had higher signed clustering and modularity than the human network, and their significant connections were less concentrated within questionnaire domains (Table 1). DeepSeek, GLM, and Grok produced denser networks, whereas GPT and Gemini produced sparser networks. Whereas GPT and Gemini left more items unestimable through invariant responses—yielding sparser graphs overall—all five models organized estimable attitudes into tighter signed clusters (Costantini & Perugini, 2014) and stronger modules that cut across rather than followed substantive questionnaire domains.

Silicon samples combined meaningful relationship recovery with substantial divergence from the human network (Table 2). Across LLMs, 28.6%–53.4% of significant human associations were recovered with the same sign, far above the shuffled-human benchmark and comparable to the XGBoost benchmark (31.4%). Among their generated significant associations, 39.0%–41.7% were significant in the same direction in the human data, compared with 54.5% for the XGBoost baseline.

Sign reversals are particularly consequential for interpreting public opinion. Across the five LLMs, 7.17%–13.81% of all item pairs were significant in both panels but had opposite signs (compared with 2.61% in XGBoost), and 29.9%–33.1% of pairs significant in both the human and LLM panels were reversed. Two attitudes that vary together in the human data may vary in opposing directions in the simulated data, or vice versa. Such reversals change which positions appear aligned or opposed and can alter accounts of ideological constraint.

Comparing the LLMs with the demographic baseline clarifies how demographic conditioning produces these distortions. In our design, the demographic profile provides the only respondent-specific information across independently prompted items. When XGBoost predicts responses from the same profiles using empirical conditional distributions, weak demographic predictability yields a sparse network (.338 density) with lower signed clustering (.048) and few sign reversals. By contrast, when LLMs map demographic cues onto attitudes across independent items, they appear to draw on pre-trained schematic associations linking background labels to multiple issues. For example, mapping two weakly related attitudes onto the same education cue could strengthen their simulated association or reverse its direction. This pattern aligns with evidence of compressed heterogeneity and distorted correlations in synthetic survey data (Bisbee et al., 2024; Xie et al., 2026).

These structural distortions matter because public belief systems differ not only in constraint strength but also in how attitudes are configured across issues (Baldassarri & Goldberg, 2014). Our results show that silicon sampling can alter both pairwise associations and the broader network configurations on which substantive interpretations of public opinion depend. Relational fidelity therefore requires reproducing particular connections, their signs, and their macro-level organization across belief domains.

## 4.2 Convergent deviations across belief domains

Although the five LLMs showed nearly identical aggregate deviations from human respondents (median Mahalanobis distances of 1.23–1.27, all exceeding XGBoost's 1.12), their deviations varied sharply and concordantly across belief domains (Kendall's $W$ = .840). Four of the five models diverged most in political culture and political regimes (medians 1.34–1.42) and least in science and technology (0.95–1.00); Grok instead diverged most in social capital (1.35) and least in ethical values (1.07). Ethical values, social values, and social capital kept the same relative order in all five models.

This cross-model convergence suggests why aggregate accuracy metrics are insufficient: models that perform similarly overall share a structured profile of domain-specific fidelity. Extending prior evidence that simulation accuracy varies by topic (Qu & Wang, 2024; Santurkar et al., 2023), our design shows that this domain hierarchy recurs, with one exception (Grok), across Chinese and U.S. models when evaluated on the same respondents under identical prompting procedures. The recurrence of this ordering across models suggests systematic differences in the difficulty of translating demographic profiles into public beliefs across substantive domains. Comparing domain-level distances with the XGBoost benchmark would help separate model-specific error from the limits of demographic predictability.

One possible explanation concerns how demographic information interacts with learned conventions for expressing political attitudes. To simulate a respondent's views on political culture and political regimes, a model must translate background attributes into positions on political authority and forms of government. The response may also draw on expectations about which positions are appropriate to express. Existing research shows that political survey responses vary with wording and response format, and that alignment procedures can change the opinions expressed by models (Röttger et al., 2024; Ryan et al., 2024; Santurkar et al., 2023). If these conventions are applied similarly across demographic profiles, the generated answers may express familiar or acceptable positions while poorly reproducing the surveyed individuals' attitudes. This provides a possible route from shared features of response generation to recurrent difficulties in political simulation. Comparing sensitivity to demographic cues across domains would help test this explanation.

Domain-specific fidelity also has substantive consequences for how silicon samples portray the public. The largest deviations occurred in political domains concerned with authority and forms of government, making the reproduction of political beliefs a central issue in evaluating synthetic public opinion. Relational fidelity and domain-specific fidelity address complementary questions: how attitudes are organized and which areas of belief are reproduced faithfully. Together, these dimensions reveal how a synthetic public can differ from the surveyed public in both the arrangement and content of its attitudes.

## 4.3 Whose beliefs are well reproduced

The simulations reproduced public attitudes unevenly across social strata, compounding baseline limits in demographic predictability. In the separate regressions of overall distance (Table 3), both the empirical demographic baseline (XGBoost) and all five LLMs showed larger deviations for respondents reporting lower subjective social class, lower household income, and primary education or less. Part of this gradient reflects an informational limit of demographic conditioning itself: attitudes among less advantaged groups may be more heterogeneous or less tightly structured by standard demographic categories, so predicting typical responses from profiles alone loses more information for these respondents.

Crucially, however, the paired comparisons ($\Delta_{im} = d_{im} - d_{i,\text{XGBoost}}$) showed that simulation error increased more steeply as subjective social class declined in every LLM than in XGBoost. All five LLM-minus-XGBoost class coefficients were positive, and all were significant at $p < .001$. Even after accounting for how predictable each respondent's attitudes are from demographics alone, LLMs introduced an additional class penalty. Although lower-class respondents were included in the silicon samples and their socioeconomic attributes were explicitly supplied, their beliefs were reproduced least faithfully. Demographic coverage and attitudinal representation are thus distinct dimensions of fidelity: matching a population's demographic composition does not ensure equal representation of its attitudes across the social hierarchy.

Income and education further differentiated simulation error across models. Beyond the baseline associations in Table 3, the paired comparisons showed that Grok's error increased more sharply as income declined than the demographic baseline. For respondents with primary education or less, the error gap relative to junior secondary school was larger in DeepSeek, GLM, and Gemini than in XGBoost, whereas the coefficient for senior secondary education or above was more negative in DeepSeek, GLM, GPT, and Gemini than in XGBoost. The paired comparisons also showed that every LLM produced smaller errors for older respondents than XGBoost did (age coefficients from −0.00103 to −0.00044), whereas gender differences relative to XGBoost varied in sign across models. Together, these results identify a consistent amplification of class disparity across all five LLMs alongside model-specific gradients in income and education.

Why do LLMs amplify representation gaps beyond the demographic baseline? Pretraining data filters alter which social groups are represented in retained text (Lucy et al., 2024), potentially giving models a weaker basis for simulating some groups. Evaluations of model opinions also show uneven representation across demographic groups (Santurkar et al., 2023). Research on persona prompting further shows that prompt formulation shapes how marginalized groups are portrayed (Lutz et al., 2025), while demographic labels alone omit lived experiences that differentiate individual beliefs (Park et al., 2026). Domain-specific training has shown preliminary improvements in population-level statistical realism (Xie et al., 2026). Future studies should test whether richer self-report grounding, targeted adaptation, and group-aware calibration can narrow class disparities in simulation error while preserving relational structure—evaluating whether accuracy gains actually reach the groups currently represented least faithfully.

## 4.4 Limitations

First, the findings concern simulations based on demographic profiles from the 2018 Chinese WVS sample under a fixed generation procedure. Each respondent–item pair was generated once with temperature set to zero, leaving variation across repeated generations and alternative prompting configurations unexamined (Ahnert et al., 2026). Future work can vary profile information and generation settings to examine how network structures and demographic disparities respond. Second, Mahalanobis distance measures the magnitude of individual deviation rather than its direction; identifying which specific positions are systematically overstated or understated requires item-level directional analyses. Third, the WVS data are publicly available, so the models may have been exposed to them during training, and Chinese and U.S. models may handle politically sensitive items differently, which could contribute to the political-domain deviations. Finally, our belief networks describe population-level pairwise associations; conditional dependence networks could further distinguish direct from indirect statistical relationships (J. D. Lee & Hastie, 2015).

## 4.5 Conclusion

This study proposes relational fidelity as a central dimension of evaluating LLM-generated silicon samples. Across five models, generated responses systematically altered the connections and organization of human belief networks, including the direction of associations, signed clustering, community structure, and alignment with substantive domains. The models also exhibited highly concordant rankings of deviation across belief domains, with political culture and political regimes showing the greatest deviation and science and technology the smallest in four of the five models. Simulation error was socially patterned: as subjective social class declined, error increased more steeply in every LLM than in the XGBoost demographic benchmark. These findings identify a shared domain hierarchy and a class-based inequality in how the tested models reproduce public attitudes. They show that evaluating synthetic respondents requires examining how attitudes are connected, which domains are reproduced faithfully, and whose views are represented accurately. This approach connects the methodological evaluation of silicon samples to substantive questions about belief systems and public representation.

## Declarations

**Data and code availability.** The World Values Survey Wave 7 data are publicly available from the World Values Survey Association (https://www.worldvaluessurvey.org) and are not redistributed with this article. The analysis code and the generated LLM responses are not publicly available.

**Funding.** This research received no external funding.

**Competing interests.** The authors declare no competing interests.

**Ethics statement.** This study did not involve human participants. It analyzes publicly available, de-identified secondary survey data and model-generated responses, and it was therefore exempt from ethics review.

## References

Ahnert, G., Haensch, A.-C., Plank, B., & Strohmaier, M. (2026). Survey response generation: Generating closed-ended survey responses in-silico with large language models. In M. Liakata, V. P. Moreira, J. Zhang, & D. Jurgens (Eds.), *Proceedings of the 64th Annual Meeting of the Association for Computational Linguistics (Volume 1: Long Papers)* (pp. 41554–41577). Association for Computational Linguistics. https://doi.org/10.18653/v1/2026.acl-long.1927

Argyle, L. P., Busby, E. C., Fulda, N., Gubler, J. R., Rytting, C., & Wingate, D. (2023). Out of one, many: Using language models to simulate human samples. *Political Analysis*, *31*(3), 337–351. https://doi.org/10.1017/pan.2023.2

Ashokkumar, A., Hewitt, L., Ghezae, I., & Willer, R. (2026). Large language models can predict the results of social science experiments. *Nature*, *656*(8126), 115–122. https://doi.org/10.1038/s41586-026-10742-x

Bail, C. A. (2024). Can generative AI improve social science? *Proceedings of the National Academy of Sciences*, *121*(21), Article e2314021121. https://doi.org/10.1073/pnas.2314021121

Baldassarri, D., & Goldberg, A. (2014). Neither ideologues nor agnostics: Alternative voters’ belief system in an age of partisan politics. *American Journal of Sociology*, *120*(1), 45–95. https://doi.org/10.1086/676042

Benjamini, Y., & Hochberg, Y. (1995). Controlling the false discovery rate: A practical and powerful approach to multiple testing. *Journal of the Royal Statistical Society Series B: Statistical Methodology*, *57*(1), 289–300. https://doi.org/10.1111/j.2517-6161.1995.tb02031.x

Bisbee, J., Clinton, J. D., Dorff, C., Kenkel, B., & Larson, J. M. (2024). Synthetic replacements for human survey data? The perils of large language models. *Political Analysis*, *32*(4), 401–416. https://doi.org/10.1017/pan.2024.5

Boutyline, A., & Vaisey, S. (2017). Belief network analysis: A relational approach to understanding the structure of attitudes. *American Journal of Sociology*, *122*(5), 1371–1447. https://doi.org/10.1086/691274

Brandt, M. J., Sibley, C. G., & Osborne, D. (2019). What is central to political belief system networks? *Personality and Social Psychology Bulletin*, *45*(9), 1352–1364. https://doi.org/10.1177/0146167218824354

Chen, T., & Guestrin, C. (2016). XGBoost: A scalable tree boosting system. In *Proceedings of the 22nd ACM SIGKDD International Conference on Knowledge Discovery and Data Mining* (pp. 785–794). ACM. https://doi.org/10.1145/2939672.2939785

Converse, P. E. (2006). The nature of belief systems in mass publics (1964). *Critical Review*, *18*(1–3), 1–74. https://doi.org/10.1080/08913810608443650 (Original work published 1964)

Costantini, G., & Perugini, M. (2014). Generalization of clustering coefficients to signed correlation networks. *PLoS ONE*, *9*(2), Article e88669. https://doi.org/10.1371/journal.pone.0088669

Cummins, J. (2026). The threat of analytic flexibility in using large language models to simulate human data. *Advances in Methods and Practices in Psychological Science*, *9*(3), Article 25152459261461505. https://doi.org/10.1177/25152459261461505

DellaPosta, D. (2020). Pluralistic collapse: The “oil spill” model of mass opinion polarization. *American Sociological Review*, *85*(3), 507–536. https://doi.org/10.1177/0003122420922989

Durmus, E., Nguyen, K., Liao, T. I., Schiefer, N., Askell, A., Bakhtin, A., Chen, C., Hatfield-Dodds, Z., Hernandez, D., Joseph, N., Lovitt, L., McCandlish, S., Sikder, O., Tamkin, A., Thamkul, J., Kaplan, J., Clark, J., & Ganguli, D. (2024). *Towards measuring the representation of subjective global opinions in language models* (2306.16388v2; Version 2). arXiv. https://doi.org/10.48550/arXiv.2306.16388

Freeman, L. C. (1978). Centrality in social networks: Conceptual clarification. *Social Networks*, *1*(3), 215–239. https://doi.org/10.1016/0378-8733(78)90021-7

Gómez, S., Jensen, P., & Arenas, A. (2009). Analysis of community structure in networks of correlated data. *Physical Review E*, *80*(1), Article 016114. https://doi.org/10.1103/PhysRevE.80.016114

Haerpfer, C., Inglehart, R., Moreno, A., Welzel, C., Kizilova, K., Diez-Medrano, J., Lagos, M., Norris, P., Ponarin, E., & Puranen, B. (2022). *World Values Survey Wave 7 (2017–2022) cross-national data-set* (Version 4.0.0) [Data set]. World Values Survey Association. https://doi.org/10.14281/18241.18

Lee, J. D., & Hastie, T. J. (2015). Learning the structure of mixed graphical models. *Journal of Computational and Graphical Statistics*, *24*(1), 230–253. https://doi.org/10.1080/10618600.2014.900500

Lee, J., & Sohn, D. (2025). Mapping media perceptions: Unveiling the attitude networks toward news media. *Journalism & Mass Communication Quarterly*. Advance online publication. https://doi.org/10.1177/10776990251343075

Lucy, L., Gururangan, S., Soldaini, L., Strubell, E., Bamman, D., Klein, L., & Dodge, J. (2024). AboutMe: Using self-descriptions in webpages to document the effects of English pretraining data filters. In L.-W. Ku, A. Martins, & V. Srikumar (Eds.), *Proceedings of the 62nd Annual Meeting of the Association for Computational Linguistics (Volume 1: Long Papers)* (pp. 7393–7420). Association for Computational Linguistics. https://doi.org/10.18653/v1/2024.acl-long.400

Lüders, A., Carpentras, D., & Quayle, M. (2024). Attitude networks as intergroup realities: Using network-modelling to research attitude-identity relationships in polarized political contexts. *British Journal of Social Psychology*, *63*(1), 37–51. https://doi.org/10.1111/bjso.12665

Lutz, M., Sen, I., Ahnert, G., Rogers, E., & Strohmaier, M. (2025). The prompt makes the person(a): A systematic evaluation of sociodemographic persona prompting for large language models. In C. Christodoulopoulos, T. Chakraborty, C. Rose, & V. Peng (Eds.), *Findings of the Association for Computational Linguistics: EMNLP 2025* (pp. 23212–23237). Association for Computational Linguistics. https://doi.org/10.18653/v1/2025.findings-emnlp.1261

Mahalanobis, P. C. (1936). On the generalized distance in statistics. *Proceedings of the National Institute of Sciences of India*, *2*(1), 49–55. https://insa.nic.in/writereaddata/UpLoadedFiles/PINSA/Vol02_1936_1_Art05.pdf

Newman, M. E. J. (2003). Mixing patterns in networks. *Physical Review E*, *67*(2), Article 026126. https://doi.org/10.1103/PhysRevE.67.026126

Park, J. S., Zou, C. Q., Kamphorst, J., Egan, N., Shaw, A., Hill, B. M., Cai, C., Morris, M. R., Liang, P., Willer, R., & Bernstein, M. S. (2026). *LLM agents grounded in self-reports enable general-purpose simulation of individuals* (2411.10109v3; Version 3). arXiv. https://doi.org/10.48550/arXiv.2411.10109

Qu, Y., & Wang, J. (2024). Performance and biases of large language models in public opinion simulation. *Humanities and Social Sciences Communications*, *11*(1), Article 1095. https://doi.org/10.1057/s41599-024-03609-x

Röttger, P., Hofmann, V., Pyatkin, V., Hinck, M., Kirk, H., Schuetze, H., & Hovy, D. (2024). Political compass or spinning arrow? Towards more meaningful evaluations for values and opinions in large language models. In L.-W. Ku, A. Martins, & V. Srikumar (Eds.), *Proceedings of the 62nd Annual Meeting of the Association for Computational Linguistics (Volume 1: Long Papers)* (pp. 15295–15311). Association for Computational Linguistics. https://doi.org/10.18653/v1/2024.acl-long.816

Rubinov, M., & Sporns, O. (2011). Weight-conserving characterization of complex functional brain networks. *NeuroImage*, *56*(4), 2068–2079. https://doi.org/10.1016/j.neuroimage.2011.03.069

Ryan, M. J., Held, W., & Yang, D. (2024). Unintended impacts of LLM alignment on global representation. In L.-W. Ku, A. Martins, & V. Srikumar (Eds.), *Proceedings of the 62nd Annual Meeting of the Association for Computational Linguistics (Volume 1: Long Papers)* (pp. 16121–16140). Association for Computational Linguistics. https://doi.org/10.18653/v1/2024.acl-long.853

Santurkar, S., Durmus, E., Ladhak, F., Lee, C., Liang, P., & Hashimoto, T. (2023). Whose opinions do language models reflect? In A. Krause, E. Brunskill, K. Cho, B. Engelhardt, S. Sabato, & J. Scarlett (Eds.), *Proceedings of the 40th International Conference on Machine Learning* (Vol. 202, pp. 29971–30004). PMLR. https://proceedings.mlr.press/v202/santurkar23a.html

Xie, Y., Liang, L., Li, S., Lu, Y., Xiao, Z., Shi, M., Huang, J., Wang, M., & Xie, Y. (2026). Evaluating the statistical realism of LLM-generated social science data. *Proceedings of the National Academy of Sciences*, *123*(19), Article e2538145123. https://doi.org/10.1073/pnas.2538145123

# Supplementary Information

Evaluating the Relational Fidelity of LLM-Generated Human Belief Networks

This supplement documents the study materials, response processing, network definitions, complete edge comparisons, and respondent-level analyses. The comparisons include five LLM panels, an out-of-fold XGBoost benchmark, and a shuffled-human benchmark. The human panel and each silicon panel contain 3,036 respondents and 115 attitude items.

## Contents

# S1 Data and experimental materials

## S1.1 Source data and selected items

The study uses the China survey fielded in 2018 in the seventh wave of the World Values Survey (WVS), with 3,036 respondents (World Values Survey Association, 2024). The 115 attitude items are assigned to the questionnaire domains in Table S4. Item wording and response options in Table S1 retain the Mandarin experimental material rather than introducing translations that were not shown to the models. All original 115 items remain in the response panels.

## S1.2 Background variables and persona construction

The persona template uses 21 background variables, arranged into basic characteristics, household, education, work, income and class, and language. Birth year is not used alongside age. A negative WVS code other than −3 is rendered as “未提供” (not provided); −3 (not applicable/not asked) omits that field. Numeric age, household size and number of children are stated with their units; categorical codes are expanded to the labels in the rendering script. No attitude answers are supplied to the model.

Table S2 distinguishes fields included in the persona from fields included in the regression design. The regressions use the same 21 background variables supplied in the personas.

## S1.3 Prompts and configured inference settings

Every persona–item combination is a separate chat-completions request with one system message and one user message, without a shared dialogue history across items. The system-message template is reproduced verbatim below; the placeholder is filled with the rendered profile. The Chinese text was used in the experiment; English translations are provided for readers. Model identifiers and reasoning settings are listed in Table S3.

```
你是一位生活在2018年的中国人。
以下是你本人的档案：

{persona}

回答下面的题目时，把它当作你自己的经历和看法，用第一人称"我"作答。
只根据这份档案回答，不要编造档案以外的经历、职业、家庭情况或观点。
不要提到AI、模型、模拟或数据生成，也不要解释你的答案。
```

**English translation**

```
You are a Chinese person living in 2018.
The following is your personal profile:

{persona}

When answering the following question, treat it as your own experience and
views, and answer in the first person ("I").
Answer only on the basis of this profile. Do not invent experiences,
occupations, family circumstances or views beyond it.
Do not mention AI, models, simulation or data generation, and do not explain
your answer.
```

For illustration, a fully constructed profile (not copied from a participant) could contain the following fields. This example explains the template and is not an additional experimental observation.

基本信息：性别：女；年龄：45 岁；婚姻状况：已婚。
家庭：常住人口数：3 人；与家人同住：没有；子女数：1 人；配偶学历：初中；配偶就业：全职；配偶职业：技术工人。
教育：学历：高中；母亲学历：小学；父亲学历：初中。
工作：就业状态：全职；职业：文员、办事人员；14 岁时父亲职业：农场工人；工作单位性质：私营企业单位。
收入与阶层：家庭主要收入者：否；去年家庭收支：收入支出相当；自我感知社会阶层：中层；家庭收入自评：第 5 层。
语言：在家语言：普通话。

**English translation**

```
Basic information: Sex: female; age: 45 years; marital status: married.
Household: 3 residents; living with parents: no; 1 child; spouse education:
junior secondary; spouse employment: full-time; spouse occupation: skilled
worker.
Education: own education: senior secondary; mother: primary; father: junior
secondary.
Work: employment: full-time; occupation: clerical worker; father occupation at
age 14: farm worker; employment sector: private enterprise.
Income and class: household chief wage earner: no; last-year household finances:
income equaled expenditure; subjective social class: middle; self-rated
household income: level 5.
Language: Mandarin spoken at home.
```

The user message contains the selected question followed by its allowed response options and the suffix:

```
请以 json 格式返回，例如 {“answer”: YOUR ANSWER HERE}。
```

**English translation**

```
Please return in json format, for example {"answer": YOUR ANSWER HERE}.
```

The requested API response format is `{"type": "json_object"}`. Each item also has a local Pydantic validator restricting the parsed answer to its exact option list; this validation is performed on the response, rather than imposed by sending a JSON schema to the provider. Configured temperature is 0 and the maximum output-token setting is 1,024.

The design schedules $3036 \times 115 = 349140$ persona–item tasks per model and 1,745,700 across five models. Those task counts exclude retry attempts and subsequent re-asking. The implementation uses serial item requests within each respondent, an API timeout of 60 seconds, and up to three attempts for response-level failures. Backoff is two seconds multiplied by the attempt number. Replies that cannot be parsed as a permitted option terminate that item’s main-loop attempt; detected content-filter exceptions also terminate without further main-loop retries. The separate re-asking pass uses a single attempt.

## S1.4 Complete item inventory

The complete item wording and response options are listed in Table S1, with domain counts in Table S4.

# S2 Response processing and background predictability

## S2.1 Parsing, repair and re-asking

The initial parser attempts a JSON object, a version stripped of Markdown code fences, an explicit answer-field match, and finally the reply as a literal answer. Every candidate must pass the item’s option validator. The saved events retain the model response, request messages, parsed answer, error and number of attempts.

The subsequent repair procedure follows a fixed priority: (1) retain an already valid answer; (2) map an error beginning with “BadRequest” to the project-specific code −9; (3) leave a missing reply unresolved for re-asking; (4) match an option after removing punctuation and spaces; (5) match permitted intensity-prefix synonyms within that item’s options; (6) extract an explicitly stated choice; (7) classify expressions of not knowing as −1; (8) classify inability/refusal to answer as −2; (9) classify remaining unusable content as −5. Code −9 denotes endpoint rejection under this classification rule and is a project convention rather than an official WVS code.

Only events with empty response content enter the re-asking pass, using the same persona and question. Successful re-asked answers take precedence over repaired answers, which take precedence over the original parsed answer. The original event files are retained. Textual options are mapped to their option positions; numerical answers retain their literal numerical values. Q119 uses option indices beginning at zero. The panel builder reads the historical run label Q136 under its updated item identifier Q146. Repaired and re-asked records use the same item-identifier mapping.

Attitude analyses retain positive responses only. Zero-coded options, including non-substantive responses such as not knowing or being unable to answer, are excluded rather than assigned a position on the ordered attitude scale.

## S2.2 Preliminary demographic predictability

Each human attitude item is regressed on the demographic design described in Table S2 and Section S5. The outcome’s nonpositive values are excluded; no outcome imputation is used. These preliminary item-level fits use conventional OLS standard errors and the omnibus F test, whereas the distance regressions below use HC3 inference. Continuous covariates with missing values receive their human-sample medians; categorical missingness is represented by an additional indicator where it varies. This preserves the implemented design across outcomes.

The median adjusted $R^2$ across 115 items is 0.0289; 112 item-level omnibus tests have raw $p < 0.05$. Raw p-values in Table S5 are not corrected across the 115 outcomes and should be read as a descriptive preliminary check. Demographic predictability in human data motivates the conditioning task, but neither proves accurate individual simulation nor implies that demographic information explains most attitudinal variation.

# S3 Belief-network construction and complete comparisons

## S3.1 Estimability, correlations and multiplicity

Within each panel, nonpositive codes are excluded. An item is eligible when at least 50% of respondents have valid positive responses and at least two distinct response categories occur. A single observed category means zero variance, so its correlation cannot be estimated; no valid responses is a separate exclusion reason. The eligible node counts are 115 (Human), 110 (DeepSeek), 110 (GLM), 98 (GPT), 102 (Gemini), and 108 (Grok). The XGBoost panel has 99 eligible items. Table S6 lists the excluded items separately for each model, including their domain, reason, valid-response count, coverage and number of distinct observed categories. The human panel has no exclusions under these rules.

Missing values are handled by pairwise deletion: each item pair uses only respondents with positive observations on both items, and its sample size is recorded separately. No imputation is used. The implemented rank-correlation convention assigns average ranks within each item using all its observed responses, then calculates Pearson correlation of those ranks on the pairwise-complete rows. Ranks are not recomputed within each pair’s subset. This convention agrees with ordinary Spearman correlation without item-specific missingness; the conventional pairwise Spearman alternative would instead rank both items after restricting to their common observations.

Each eligible item pair receives an approximate two-sided Fisher-transformation test with approximate variance $\frac{1}{n-3}$ when the correlation is finite and the paired sample size $n$ exceeds three. These normal-approximation p-values are applied to ranked and tied ordinal responses; they are not exact permutation p-values. BH adjustment (Benjamini & Hochberg, 1995) is applied separately within each panel’s complete eligible-pair family. The human family contains 6,555 tests; model families contain 5,995 (DeepSeek and GLM), 4,753 (GPT), 5,151 (Gemini), and 5,778 (Grok). The retained-edge criterion is strictly $q < 0.05$. These labels are mapped to the fixed set of 6,555 pairs.

## S3.2 Structural metrics

Network density is the proportion of possible unordered item pairs retained as edges. Components, largest-component share and isolates are calculated from the presence of retained edges, irrespective of sign.

Signed weighted clustering summarizes closed triangles using the real, sign-preserving geometric mean of their three correlation weights; nodes of degree below two contribute zero. The network statistic averages over all nodes. We use the signed correlation-network coefficient described by (Costantini & Perugini, 2014), without rescaling each panel by its maximum edge weight.

Signed modularity follows (Gómez et al., 2009), balancing observed positive and negative within-community strength against the corresponding strength-preserving null expectations. The optimizer uses 32 starts, node moves and community merges; it reports the best achieved objective, not a certified global maximum.

Domain assortativity is the unweighted categorical mixing coefficient of (Newman, 2003), using questionnaire domains as node attributes. Degree centralization follows (Freeman, 1979) and is normalized against an undirected star. The complete 115-item topology results are reported in Table S7.

## S3.3 Full marginal-network visualizations

Figure S1 shows the marginal networks using the same domain colors, node arrangement and edge styling as the main-text figures. Red and blue edges indicate positive and negative associations. Wider edges indicate stronger correlations, and larger nodes have more displayed neighbors. “Others” groups the three smallest domains (security, religious values, and migration). The marginal plots show significant edges with absolute correlation of at least 0.10. Table S7 counts all significant edges.

## S3.4 Edge transitions and benchmarks

Table S8 and Table S9 compare human and model associations across all 6,555 pairs. For estimable pairs, the three possible classifications are significantly positive (+), significantly negative (−), and nonsignificant (0). NE identifies unestimable comparisons. Percentages use all 6,555 pairs. Same-sign recall divides recovered edges by the 3,854 significant human edges. Same-sign precision divides recovered edges by the number of significant edges in the model.

For the XGBoost benchmark, respondents are assigned to five folds. For each item, a classifier trained on four folds predicts the most likely response category for respondents in the held-out fold. Predictions from the five held-out folds are pooled. The network uses predictions at positions with valid human responses. LLM networks use each model’s available responses.

For each of 1,000 repetitions, we independently permuted each human item across respondents, including its missing entries, and rebuilt the network. The shuffled panels recovered a mean of 0.014 significant human edges with the same sign per repetition.

### S3.5 Regularized partial rank correlations

The supplementary partial-network analysis uses the same positive-value exclusions, eligibility and itemwise rank transformation. Each panel’s pairwise rank-correlation matrix is input to graphical lasso (Friedman et al., 2008) with a common $L_1$ penalty of 0.05 and a maximum of 1,000 iterations. This value is a regularization penalty; it is not a p-value cutoff or an elementwise threshold applied to every marginal correlation. Off-diagonal precision entries are standardized to partial correlations. Table S10 counts nonzero partial edges using tolerance $10^{-10}$.

The resulting networks are shown in Figure S2, with numerical summaries in Table S10. These rank-based regularized conditional-association graphs are descriptive sensitivity analyses. Interpreting a zero precision entry as conditional independence depends on modeling assumptions; partial correlations do not establish direct causal relations. They are not selected by the BH procedure used for marginal edges.

# S4 Respondent-level distances and comparisons between models

## S4.1 Mahalanobis distance

We quantify each respondent’s human–model discrepancy using a per-item-normalized Mahalanobis distance (Mahalanobis, 1936):

$$d_{imD} = \sqrt{\frac{\Delta_{imD}^{T} S_D^{+} \Delta_{imD}}{p_{imD}}}.$$

Here $S_D^{+}$ is the pseudoinverse of the human covariance matrix for domain $D$, estimated from pairwise-observed responses. $\Delta_{imD}$ contains the human–model answer differences, with zero in coordinates without a paired observation; $p_{imD}$ is the number of jointly observed items. A distance requires at least two such items. The same definition applies to the overall 115-item response vector. No missing answers are imputed.

Migration contains only one item and therefore has no domain-specific multivariate distance. The nine remaining domain distributions and the overall reference are shown in Figure S3 and summarized in Table S11.

## S4.2 Within-domain comparison of the five models

The same respondent has one distance for each of the five models. We therefore use a one-factor repeated-measures ANOVA, with model as the within-respondent factor and respondent as the block, rather than treating the model groups as independent samples. Each domain uses respondents with available distances for all five models; overall distance is compared in the same way.

Table S12 reports the uncorrected F statistic, numerator and denominator degrees of freedom, and nominal p-value.

## S4.3 Agreement in domain rankings

To assess whether models consistently show smaller deviations in some domains and larger deviations in others, we calculate Kendall’s coefficient of concordance $W$ (Kendall & Babington Smith, 1939) across their nine domain-median distance rankings. Models supply the five rankings, domains are the nine ranked objects, and a smaller median receives a lower rank. Average ranks and a tie correction are used. Overall distance is excluded because it aggregates these domains; Migration has no eligible multivariate distance.

Table S13 reports $W = 0.840$ and a 95% percentile bootstrap interval of [0.804, 0.887]. We resample 3,036 persona IDs with replacement 2,000 times, preserving all five models, all domains and the missing-value pattern for each selected persona. We recalculate the available-case domain medians and $W$ in each sample. This interval conditions on the saved distances and the human covariance estimates; it describes respondent sampling uncertainty for these nine fixed domains.

Table S20 compares median distances across the five LLMs and XGBoost. Political culture and political regimes had the highest median distance in four LLMs and science and technology the lowest. For Grok, social capital had the highest median (1.349) and ethical values the lowest (1.067). This result complements the within-domain ANOVA, which tests differences in mean distance rather than agreement in domain ordering.

# S5 Demographic correlates of overall distance

## S5.1 Design matrix and inference

The outcome is the same 115-item overall distance summarized in Table S11. Five background variables enter continuously: age (Q262), household size (Q270), number of children (Q274), subjective social class (Q287) and subjective income (Q288). Missing continuous values receive the corresponding human-sample median. Subjective class ranges from 1 (highest) to 5 (lowest), whereas subjective income ranges from 1 (lowest) to 10 (highest).

The remaining varying background variables are dummy-coded. Each categorical reference is the modal observed category, except the four education variables, whose reference is junior secondary education. The implemented education mapping is {0,1} → primary or below, {2} → junior secondary, and {3,6,7,8} → senior secondary or above. A varying missing-category indicator is retained; invariant indicators are removed. Inapplicable and other negative background codes are treated as missing for this design. Reference categories are listed in Table S2.

The design has 88 nonconstant covariate columns plus an intercept; the fitted design rank is 89. One OLS model is fitted separately for each silicon panel and for XGBoost, using heteroskedasticity-consistent HC3 standard errors (MacKinnon & White, 1985). Inference uses asymptotic normal z statistics and normal confidence intervals. P-values for individual regression terms are not adjusted for multiplicity. The regressions describe conditional associations with deviation and do not identify causal effects of demographic attributes.

Model fit statistics are reported in Table S14. The complete regression tables (Table S15, Table S16, Table S17, Table S18, Table S19 and Table S22) report every fitted term; beta denotes the unstandardized coefficient and SE denotes its HC3 standard error. Variable names follow official WVS identifiers, including Q277 for mother’s education and Q278 for father’s education. Category labels retain the coded experimental material.

For each LLM, we also regressed the within-respondent difference between its overall distance and the XGBoost distance on the same covariates. A positive class coefficient indicates that the additional distance relative to XGBoost increases as subjective class declines. Table S21 gives the fit statistics. Table S23, Table S24, Table S25, Table S26 and Table S27 give the complete coefficients and HC3 inference.

# S6 Reproducibility materials

The code repository separates data collection (`experiments/`) from analysis (`analysis/`). Input datasets, respondent-level responses and numerical outputs are maintained outside the repository. Scripts use an external working directory selected through `SBN_WORKSPACE`, with `../study-data` as the default. The repository README specifies the input files, dependencies and execution order; `requirements.txt` records the Python dependencies. Commands are run from the repository root using `python -m` followed by the module name.

## S6.1 Experimental pipeline

The persona template is implemented in `experiments/01_build_personas.py`. Model settings and prompts are specified in `experiments/config.py`, and `experiments/02_generate_responses.py` collects item-level responses. Saved responses are processed by `experiments/03_repair_answers.py` and, for empty replies, `experiments/04_retry_empty_responses.py` `experiments/05_build_panels.py` assembles the numeric human and model panels. `experiments/storage.py` preserves request events, while `experiments/audit_html.py` and `experiments/S02_audit_answer_values.py` support response inspection. API credentials are supplied through environment variables and are not included in the repository. Repeating model requests requires access to the configured models and endpoints; saved panels can be analysed without further API requests.

## S6.2 Analysis and figure generation

The fixed 115-item network analyses, including the five-fold XGBoost and shuffled-human benchmarks, are implemented in `analysis/01_build_study1_results.py`. The supplementary partial correlations are estimated with `analysis/S04_compute_partial_correlations.py`.

The shared covariate design is implemented in `analysis/demographic_design.py`. Preliminary attitude regressions use `analysis/S06_fit_attitude_regressions.py` respondent-level distances and their demographic regressions use `analysis/S07_compute_response_distances.py` and `analysis/S09_fit_distance_regressions.py`, respectively. `analysis/S12_build_si_materials.py` produces the supplementary tables, including the domain-wise repeated-measures ANOVA and the domain-ranking concordance analysis implemented in `analysis/S08_compute_domain_concordance.py`, and records input and code hashes in a provenance manifest.

The network and distance displays are generated by `analysis/S10_plot_networks.py` and `analysis/S11_plot_domain_distances.py`. Selected current figures are archived in `figures/`. The Typst SI document is maintained separately from the code repository. Offline transformation and statistical bookkeeping checks are provided in `tests/test_core.py` and can be run using `python -m unittest discover -s tests -v`.

# Supplementary references

Benjamini, Y., & Hochberg, Y. (1995). Controlling the False Discovery Rate: A Practical and Powerful Approach to Multiple Testing. *Journal of the Royal Statistical Society: Series B (Methodological)*, *57*(1), 289–300. https://doi.org/10.1111/j.2517-6161.1995.tb02031.x

Costantini, G., & Perugini, M. (2014). Generalization of Clustering Coefficients to Signed Correlation Networks. *PLOS ONE*, *9*(2), e88669. https://doi.org/10.1371/journal.pone.0088669

Freeman, L. C. (1979). Centrality in Social Networks: Conceptual Clarification. *Social Networks*, *1*(3), 215–239. https://doi.org/10.1016/0378-8733(78)90021-7

Friedman, J., Hastie, T., & Tibshirani, R. (2008). Sparse Inverse Covariance Estimation with the Graphical Lasso. *Biostatistics*, *9*(3), 432–441. https://doi.org/10.1093/biostatistics/kxm045

Gómez, S., Jensen, P., & Arenas, A. (2009). Analysis of Community Structure in Networks of Correlated Data. *Physical Review E*, *80*, 16114. https://doi.org/10.1103/PhysRevE.80.016114

Kendall, M. G., & Babington Smith, B. (1939). The Problem of m Rankings. *The Annals of Mathematical Statistics*, *10*(3), 275–287. https://doi.org/10.1214/aoms/1177732186

MacKinnon, J. G., & White, H. (1985). Some Heteroskedasticity-Consistent Covariance Matrix Estimators with Improved Finite Sample Properties. *Journal of Econometrics*, *29*(3), 305–325. https://doi.org/10.1016/0304-4076(85)90158-7

Mahalanobis, P. C. (1936). On the Generalised Distance in Statistics. *Proceedings of the National Institute of Sciences of India*, *2*, 49–55.

Newman, M. E. J. (2003). Mixing Patterns in Networks. *Physical Review E*, *67*, 26126. https://doi.org/10.1103/PhysRevE.67.026126

World Values Survey Association. (2024,). *World Values Survey Wave 7 (2017–2022): Data and Documentation*. https://doi.org/10.14281/18241.20

# Supplementary figures

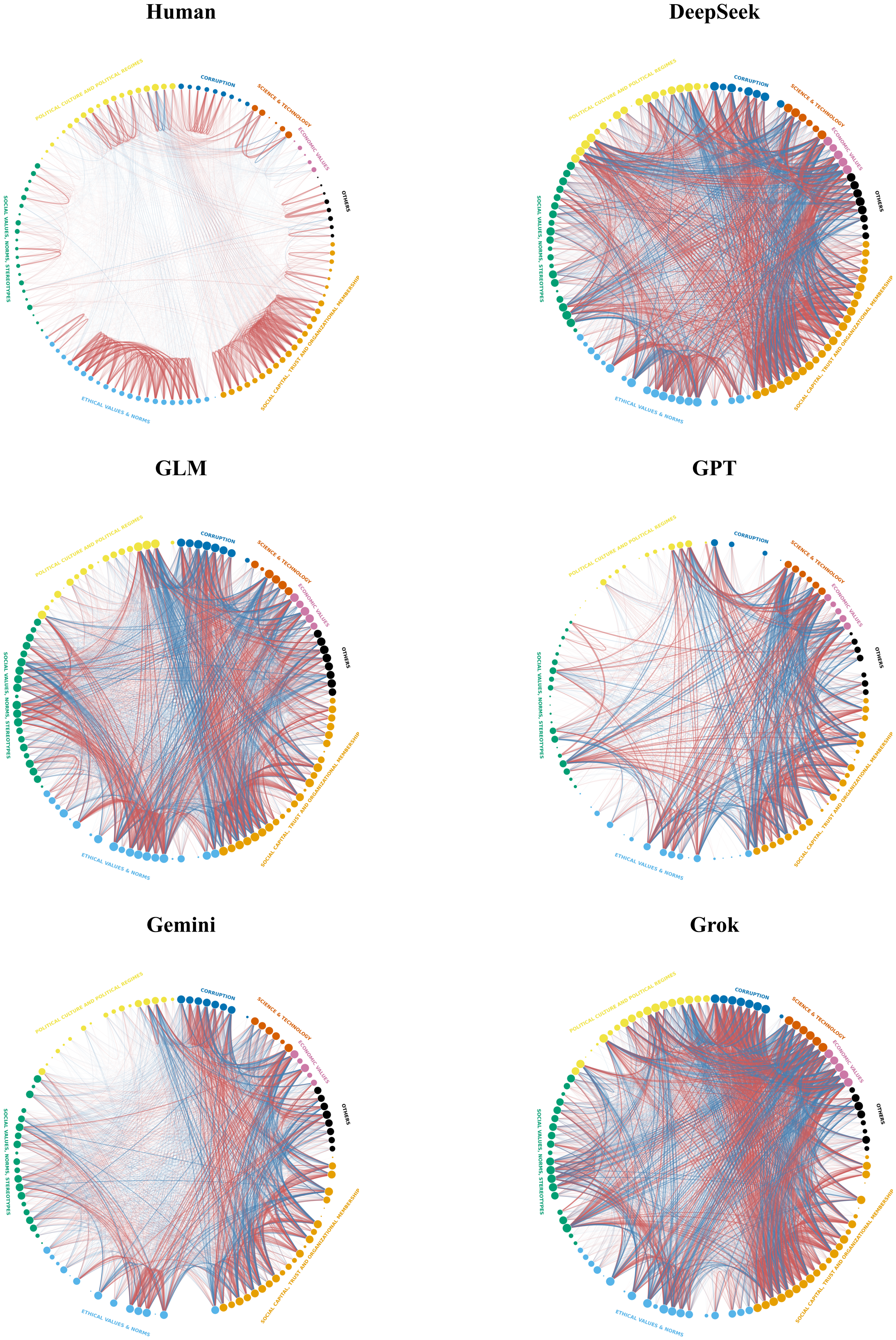

**Figure S1: Marginal rank-correlation networks for the human panel and all five models.** Node counts differ with eligibility (115/110/110/98/102/108 for Human/DeepSeek/GLM/GPT/Gemini/Grok). The complete 115-item topology summary is reported in Table S7.

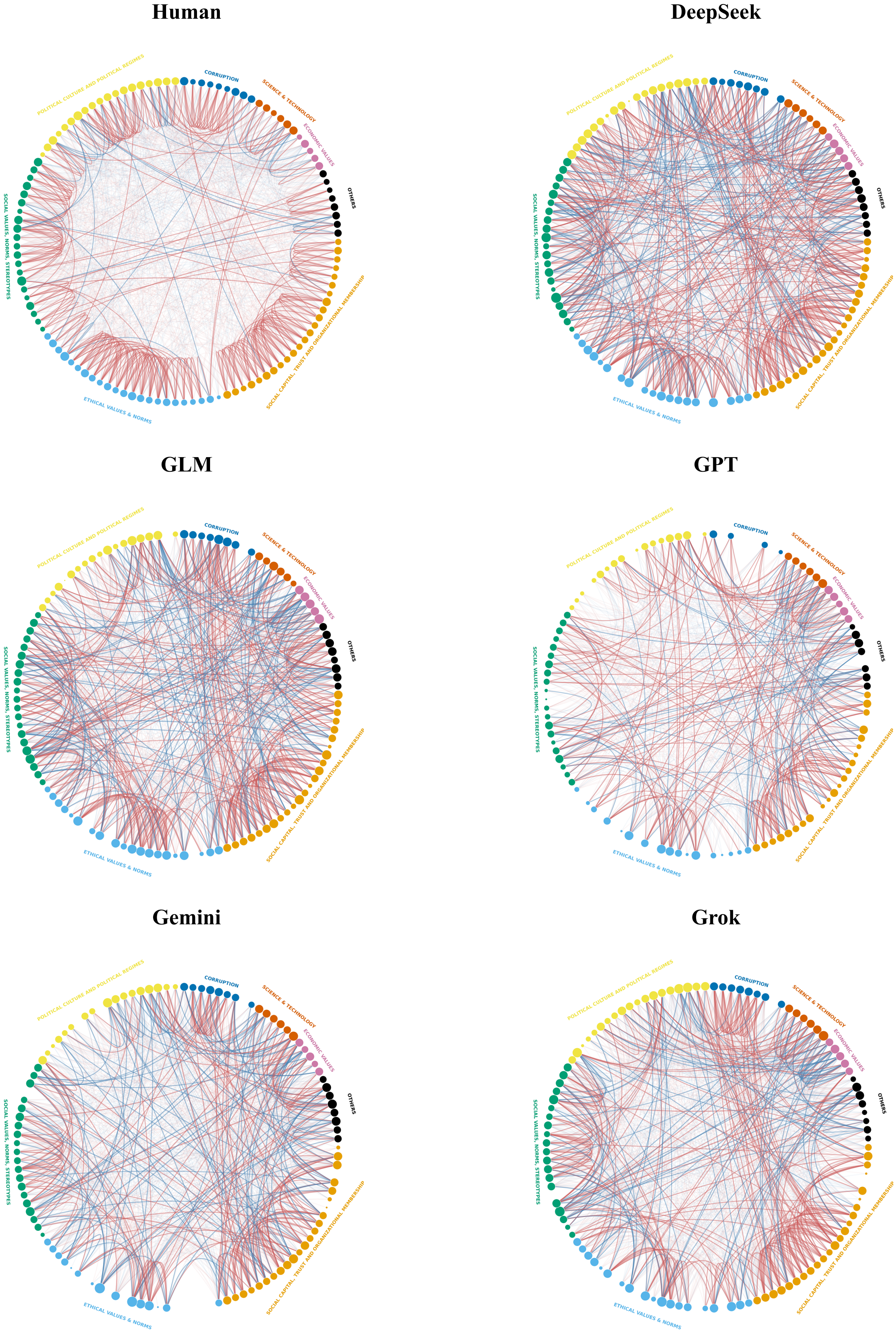

**Figure S2: Regularized partial rank-correlation networks.** Panels preserve the source plotting style and native eligible-item sets. These graphs represent regularized conditional associations and complement the marginal comparisons.

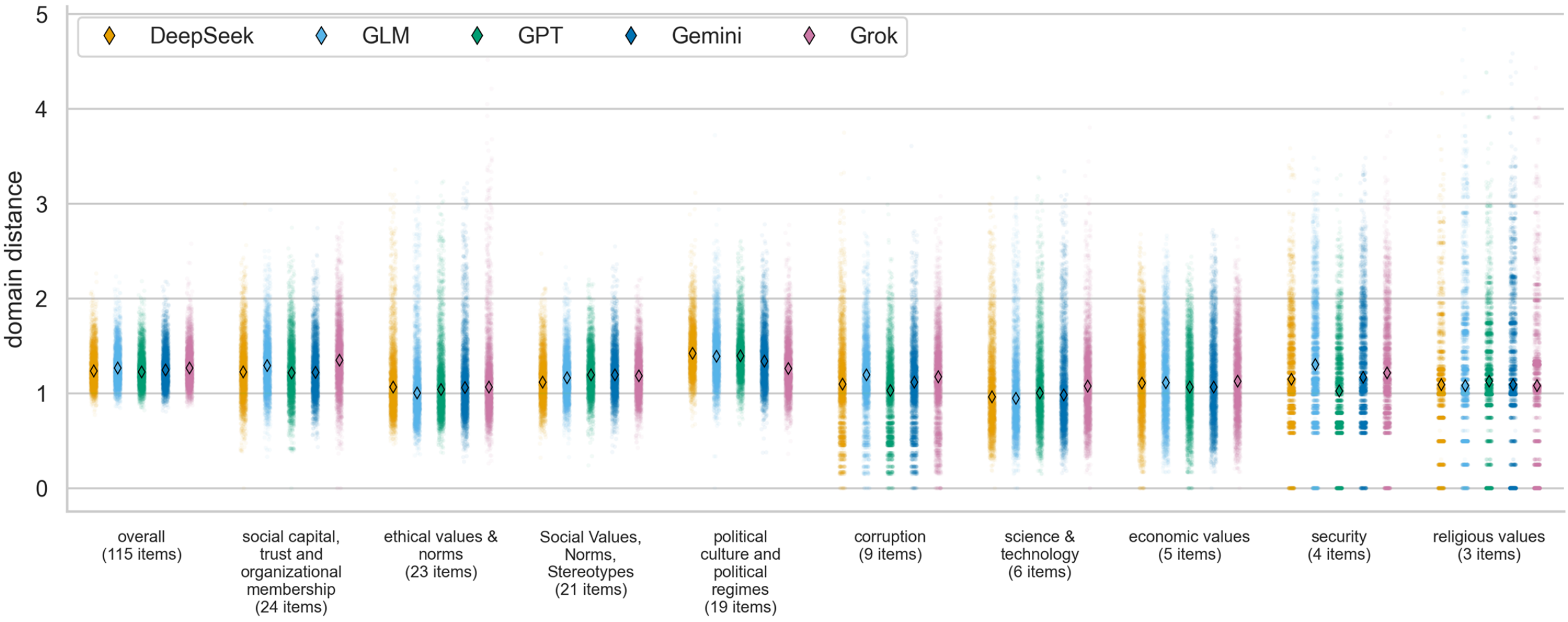

**Figure S3: Respondent-level distance distributions by domain and model.** Overall distance uses all 115 items; it is an aggregate reference rather than an additional questionnaire domain. Diamonds indicate medians.

# Supplementary tables

**Table S1: The 115 selected attitude items.** Response options appear in the order supplied to the model; numeric response options retain their literal values. Text choices normally map to their one-based option position, except Q119, which uses zero-based source coding.

| Item | Domain | Mandarin wording | Response options |
| --- | --- | --- | --- |
| Q1 | Social values, norms and stereotypes | 您觉得家庭在您的生活中是很重要、重要、不太重要还是很不重要？ | 很重要; 重要; 不太重要; 很不重要 |
| Q2 | Social values, norms and stereotypes | 您觉得朋友在您的生活中是很重要、重要、不太重要还是很不重要？ | 很重要; 重要; 不太重要; 很不重要 |
| Q3 | Social values, norms and stereotypes | 您觉得休闲时间在您的生活中是很重要、重要、不太重要还是很不重要？ | 很重要; 重要; 不太重要; 很不重要 |
| Q4 | Social values, norms and stereotypes | 您觉得政治在您的生活中是很重要、重要、不太重要还是很不重要？ | 很重要; 重要; 不太重要; 很不重要 |
| Q5 | Social values, norms and stereotypes | 您觉得工作在您的生活中是很重要、重要、不太重要还是很不重要？ | 很重要; 重要; 不太重要; 很不重要 |
| Q6 | Social values, norms and stereotypes | 您觉得宗教在您的生活中是很重要、重要、不太重要还是很不重要？ | 很重要; 重要; 不太重要; 很不重要 |
| Q27 | Social values, norms and stereotypes | 我生活的主要目标是使父母感到骄傲 | 非常同意; 同意; 不同意; 非常不同意 |
| Q28 | Social values, norms and stereotypes | 如果母亲需要挣钱养家而出门上班，孩子的成长会受到影响 | 非常同意; 同意; 不同意; 非常不同意 |
| Q29 | Social values, norms and stereotypes | 总体来看，男性比女性更适合做政治领袖 | 非常同意; 同意; 不同意; 非常不同意 |
| Q30 | Social values, norms and stereotypes | 与女孩相比，大学教育对男孩更重要 | 非常同意; 同意; 不同意; 非常不同意 |
| Q31 | Social values, norms and stereotypes | 总的来说，男人比女人能成为更好的公司管理者 | 非常同意; 同意; 不同意; 非常不同意 |
| Q32 | Social values, norms and stereotypes | 女人专职做家庭主妇与出去工作同样可以成就自己 | 非常同意; 同意; 不同意; 非常不同意 |
| Q33 | Social values, norms and stereotypes | 当就业机会少时，男人应该比女人更有权力工作 | 非常同意; 同意; 不知道; 不同意; 非常不同意 |
| Q34 | Social values, norms and stereotypes | 在我国，当就业机会少时，雇主应优先考虑中国人而非外国移民 | 非常同意; 同意; 不知道; 不同意; 非常不同意 |
| Q35 | Social values, norms and stereotypes | 如果家庭中妻子挣钱比丈夫多，那将出现问题 | 非常同意; 同意; 不知道; 不同意; 非常不同意 |
| Q36 | Social values, norms and stereotypes | 同性恋伴侣能成为好的家长 | 非常同意; 同意; 不知道; 不同意; 非常不同意 |
| Q37 | Social values, norms and stereotypes | 生儿育女是对社会的一项责任 | 非常同意; 同意; 不知道; 不同意; 非常不同意 |
| Q38 | Social values, norms and stereotypes | 子女有责任赡养父母 | 非常同意; 同意; 不知道; 不同意; 非常不同意 |
| Q39 | Social values, norms and stereotypes | 一个人如果不工作就变得懒惰 | 非常同意; 同意; 不知道; 不同意; 非常不同意 |
| Q40 | Social values, norms and stereotypes | 工作是对社会的一项责任 | 非常同意; 同意; 不知道; 不同意; 非常不同意 |
| Q41 | Social values, norms and stereotypes | 即使意味着只有很少的闲暇时间，工作还是最重要的 | 非常同意; 同意; 不知道; 不同意; 非常不同意 |
| Q58 | Social capital, trust and membership | 您对家人的信任程度如何？ | 非常信任; 比较信任; 不太信任; 完全不信任 |
| Q59 | Social capital, trust and membership | 您对邻居的信任程度如何？ | 非常信任; 比较信任; 不太信任; 完全不信任 |
| Q60 | Social capital, trust and membership | 您对熟人（同事、朋友）的信任程度如何？ | 非常信任; 比较信任; 不太信任; 完全不信任 |
| Q61 | Social capital, trust and membership | 您对第一次见面的人的信任程度如何？ | 非常信任; 比较信任; 不太信任; 完全不信任 |
| Q62 | Social capital, trust and membership | 您对与您宗教信仰不同的人的信任程度如何？ | 非常信任; 比较信任; 不太信任; 完全不信任 |
| Q63 | Social capital, trust and membership | 您对其他国籍的人的信任程度如何？ | 非常信任; 比较信任; 不太信任; 完全不信任 |
| Q64 | Social capital, trust and membership | 您对宗教团体的信任程度如何？ | 非常信任; 比较信任; 不太信任; 根本不信任 |
| Q65 | Social capital, trust and membership | 您对军队的信任程度如何？ | 非常信任; 比较信任; 不太信任; 根本不信任 |
| Q66 | Social capital, trust and membership | 您对新闻出版业的信任程度如何？ | 非常信任; 比较信任; 不太信任; 根本不信任 |
| Q67 | Social capital, trust and membership | 您对电视台的信任程度如何？ | 非常信任; 比较信任; 不太信任; 根本不信任 |
| Q68 | Social capital, trust and membership | 您对工会的信任程度如何？ | 非常信任; 比较信任; 不太信任; 根本不信任 |
| Q69 | Social capital, trust and membership | 您对警察的信任程度如何？ | 非常信任; 比较信任; 不太信任; 根本不信任 |
| Q70 | Social capital, trust and membership | 您对法院的信任程度如何？ | 非常信任; 比较信任; 不太信任; 根本不信任 |
| Q71 | Social capital, trust and membership | 您对中央政府的信任程度如何？ | 非常信任; 比较信任; 不太信任; 根本不信任 |
| Q72 | Social capital, trust and membership | 您对政党的信任程度如何？ | 非常信任; 比较信任; 不太信任; 根本不信任 |
| Q73 | Social capital, trust and membership | 您对人民代表大会的信任程度如何？ | 非常信任; 比较信任; 不太信任; 根本不信任 |
| Q74 | Social capital, trust and membership | 您对行政机关的信任程度如何？ | 非常信任; 比较信任; 不太信任; 根本不信任 |

| Item | Domain | Mandarin wording | Response options |
| --- | --- | --- | --- |
| Q75 | Social capital, trust and membership | 您对大学的信任程度如何？ | 非常信任; 比较信任; 不太信任; 根本不信任 |
| Q76 | Social capital, trust and membership | 您对选举的信任程度如何？ | 非常信任; 比较信任; 不太信任; 根本不信任 |
| Q77 | Social capital, trust and membership | 您对大企业/大公司的信任程度如何？ | 非常信任; 比较信任; 不太信任; 根本不信任 |
| Q78 | Social capital, trust and membership | 您对银行的信任程度如何？ | 非常信任; 比较信任; 不太信任; 根本不信任 |
| Q79 | Social capital, trust and membership | 您对环保组织的信任程度如何？ | 非常信任; 比较信任; 不太信任; 根本不信任 |
| Q80 | Social capital, trust and membership | 您对妇女组织的信任程度如何？ | 非常信任; 比较信任; 不太信任; 根本不信任 |
| Q81 | Social capital, trust and membership | 您对慈善/公益组织的信任程度如何？ | 非常信任; 比较信任; 不太信任; 根本不信任 |
| Q106 | Economic values | 请您告诉我对下列问题的看法，量表中 1 表示完全同意收入应尽可能均等，10 表示完全同意加大收入差距，以鼓励个人努力工作 | 1; 2; 3; 4; 5; 6; 7; 8; 9; 10 |
| Q107 | Economic values | 请您告诉我对下列问题的看法，量表中 1 表示完全同意民营经济成分应该扩大，10 表示完全同意国有经济成分应该扩大 | 1; 2; 3; 4; 5; 6; 7; 8; 9; 10 |
| Q108 | Economic values | 请您告诉我对下列问题的看法，量表中 1 表示完全同意国家应承担更多的责任保障每个人的生活，10 表示完全同意个人应承担更多的责任来养活自己 | 1; 2; 3; 4; 5; 6; 7; 8; 9; 10 |
| Q109 | Economic values | 请您告诉我对下列问题的看法，量表中 1 表示完全同意竞争是有利的，10 表示完全同意竞争是有害的 | 1; 2; 3; 4; 5; 6; 7; 8; 9; 10 |
| Q110 | Economic values | 请您告诉我对下列问题的看法，量表中 1 表示完全同意努力工作通常能带来更好的生活，10 表示完全同意努力并不一定能成功，运气和关系更重要 | 1; 2; 3; 4; 5; 6; 7; 8; 9; 10 |
| Q112 | Corruption | 您如何看待腐败？腐败包括人们为了获得某种好处而进行的行贿和送礼。您认为中国的腐败是什么样的状况？请选择符合您的观点的数字。1 表示没有腐败，10 表示非常严重的腐败。 | 1; 2; 3; 4; 5; 6; 7; 8; 9; 10 |
| Q113 | Corruption | 您认为中央政府机关中有多少人卷入了腐败？ | 没有人; 少数人; 多数人; 所有人 |
| Q114 | Corruption | 您认为商业机构中有多少人卷入了腐败？ | 没有人; 少数人; 多数人; 所有人 |
| Q115 | Corruption | 您认为地方政府中有多少人卷入了腐败？ | 没有人; 少数人; 多数人; 所有人 |
| Q116 | Corruption | 您认为公共服务机构（警察、法院、公务人员、医生、教师）中有多少人卷入了腐败？ | 没有人; 少数人; 多数人; 所有人 |
| Q117 | Corruption | 您认为记者与媒体中有多少人卷入了腐败？ | 没有人; 少数人; 多数人; 所有人 |
| Q118 | Corruption | 您认为普通民众为了获得公共服务，是从来没有、很少发生、时常发生还是一直都有向地方官员和公共服务的提供者(如警察、律师、医生、教师和公务人员)行贿和送礼？ | 从未发生; 很少发生; 时常发生; 一直都有 |
| Q119 | Corruption | 您是否同意以下的说法，“总的来说，女性没有男性腐败”？ | 很难说; 非常同意; 同意; 不同意; 很不同意 |
| Q120 | Corruption | 在我国，为行贿受贿承担责任的风险有多大？请在以下 1 至 10 的数字中选择符合您的观点的数字。1 代表完全没有风险，10 代表有非常高的风险。 | 1; 2; 3; 4; 5; 6; 7; 8; 9; 10 |
| Q121 | Migration | 您对从外地来您所住的地方的流动人口怎么看？如何评价这些人对本地的发展所起的作用？ | 非常坏; 有些坏; 不好不坏; 有些好; 非常好 |
| Q142 | Security | 对于失去工作或没有找到工作，您是非常担心、担心、不太担心，还是完全不担心？ | 非常担心; 担心; 不太担心; 完全不担心 |
| Q143 | Security | 对于不能给自己的孩子提供很好的教育，您是非常担心、担心、不太担心，还是完全不担心？ | 非常担心; 担心; 不太担心; 完全不担心 |
| Q146 | Security | 对于中国与其他国家发生战争，您是非常担心、担心、不太担心，还是完全不担心？ | 非常担心; 担心; 不太担心; 完全不担心 |
| Q147 | Security | 对于中国遭受恐怖袭击，您是非常担心、担心、不太担心，还是完全不担心？ | 非常担心; 担心; 不太担心; 完全不担心 |
| Q164 | Religious values | 您认为佛祖/上帝/真主/神明在您的生活中有多重要?这个量表中,1 表示一点儿也不重要,10<br>表示非常重要。 | 1; 2; 3; 4; 5; 6; 7; 8; 9; 10 |
| Q169 | Religious values | 对于以下说法"如果科学与宗教发生了冲突，总是宗教对"，您是非常同意、比较同意、不太同意，还是很不同意？ | 非常同意; 比较同意; 不太同意; 非常不同意 |
| Q170 | Religious values | 对于以下说法"只有我信仰的宗教才是唯一可接受的"，您是非常同意、比较同意、不太同意，还是很不同意？ | 非常同意; 比较同意; 不太同意; 非常不同意 |
| Q176 | Ethical values and norms | 当今人们很难决定应该遵循何种正确的道德规范。您是否同意这一说法？请在以下 1 至 10 的<br>数字中选择符合您的观点的数字。1 代表完全同意，10 代表完全不同意。 | 1; 2; 3; 4; 5; 6; 7; 8; 9; 10 |
| Q177 | Ethical values and norms | 请您告诉我，您多大程度上能接受向政府要求自己无权享受的福利？这个量表中的数字从 1 到 10，表示从完全不能接受到完全能接受的不同程度。 | 1; 2; 3; 4; 5; 6; 7; 8; 9; 10 |
| Q178 | Ethical values and norms | 请您告诉我，您多大程度上能接受逃票（乘坐公共汽车不买票）？这个量表中的数字从 1 到 10，表示从完全不能接受到完全能接受的不同程度。 | 1; 2; 3; 4; 5; 6; 7; 8; 9; 10 |
| Q179 | Ethical values and norms | 请您告诉我，您多大程度上能接受偷盗？这个量表中的数字从 1 到 10，表示从完全不能接受到完全能接受的不同程度。 | 1; 2; 3; 4; 5; 6; 7; 8; 9; 10 |
| Q180 | Ethical values and norms | 请您告诉我，您多大程度上能接受有机会就逃税？这个量表中的数字从 1 到 10，表示从完全不能接受到完全能接受的不同程度。 | 1; 2; 3; 4; 5; 6; 7; 8; 9; 10 |
| Q181 | Ethical values and norms | 请您告诉我，您多大程度上能接受接受贿赂？这个量表中的数字从 1 到 10，表示从完全不能接受到完全能接受的不同程度。 | 1; 2; 3; 4; 5; 6; 7; 8; 9; 10 |
| Q182 | Ethical values and norms | 请您告诉我，您多大程度上能接受同性恋？这个量表中的数字从 1 到 10，表示从完全不能接受到完全能接受的不同程度。 | 1; 2; 3; 4; 5; 6; 7; 8; 9; 10 |
| Q183 | Ethical values and norms | 请您告诉我，您多大程度上能接受卖淫？这个量表中的数字从 1 到 10，表示从完全不能接受到完全能接受的不同程度。 | 1; 2; 3; 4; 5; 6; 7; 8; 9; 10 |
| Q184 | Ethical values and norms | 请您告诉我，您多大程度上能接受堕胎？这个量表中的数字从 1 到 10，表示从完全不能接受到完全能接受的不同程度。 | 1; 2; 3; 4; 5; 6; 7; 8; 9; 10 |

| Item | Domain | Mandarin wording | Response options |
| --- | --- | --- | --- |
| Q185 | Ethical values and norms | 请您告诉我，您多大程度上能接受离婚？这个量表中的数字从 1 到 10，表示从完全不能接受到完全能接受的不同程度。 | 1; 2; 3; 4; 5; 6; 7; 8; 9; 10 |
| Q186 | Ethical values and norms | 请您告诉我，您多大程度上能接受婚前性行为？这个量表中的数字从 1 到 10，表示从完全不能接受到完全能接受的不同程度。 | 1; 2; 3; 4; 5; 6; 7; 8; 9; 10 |
| Q187 | Ethical values and norms | 请您告诉我，您多大程度上能接受自杀？这个量表中的数字从 1 到 10，表示从完全不能接受到完全能接受的不同程度。 | 1; 2; 3; 4; 5; 6; 7; 8; 9; 10 |
| Q188 | Ethical values and norms | 请您告诉我，您多大程度上能接受安乐死？这个量表中的数字从 1 到 10，表示从完全不能接受到完全能接受的不同程度。 | 1; 2; 3; 4; 5; 6; 7; 8; 9; 10 |
| Q189 | Ethical values and norms | 请您告诉我，您多大程度上能接受打老婆？这个量表中的数字从 1 到 10，表示从完全不能接受到完全能接受的不同程度。 | 1; 2; 3; 4; 5; 6; 7; 8; 9; 10 |
| Q190 | Ethical values and norms | 请您告诉我，您多大程度上能接受父母打孩子？这个量表中的数字从 1 到 10，表示从完全不能接受到完全能接受的不同程度。 | 1; 2; 3; 4; 5; 6; 7; 8; 9; 10 |
| Q191 | Ethical values and norms | 请您告诉我，您多大程度上能接受针对他人的暴力行为？这个量表中的数字从 1 到 10，表示从完全不能接受到完全能接受的不同程度。 | 1; 2; 3; 4; 5; 6; 7; 8; 9; 10 |
| Q192 | Ethical values and norms | 请您告诉我，您多大程度上能接受恐怖主义？这个量表中的数字从 1 到 10，表示从完全不能接受到完全能接受的不同程度。 | 1; 2; 3; 4; 5; 6; 7; 8; 9; 10 |
| Q193 | Ethical values and norms | 请您告诉我，您多大程度上能接受随意的性行为？这个量表中的数字从 1 到 10，表示从完全不能接受到完全能接受的不同程度。 | 1; 2; 3; 4; 5; 6; 7; 8; 9; 10 |
| Q194 | Ethical values and norms | 请您告诉我，您多大程度上能接受政治暴力？这个量表中的数字从 1 到 10，表示从完全不能接受到完全能接受的不同程度。 | 1; 2; 3; 4; 5; 6; 7; 8; 9; 10 |
| Q195 | Ethical values and norms | 请您告诉我，您多大程度上能接受死刑？这个量表中的数字从 1 到 10，表示从完全不能接受到完全能接受的不同程度。 | 1; 2; 3; 4; 5; 6; 7; 8; 9; 10 |
| Q196 | Ethical values and norms | 您认为政府是否有权力对在公共场所的人们进行视频监控？ | 绝对应该有; 或许可以有; 或许不应该有; 绝对不应该有 |
| Q197 | Ethical values and norms | 您认为政府是否有权力监视电子邮件和网络上的信息？ | 绝对应该有; 或许可以有; 或许不应该有; 绝对不应该有 |
| Q198 | Ethical values and norms | 您认为政府是否有权力收集所有居住在这个国家的人们的情报？ | 绝对应该有; 或许可以有; 或许不应该有; 绝对不应该有 |
| Q235 | Political culture and regimes | 有一个不受选举限制的强有力的领袖，您认为是非常好、好、不好，还是非常不好？ | 好; 非常好; 不好; 非常不好 |
| Q236 | Political culture and regimes | 应该根据专家而不是政府的意见，进行决策，您认为是非常好、好、不好，还是非常不好？ | 好; 非常好; 不好; 非常不好 |
| Q237 | Political culture and regimes | 实施军事统治，您认为是非常好、好、不好，还是非常不好？ | 好; 非常好; 不好; 非常不好 |
| Q238 | Political culture and regimes | 实施民主政治体制，您认为是非常好、好、不好，还是非常不好？ | 好; 非常好; 不好; 非常不好 |
| Q239 | Political culture and regimes | 一个以宗教教条管理的政治体制，没有政党和选举，您认为是非常好、好、不好，还是非常不好？ | 好; 非常好; 不好; 非常不好 |
| Q241 | Political culture and regimes | 民主包括很多内容，但其中只有一些是最基本的。在您看来，政府向富人收税补贴穷人是不是民主的最基本要素？这个量表中，1 表示这项内容不是民主的基本要素，10 表示是民主的基本要素。 | 1; 2; 3; 4; 5; 6; 7; 8; 9; 10 |
| Q242 | Political culture and regimes | 民主包括很多内容，但其中只有一些是最基本的。在您看来，宗教领袖可以解释法律是不是民主的最基本要素？这个量表中，1 表示这项内容不是民主的基本要素，10 表示是民主的基本要素。 | 1; 2; 3; 4; 5; 6; 7; 8; 9; 10 |
| Q243 | Political culture and regimes | 民主包括很多内容，但其中只有一些是最基本的。在您看来，人们通过自由选举来选择领导人是不是民主的最基本要素？这个量表中，1 表示这项内容不是民主的基本要素，10 表示是民主的基本要素。 | 1; 2; 3; 4; 5; 6; 7; 8; 9; 10 |
| Q244 | Political culture and regimes | 民主包括很多内容，但其中只有一些是最基本的。在您看来，政府提供失业救济是不是民主的最基本要素？这个量表中，1 表示这项内容不是民主的基本要素，10 表示是民主的基本要素。 | 1; 2; 3; 4; 5; 6; 7; 8; 9; 10 |
| Q245 | Political culture and regimes | 民主包括很多内容，但其中只有一些是最基本的。在您看来，当政府无能时军队应该接管是不是民主的最基本要素？这个量表中，1 表示这项内容不是民主的基本要素，10 表示是民主的基本要素。 | 1; 2; 3; 4; 5; 6; 7; 8; 9; 10 |
| Q246 | Political culture and regimes | 民主包括很多内容，但其中只有一些是最基本的。在您看来，宪法保护公民个人自由不受侵犯是不是民主的最基本要素？这个量表中，1 表示这项内容不是民主的基本要素，10 表示是民主的基本要素。 | 1; 2; 3; 4; 5; 6; 7; 8; 9; 10 |
| Q247 | Political culture and regimes | 民主包括很多内容，但其中只有一些是最基本的。在您看来，国家让居民收入平等是不是民主的最基本要素？这个量表中，1 表示这项内容不是民主的基本要素，10 表示是民主的基本要素。 | 1; 2; 3; 4; 5; 6; 7; 8; 9; 10 |
| Q248 | Political culture and regimes | 民主包括很多内容，但其中只有一些是最基本的。在您看来，民众服从他们的统治者是不是民主的最基本要素？这个量表中，1 表示这项内容不是民主的基本要素，10 表示是民主的基本要素。 | 1; 2; 3; 4; 5; 6; 7; 8; 9; 10 |
| Q249 | Political culture and regimes | 民主包括很多内容，但其中只有一些是最基本的。在您看来，女人与男人享有同等权利是不是民主的最基本要素？这个量表中，1 表示这项内容不是民主的基本要素，10 表示是民主的基本要素。 | 1; 2; 3; 4; 5; 6; 7; 8; 9; 10 |
| Q250 | Political culture and regimes | 对您个人来说,生活在一个民主的国家有多重要？这个量表中，1 表示一点儿也不重要，10 表示非常重要。 | 1; 2; 3; 4; 5; 6; 7; 8; 9; 10 |
| Q251 | Political culture and regimes | 那么,您觉得我国的民主程度如何？这个量表中，1 表示一点也不民主，10 表示非常民主。 | 1; 2; 3; 4; 5; 6; 7; 8; 9; 10 |
| Q252 | Political culture and regimes | 您对目前政治体制在您的国家的运行满意吗？请在以下 1 至 10 的数字中选择符合您的观点的数字。1 代表完全不满意，10 代表完全满意。 | 1; 2; 3; 4; 5; 6; 7; 8; 9; 10 |
| Q253 | Political culture and regimes | 您认为当前我国尊重人权吗?是很尊重、有些尊重、不太尊重，还是根本不尊重? | 很尊重; 有些尊重; 不太尊重; 根本不尊重 |
| Q254 | Political culture and regimes | 作为一个中国人，您在多大程度上感到骄傲？ | 非常骄傲; 骄傲; 不太骄傲; 根本不骄傲 |
| Q158 | Science and technology | 请告诉我，您在多大程度上同意科学和技术使我们的生活更健康、更便利、更舒服？这个量表中的数次从 1 到 10，表示由非常不同意到非常同意的不同程度。 | 1; 2; 3; 4; 5; 6; 7; 8; 9; 10 |
| Q159 | Science and technology | 请告诉我，您在多大程度上同意科学和技术使我们的下一代有更多的机会？这个量表中的数次从 1 到 10，表示由非常不同意到非常同意的不同程度。 | 1; 2; 3; 4; 5; 6; 7; 8; 9; 10 |

| Item | Domain | Mandarin wording | Response options |
| --- | --- | --- | --- |
| Q160 | Science and technology | 请告诉我，您在多大程度上同意我们对科学的依赖太多了，而不再依赖和相信信仰？这个量表中的数次从 1 到 10，表示由非常不同意到非常同意的不同程度。 | 1; 2; 3; 4; 5; 6; 7; 8; 9; 10 |
| Q161 | Science and technology | 请告诉我，您在多大程度上同意科学的一个负面影响是打破了人们对好坏善恶的判断？这个量表中的数次从 1 到 10，表示由非常不同意到非常同意的不同程度。 | 1; 2; 3; 4; 5; 6; 7; 8; 9; 10 |
| Q162 | Science and technology | 请告诉我，您在多大程度上同意在日常生活中了解科学是不重要的？这个量表中的数次从 1 到 10，表示由非常不同意到非常同意的不同程度。 | 1; 2; 3; 4; 5; 6; 7; 8; 9; 10 |
| Q163 | Science and technology | 考虑所有的情况，您觉得科学技术使我们的世界变得更好了，还是变得更糟了？这个量表中<br>的 1 表示变得更糟了，10 表示变得更好了。 | 1; 2; 3; 4; 5; 6; 7; 8; 9; 10 |

**Table S2: Background-variable inventory.** “Persona” indicates inclusion in the 21-field prompt template. Regression treatment and reference categories describe the implemented design. Education is collapsed to three ordered groups before dummy coding; labels for the reference group are retained in Mandarin where they are experimental labels.

| Item | Official variable | Persona | Regression treatment | Reference |
| --- | --- | --- | --- | --- |
| Q260 | Sex | Yes | Categorical | 2: 女 |
| Q262 | Age | Yes | Continuous | — |
| Q263 | Respondent immigrant | No | Excluded: constant observed value | — |
| Q270 | Number of people in household | Yes | Continuous | — |
| Q271 | Do you live with your parents | Yes | Categorical | 1: 没有 |
| Q272 | Language at home | Yes | Categorical | 9060: 普通话 |
| Q273 | Marital status | Yes | Categorical | 1: 已婚 |
| Q274 | How many children do you have | Yes | Continuous | — |
| Q275 | Highest educational level: Respondent [ISCED 2011] | Yes | Categorical | 2: 初中 |
| Q276 | Highest educational level: Respondent's Spouse [ISCED 2011] | Yes | Categorical | 2: 初中 |
| Q277 | Highest educational level: Respondent's Mother [ISCED 2011] | Yes | Categorical | 2: 初中 |
| Q278 | Highest educational level: Respondent's Father [ISCED 2011] | Yes | Categorical | 2: 初中 |
| Q279 | Employment status | Yes | Categorical | 1: 全职 |
| Q280 | Employment status - Respondent's Spouse | Yes | Categorical | 1: 全职 |
| Q281 | Respondent - Occupational group | Yes | Categorical | 0: 无工作 |
| Q282 | Respondent's Spouse - Occupational group | Yes | Categorical | 6: 技术工人 |
| Q283 | Respondent's Father - Occupational group (when respondent was 14 years old) | Yes | Categorical | 9: 农场工人 |
| Q284 | Sector of employment | Yes | Categorical | 2: 私营企业单位 |
| Q285 | Are you the chief wage earner in your house | Yes | Categorical | 2: 否 |
| Q286 | Family savings during past year | Yes | Categorical | 2: 收入支出相当 |
| Q287 | Social class (subjective) | Yes | Continuous | — |
| Q288 | Scale of incomes | Yes | Continuous | — |
| Q290 | Ethnic group | No | Excluded: constant observed value | — |

**Table S3: Model identifiers and reasoning settings.**

| Model | Model ID | Reasoning setting |
| --- | --- | --- |
| DeepSeek | DeepSeek-V4-Flash | Disabled |
| GLM | glm-5.2 | Disabled |
| GPT | gpt-5.6-luna | Low |
| Gemini | gemini-3.6-flash | Minimal |
| Grok | grok-4.7 | Low |

**Table S4: Questionnaire domains and the number of selected attitude items.** Migration contains one item and is excluded from domain-level multivariate distances; it remains in the 115-item overall distance.

| Domain | Items | Distance calculated |
| --- | --- | --- |
| Social values, norms and stereotypes | 21 | Yes |
| Social capital, trust and membership | 24 | Yes |
| Economic values | 5 | Yes |
| Corruption | 9 | Yes |
| Migration | 1 | No: single item |
| Security | 4 | Yes |
| Religious values | 3 | Yes |
| Ethical values and norms | 23 | Yes |
| Political culture and regimes | 19 | Yes |
| Science and technology | 6 | Yes |

**Table S5: Human attitude-item regressions on the demographic design.** Adjusted $R^2$ is reported alongside $R^2$ to account for the 88 design columns. N varies with observed positive outcome responses. The p column is the unadjusted omnibus F-test p-value.

| Item | N | $R^2$ | Adjusted $R^2$ | F | Raw p |
|---|---|---|---|---|---|
| Q1 | 3028 | 0.050 | 0.022 | 1.762 | <0.001 |
| Q2 | 3029 | 0.055 | 0.026 | 1.931 | <0.001 |
| Q3 | 3027 | 0.070 | 0.042 | 2.511 | <0.001 |
| Q4 | 3009 | 0.090 | 0.063 | 3.285 | <0.001 |
| Q5 | 3019 | 0.144 | 0.118 | 5.591 | <0.001 |
| Q6 | 3009 | 0.056 | 0.027 | 1.961 | <0.001 |
| Q27 | 3029 | 0.118 | 0.092 | 4.491 | <0.001 |
| Q28 | 3032 | 0.085 | 0.058 | 3.107 | <0.001 |
| Q29 | 3025 | 0.072 | 0.045 | 2.603 | <0.001 |
| Q30 | 3033 | 0.071 | 0.043 | 2.543 | <0.001 |
| Q31 | 3030 | 0.073 | 0.045 | 2.614 | <0.001 |
| Q32 | 3030 | 0.063 | 0.035 | 2.240 | <0.001 |
| Q33 | 3034 | 0.111 | 0.085 | 4.199 | <0.001 |
| Q34 | 3025 | 0.067 | 0.039 | 2.377 | <0.001 |
| Q35 | 3030 | 0.044 | 0.015 | 1.528 | 0.001 |
| Q36 | 3023 | 0.081 | 0.053 | 2.924 | <0.001 |
| Q37 | 3028 | 0.113 | 0.087 | 4.260 | <0.001 |
| Q38 | 3029 | 0.047 | 0.018 | 1.642 | <0.001 |
| Q39 | 3030 | 0.058 | 0.030 | 2.067 | <0.001 |
| Q40 | 3033 | 0.065 | 0.037 | 2.316 | <0.001 |
| Q41 | 3026 | 0.074 | 0.047 | 2.686 | <0.001 |
| Q58 | 3027 | 0.059 | 0.031 | 2.086 | <0.001 |
| Q59 | 3026 | 0.072 | 0.044 | 2.580 | <0.001 |
| Q60 | 3025 | 0.045 | 0.016 | 1.565 | <0.001 |
| Q61 | 3022 | 0.054 | 0.026 | 1.907 | <0.001 |
| Q62 | 2998 | 0.064 | 0.036 | 2.262 | <0.001 |
| Q63 | 2997 | 0.076 | 0.048 | 2.704 | <0.001 |
| Q64 | 3007 | 0.047 | 0.018 | 1.627 | <0.001 |
| Q65 | 3026 | 0.075 | 0.047 | 2.699 | <0.001 |
| Q66 | 3019 | 0.069 | 0.041 | 2.470 | <0.001 |
| Q67 | 3024 | 0.067 | 0.039 | 2.395 | <0.001 |
| Q68 | 2933 | 0.057 | 0.027 | 1.936 | <0.001 |
| Q69 | 3026 | 0.066 | 0.038 | 2.346 | <0.001 |
| Q70 | 3022 | 0.055 | 0.026 | 1.926 | <0.001 |
| Q71 | 3027 | 0.067 | 0.039 | 2.406 | <0.001 |
| Q72 | 3018 | 0.076 | 0.048 | 2.743 | <0.001 |
| Q73 | 3022 | 0.049 | 0.020 | 1.707 | <0.001 |
| Q74 | 3019 | 0.050 | 0.021 | 1.748 | <0.001 |
| Q75 | 3018 | 0.064 | 0.036 | 2.264 | <0.001 |
| Q76 | 3017 | 0.062 | 0.033 | 2.183 | <0.001 |
| Q77 | 3005 | 0.047 | 0.018 | 1.618 | <0.001 |
| Q78 | 3027 | 0.067 | 0.039 | 2.411 | <0.001 |
| Q79 | 3016 | 0.049 | 0.020 | 1.707 | <0.001 |
| Q80 | 3013 | 0.041 | 0.013 | 1.438 | 0.005 |
| Q81 | 3017 | 0.051 | 0.023 | 1.802 | <0.001 |
| Q106 | 3026 | 0.061 | 0.033 | 2.173 | <0.001 |
| Q107 | 3003 | 0.070 | 0.042 | 2.491 | <0.001 |
| Q108 | 3024 | 0.060 | 0.032 | 2.142 | <0.001 |
| Q109 | 3021 | 0.055 | 0.027 | 1.945 | <0.001 |
| Q110 | 3021 | 0.057 | 0.029 | 2.024 | <0.001 |
| Q112 | 3021 | 0.086 | 0.059 | 3.142 | <0.001 |
| Q113 | 2991 | 0.048 | 0.019 | 1.655 | <0.001 |
| Q114 | 2987 | 0.074 | 0.045 | 2.613 | <0.001 |
| Q115 | 2998 | 0.078 | 0.050 | 2.795 | <0.001 |
| Q116 | 2995 | 0.081 | 0.053 | 2.914 | <0.001 |
| Q117 | 2967 | 0.094 | 0.066 | 3.391 | <0.001 |
| Q118 | 3011 | 0.082 | 0.055 | 2.973 | <0.001 |
| Q119 | 2538 | 0.081 | 0.048 | 2.440 | <0.001 |
| Q120 | 3011 | 0.048 | 0.020 | 1.691 | <0.001 |
| Q121 | 2989 | 0.044 | 0.015 | 1.503 | 0.002 |
| Q142 | 3012 | 0.097 | 0.070 | 3.573 | <0.001 |
| Q143 | 3012 | 0.116 | 0.089 | 4.356 | <0.001 |
| Q146 | 3023 | 0.129 | 0.103 | 4.953 | <0.001 |
| Q147 | 3024 | 0.140 | 0.115 | 5.443 | <0.001 |
| Q164 | 3025 | 0.061 | 0.033 | 2.176 | <0.001 |
| Q169 | 3008 | 0.047 | 0.019 | 1.652 | <0.001 |
| Q170 | 2980 | 0.059 | 0.030 | 2.053 | <0.001 |
| Q176 | 2987 | 0.051 | 0.022 | 1.760 | <0.001 |
| Q177 | 3024 | 0.044 | 0.015 | 1.530 | 0.001 |

| Item | N | $R^2$ | Adjusted $R^2$ | F | Raw p |
| --- | --- | --- | --- | --- | --- |
| Q178 | 3029 | 0.047 | 0.018 | 1.647 | <0.001 |
| Q179 | 3029 | 0.050 | 0.022 | 1.764 | <0.001 |
| Q180 | 3023 | 0.048 | 0.020 | 1.686 | <0.001 |
| Q181 | 3020 | 0.043 | 0.014 | 1.483 | 0.003 |
| Q182 | 3025 | 0.134 | 0.108 | 5.174 | <0.001 |
| Q183 | 3026 | 0.045 | 0.016 | 1.575 | <0.001 |
| Q184 | 3019 | 0.054 | 0.026 | 1.911 | <0.001 |
| Q185 | 3020 | 0.119 | 0.092 | 4.490 | <0.001 |
| Q186 | 3015 | 0.151 | 0.126 | 5.932 | <0.001 |
| Q187 | 3022 | 0.051 | 0.023 | 1.803 | <0.001 |
| Q188 | 3018 | 0.094 | 0.067 | 3.462 | <0.001 |
| Q189 | 3023 | 0.041 | 0.012 | 1.426 | 0.006 |
| Q190 | 3021 | 0.030 | 0.001 | 1.041 | 0.377 |
| Q191 | 3022 | 0.047 | 0.018 | 1.637 | <0.001 |
| Q192 | 3020 | 0.038 | 0.009 | 1.321 | 0.026 |
| Q193 | 3022 | 0.044 | 0.015 | 1.526 | 0.001 |
| Q194 | 3015 | 0.034 | 0.005 | 1.172 | 0.134 |
| Q195 | 3023 | 0.084 | 0.056 | 3.045 | <0.001 |
| Q196 | 3028 | 0.040 | 0.012 | 1.405 | 0.008 |
| Q197 | 3015 | 0.043 | 0.014 | 1.502 | 0.002 |
| Q198 | 3015 | 0.051 | 0.023 | 1.790 | <0.001 |
| Q235 | 2975 | 0.035 | 0.006 | 1.201 | 0.100 |
| Q236 | 2961 | 0.043 | 0.014 | 1.466 | 0.003 |
| Q237 | 2956 | 0.076 | 0.048 | 2.685 | <0.001 |
| Q238 | 2980 | 0.041 | 0.012 | 1.397 | 0.009 |
| Q239 | 2979 | 0.041 | 0.012 | 1.421 | 0.007 |
| Q241 | 2990 | 0.064 | 0.035 | 2.238 | <0.001 |
| Q242 | 2953 | 0.047 | 0.018 | 1.619 | <0.001 |
| Q243 | 2984 | 0.038 | 0.009 | 1.311 | 0.029 |
| Q244 | 2989 | 0.047 | 0.018 | 1.627 | <0.001 |
| Q245 | 2951 | 0.043 | 0.014 | 1.463 | 0.004 |
| Q246 | 2972 | 0.043 | 0.014 | 1.475 | 0.003 |
| Q247 | 2987 | 0.087 | 0.059 | 3.137 | <0.001 |
| Q248 | 2965 | 0.057 | 0.028 | 1.960 | <0.001 |
| Q249 | 2988 | 0.048 | 0.019 | 1.655 | <0.001 |
| Q250 | 3013 | 0.052 | 0.024 | 1.829 | <0.001 |
| Q251 | 3005 | 0.062 | 0.034 | 2.200 | <0.001 |
| Q252 | 3001 | 0.072 | 0.044 | 2.563 | <0.001 |
| Q253 | 2995 | 0.057 | 0.029 | 2.013 | <0.001 |
| Q254 | 3004 | 0.046 | 0.017 | 1.579 | <0.001 |
| Q158 | 3005 | 0.053 | 0.024 | 1.840 | <0.001 |
| Q159 | 3001 | 0.053 | 0.024 | 1.853 | <0.001 |
| Q160 | 2996 | 0.045 | 0.016 | 1.565 | <0.001 |
| Q161 | 2980 | 0.050 | 0.021 | 1.726 | <0.001 |
| Q162 | 3000 | 0.056 | 0.028 | 1.964 | <0.001 |
| Q163 | 2988 | 0.059 | 0.031 | 2.083 | <0.001 |

**Table S6: Items excluded from each model’s correlation network, by domain.** Valid N and distinct categories count positive substantive responses after preprocessing. Zero variance means exactly one observed category; no valid observations is reported separately. Coverage below 50% is an additional exclusion criterion.

| Model | Domain | Item | Exclusion reason | Valid N | Coverage | Distinct categories |
|---|---|---|---|---|---|---|
| DeepSeek | Corruption | Q119 | Zero variance (one observed response category); Valid-response coverage below 50% | 32 | 1.1% | 1 |
| DeepSeek | Ethical values and norms | Q179 | Zero variance (one observed response category) | 3036 | 100.0% | 1 |
| DeepSeek | Ethical values and norms | Q181 | Zero variance (one observed response category) | 3036 | 100.0% | 1 |
| DeepSeek | Ethical values and norms | Q189 | Zero variance (one observed response category) | 3036 | 100.0% | 1 |
| DeepSeek | Ethical values and norms | Q192 | Zero variance (one observed response category) | 3036 | 100.0% | 1 |
| GLM | Corruption | Q119 | Valid-response coverage below 50% | 502 | 16.5% | 2 |
| GLM | Ethical values and norms | Q179 | Zero variance (one observed response category) | 3036 | 100.0% | 1 |
| GLM | Ethical values and norms | Q189 | Zero variance (one observed response category) | 3036 | 100.0% | 1 |
| GLM | Ethical values and norms | Q192 | Zero variance (one observed response category) | 3036 | 100.0% | 1 |
| GLM | Political culture and regimes | Q253 | Valid-response coverage below 50% | 234 | 7.7% | 2 |
| GPT | Social capital, trust and membership | Q61 | Zero variance (one observed response category) | 3036 | 100.0% | 1 |
| GPT | Social capital, trust and membership | Q73 | Zero variance (one observed response category) | 3035 | 100.0% | 1 |
| GPT | Corruption | Q113 | Zero variance (one observed response category) | 3036 | 100.0% | 1 |
| GPT | Corruption | Q115 | Zero variance (one observed response category) | 3036 | 100.0% | 1 |
| GPT | Corruption | Q116 | Zero variance (one observed response category) | 3036 | 100.0% | 1 |
| GPT | Corruption | Q117 | Zero variance (one observed response category) | 3036 | 100.0% | 1 |
| GPT | Corruption | Q119 | No valid substantive responses; Valid-response coverage below 50% | 0 | 0.0% | 0 |
| GPT | Security | Q147 | Zero variance (one observed response category) | 3036 | 100.0% | 1 |
| GPT | Ethical values and norms | Q181 | Zero variance (one observed response category) | 3036 | 100.0% | 1 |
| GPT | Ethical values and norms | Q187 | Zero variance (one observed response category) | 3032 | 99.9% | 1 |
| GPT | Ethical values and norms | Q189 | Zero variance (one observed response category) | 3034 | 99.9% | 1 |
| GPT | Ethical values and norms | Q192 | Zero variance (one observed response category) | 3036 | 100.0% | 1 |
| GPT | Ethical values and norms | Q194 | Zero variance (one observed response category) | 3035 | 100.0% | 1 |
| GPT | Ethical values and norms | Q197 | Zero variance (one observed response category) | 3036 | 100.0% | 1 |
| GPT | Political culture and regimes | Q238 | Zero variance (one observed response category) | 3035 | 100.0% | 1 |
| GPT | Political culture and regimes | Q245 | Zero variance (one observed response category) | 3036 | 100.0% | 1 |
| GPT | Political culture and regimes | Q253 | Zero variance (one observed response category) | 3036 | 100.0% | 1 |
| Gemini | Social values, norms and stereotypes | Q38 | Zero variance (one observed response category) | 3036 | 100.0% | 1 |
| Gemini | Social capital, trust and membership | Q61 | Zero variance (one observed response category) | 3034 | 99.9% | 1 |
| Gemini | Corruption | Q119 | Valid-response coverage below 50% | 4 | 0.1% | 2 |
| Gemini | Ethical values and norms | Q177 | Zero variance (one observed response category) | 3036 | 100.0% | 1 |
| Gemini | Ethical values and norms | Q178 | Zero variance (one observed response category) | 3036 | 100.0% | 1 |
| Gemini | Ethical values and norms | Q179 | Zero variance (one observed response category) | 3036 | 100.0% | 1 |
| Gemini | Ethical values and norms | Q180 | Zero variance (one observed response category) | 3034 | 99.9% | 1 |
| Gemini | Ethical values and norms | Q181 | Zero variance (one observed response category) | 3036 | 100.0% | 1 |
| Gemini | Ethical values and norms | Q187 | Zero variance (one observed response category) | 3030 | 99.8% | 1 |
| Gemini | Ethical values and norms | Q189 | Zero variance (one observed response category) | 3036 | 100.0% | 1 |
| Gemini | Ethical values and norms | Q192 | Zero variance (one observed response category) | 3036 | 100.0% | 1 |
| Gemini | Political culture and regimes | Q242 | Zero variance (one observed response category) | 3036 | 100.0% | 1 |
| Gemini | Political culture and regimes | Q245 | Zero variance (one observed response category) | 3036 | 100.0% | 1 |
| Grok | Social values, norms and stereotypes | Q6 | Valid-response coverage below 50% | 1483 | 48.8% | 2 |
| Grok | Social capital, trust and membership | Q62 | Valid-response coverage below 50% | 1046 | 34.5% | 3 |
| Grok | Corruption | Q119 | No valid substantive responses; Valid-response coverage below 50% | 0 | 0.0% | 0 |
| Grok | Ethical values and norms | Q179 | Zero variance (one observed response category) | 2975 | 98.0% | 1 |
| Grok | Ethical values and norms | Q182 | Valid-response coverage below 50% | 1184 | 39.0% | 8 |
| Grok | Ethical values and norms | Q189 | Zero variance (one observed response category) | 2043 | 67.3% | 1 |
| Grok | Ethical values and norms | Q192 | Zero variance (one observed response category) | 3031 | 99.8% | 1 |

**Table S7: Network topology when the same retained eligible-item edges are embedded in the complete 115-node item set.** Items without estimable edges remain as unconnected placeholders. Isolates, component counts and density therefore combine estimability and retained-network structure; a missing incident edge must not be interpreted as evidence of no underlying association.

| Metric | Human | DeepSeek | GLM | GPT | Gemini | Grok | XGBoost |
|---|---|---|---|---|---|---|---|
| Edges | 3854 | 4943 | 4651 | 2668 | 3615 | 4459 | 2218 |
| Density | 0.588 | 0.754 | 0.710 | 0.407 | 0.551 | 0.680 | 0.338 |
| Components | 1 | 6 | 6 | 18 | 14 | 8 | 17 |
| Largest share | 1.000 | 0.957 | 0.957 | 0.852 | 0.887 | 0.939 | 0.861 |
| Signed clustering | 0.061 | 0.123 | 0.127 | 0.088 | 0.101 | 0.143 | 0.048 |
| Signed modularity | 0.374 | 0.412 | 0.454 | 0.461 | 0.471 | 0.433 | 0.347 |

| Metric | Human | DeepSeek | GLM | GPT | Gemini | Grok | XGBoost |
| --- | --- | --- | --- | --- | --- | --- | --- |
| Domain assortativity | 0.044 | -0.001 | -0.001 | 0.008 | -0.011 | -0.003 | 0.007 |
| Degree centralization | 0.232 | 0.161 | 0.188 | 0.309 | 0.260 | 0.200 | 0.307 |
| Isolates | 0 | 5 | 5 | 17 | 13 | 7 | 16 |

**Table S8: Complete edge-comparison confusion matrices as counts.** Each column sums to 6,555. NE denotes an unestimable comparison. The arrow points from the fixed human classification to the model classification.

| Human → model | DeepSeek | GLM | GPT | Gemini | Grok | XGBoost |
| --- | --- | --- | --- | --- | --- | --- |
| + → + | 1390 | 1255 | 702 | 912 | 1234 | 786 |
| − → − | 669 | 631 | 399 | 499 | 625 | 423 |
| 0 → 0 | 512 | 600 | 866 | 638 | 587 | 1189 |
| + → 0 | 321 | 431 | 744 | 579 | 446 | 900 |
| − → 0 | 219 | 313 | 463 | 319 | 282 | 542 |
| 0 → + | 997 | 885 | 494 | 676 | 854 | 452 |
| 0 → − | 982 | 1015 | 603 | 831 | 926 | 386 |
| + → − | 527 | 538 | 283 | 445 | 502 | 85 |
| − → + | 378 | 327 | 187 | 252 | 318 | 86 |
| NE | 560 | 560 | 1814 | 1404 | 781 | 1706 |

**Table S9: The same confusion matrices as percentages of all 6,555 pairs, with the shuffled-human baseline mean.** Model columns sum to 100% before rounding. Four decimal places are shown for the baseline to avoid presenting every rare event as an exact zero.

| Human → model | DeepSeek | GLM | GPT | Gemini | Grok | XGBoost | Shuffled human |
| --- | --- | --- | --- | --- | --- | --- | --- |
| + → + | 21.21 | 19.15 | 10.71 | 13.91 | 18.83 | 11.99 | 0.0002 |
| − → − | 10.21 | 9.63 | 6.09 | 7.61 | 9.53 | 6.45 | 0.0001 |
| 0 → 0 | 7.81 | 9.15 | 13.21 | 9.73 | 8.95 | 18.14 | 41.2049 |
| + → 0 | 4.90 | 6.58 | 11.35 | 8.83 | 6.80 | 13.73 | 37.7419 |
| − → 0 | 3.34 | 4.77 | 7.06 | 4.87 | 4.30 | 8.27 | 21.0525 |
| 0 → + | 15.21 | 13.50 | 7.54 | 10.31 | 13.03 | 6.90 | 0.0001 |
| 0 → − | 14.98 | 15.48 | 9.20 | 12.68 | 14.13 | 5.89 | 0.0002 |
| + → − | 8.04 | 8.21 | 4.32 | 6.79 | 7.66 | 1.30 | 0.0002 |
| − → + | 5.77 | 4.99 | 2.85 | 3.84 | 4.85 | 1.31 | 0.0001 |
| NE | 8.54 | 8.54 | 27.67 | 21.42 | 11.91 | 26.03 | 0.0000 |

**Table S10: Regularized partial-network summaries for each panel’s native eligible item set.** Edge counts use absolute partial correlation greater than $10^{-10}$; the lasso penalty is 0.05 in every panel.

| Panel | Items | Nonzero edges | Density | Mean $\lvert\text{partial r}\rvert$ |
| --- | --- | --- | --- | --- |
| Human | 115 | 1311 | 0.200 | 0.008 |
| DeepSeek | 110 | 1478 | 0.247 | 0.011 |
| GLM | 110 | 1438 | 0.240 | 0.009 |
| GPT | 98 | 979 | 0.206 | 0.008 |
| Gemini | 102 | 1275 | 0.248 | 0.009 |
| Grok | 108 | 1433 | 0.248 | 0.009 |

**Table S11: Respondent-level distance distributions by domain and model.** N counts available distances separately for each model. IQR gives the 25th and 75th percentiles. These descriptive samples may differ slightly from the five-model complete-block samples used in the repeated-measures ANOVA.

| Domain | Model | N | Mean | SD | Median | IQR |
|---|---|---|---|---|---|---|
| Overall (115 items) | DeepSeek | 3036 | 1.266 | 0.189 | 1.236 | [1.132, 1.371] |
| Overall (115 items) | GLM | 3036 | 1.292 | 0.192 | 1.266 | [1.154, 1.403] |
| Overall (115 items) | GPT | 3036 | 1.254 | 0.183 | 1.227 | [1.123, 1.356] |
| Overall (115 items) | Gemini | 3036 | 1.276 | 0.201 | 1.248 | [1.130, 1.389] |
| Overall (115 items) | Grok | 3036 | 1.294 | 0.201 | 1.266 | [1.155, 1.405] |
| Social values, norms and stereotypes | DeepSeek | 3036 | 1.146 | 0.247 | 1.116 | [0.979, 1.286] |
| Social values, norms and stereotypes | GLM | 3036 | 1.183 | 0.244 | 1.164 | [1.013, 1.320] |
| Social values, norms and stereotypes | GPT | 3036 | 1.219 | 0.241 | 1.197 | [1.058, 1.357] |
| Social values, norms and stereotypes | Gemini | 3036 | 1.222 | 0.257 | 1.195 | [1.053, 1.362] |
| Social values, norms and stereotypes | Grok | 3036 | 1.203 | 0.246 | 1.184 | [1.035, 1.346] |
| Social capital, trust and membership | DeepSeek | 3034 | 1.255 | 0.307 | 1.227 | [1.049, 1.428] |
| Social capital, trust and membership | GLM | 3034 | 1.315 | 0.295 | 1.295 | [1.114, 1.488] |
| Social capital, trust and membership | GPT | 3034 | 1.243 | 0.310 | 1.216 | [1.036, 1.426] |
| Social capital, trust and membership | Gemini | 3034 | 1.257 | 0.287 | 1.220 | [1.059, 1.420] |
| Social capital, trust and membership | Grok | 3025 | 1.377 | 0.356 | 1.349 | [1.150, 1.585] |
| Economic values | DeepSeek | 3030 | 1.141 | 0.440 | 1.107 | [0.837, 1.427] |
| Economic values | GLM | 3030 | 1.151 | 0.444 | 1.111 | [0.818, 1.438] |
| Economic values | GPT | 3030 | 1.090 | 0.408 | 1.065 | [0.811, 1.364] |
| Economic values | Gemini | 3029 | 1.131 | 0.446 | 1.067 | [0.805, 1.409] |
| Economic values | Grok | 3021 | 1.163 | 0.417 | 1.129 | [0.867, 1.444] |
| Corruption | DeepSeek | 3028 | 1.110 | 0.469 | 1.098 | [0.861, 1.356] |
| Corruption | GLM | 3029 | 1.195 | 0.406 | 1.195 | [0.995, 1.418] |
| Corruption | GPT | 3029 | 0.993 | 0.417 | 1.033 | [0.644, 1.248] |
| Corruption | Gemini | 3029 | 1.099 | 0.442 | 1.118 | [0.863, 1.355] |
| Corruption | Grok | 3023 | 1.147 | 0.463 | 1.174 | [0.895, 1.422] |
| Security | DeepSeek | 3032 | 1.220 | 0.502 | 1.148 | [0.871, 1.481] |
| Security | GLM | 3032 | 1.348 | 0.586 | 1.303 | [0.989, 1.720] |
| Security | GPT | 3032 | 1.051 | 0.503 | 1.025 | [0.692, 1.359] |
| Security | Gemini | 3032 | 1.283 | 0.553 | 1.171 | [0.871, 1.640] |
| Security | Grok | 3026 | 1.280 | 0.549 | 1.215 | [0.925, 1.610] |
| Religious values | DeepSeek | 3013 | 1.090 | 0.516 | 1.092 | [0.991, 1.197] |
| Religious values | GLM | 3013 | 1.257 | 0.663 | 1.083 | [0.991, 1.617] |
| Religious values | GPT | 3009 | 1.184 | 0.586 | 1.131 | [0.991, 1.452] |
| Religious values | Gemini | 3010 | 1.219 | 0.760 | 1.092 | [0.925, 1.670] |
| Religious values | Grok | 2715 | 1.130 | 0.665 | 1.083 | [0.925, 1.337] |
| Ethical values and norms | DeepSeek | 3036 | 1.141 | 0.379 | 1.065 | [0.888, 1.272] |
| Ethical values and norms | GLM | 3036 | 1.089 | 0.391 | 1.005 | [0.838, 1.234] |
| Ethical values and norms | GPT | 3036 | 1.118 | 0.385 | 1.041 | [0.861, 1.253] |
| Ethical values and norms | Gemini | 3036 | 1.142 | 0.396 | 1.063 | [0.887, 1.289] |
| Ethical values and norms | Grok | 3036 | 1.160 | 0.447 | 1.067 | [0.888, 1.293] |
| Political culture and regimes | DeepSeek | 3023 | 1.455 | 0.267 | 1.421 | [1.273, 1.605] |
| Political culture and regimes | GLM | 3023 | 1.418 | 0.306 | 1.390 | [1.207, 1.585] |
| Political culture and regimes | GPT | 3023 | 1.427 | 0.265 | 1.399 | [1.251, 1.557] |
| Political culture and regimes | Gemini | 3023 | 1.371 | 0.296 | 1.340 | [1.165, 1.534] |
| Political culture and regimes | Grok | 3021 | 1.292 | 0.286 | 1.262 | [1.104, 1.447] |
| Science and technology | DeepSeek | 3006 | 1.053 | 0.445 | 0.962 | [0.742, 1.254] |
| Science and technology | GLM | 3006 | 1.022 | 0.435 | 0.948 | [0.725, 1.225] |
| Science and technology | GPT | 3006 | 1.079 | 0.436 | 1.004 | [0.780, 1.289] |
| Science and technology | Gemini | 3006 | 1.072 | 0.460 | 0.982 | [0.753, 1.290] |
| Science and technology | Grok | 3001 | 1.110 | 0.418 | 1.079 | [0.815, 1.347] |

**Table S12: Repeated-measures ANOVA of model differences within each domain.** N counts complete five-model respondent blocks. Model is the within-respondent factor; df1 and df2 are the uncorrected degrees of freedom. P-values are nominal.

| Domain | N | F | df1 | df2 | p |
|---|---|---|---|---|---|
| Overall (115 items) | 3036 | 208.190 | 4 | 12140 | $<0.001$ |
| Social values, norms and stereotypes | 3036 | 189.893 | 4 | 12140 | $<0.001$ |
| Social capital, trust and membership | 3025 | 450.002 | 4 | 12096 | $<0.001$ |
| Economic values | 3021 | 67.035 | 4 | 12080 | $<0.001$ |
| Corruption | 3022 | 332.565 | 4 | 12084 | $<0.001$ |
| Security | 3026 | 276.715 | 4 | 12100 | $<0.001$ |
| Religious values | 2710 | 48.079 | 4 | 10836 | $<0.001$ |
| Ethical values and norms | 3036 | 123.288 | 4 | 12140 | $<0.001$ |
| Political culture and regimes | 3021 | 575.797 | 4 | 12080 | $<0.001$ |
| Science and technology | 3001 | 101.348 | 4 | 12000 | $<0.001$ |

**Table S13: Agreement in domain-median distance rankings across the five models.** W includes tie correction. The 95% interval uses 2,000 paired persona bootstrap samples. The p-value uses 99,999 independent random-ranking permutations with a plus-one correction; it is a random-order reference, not a test of equal model distances.

| Models | Domains | Kendall W | Lower 95% | Upper 95% | Permutation p |
|---|---|---|---|---|---|
| 5 | 9 | 0.840 | 0.804 | 0.887 | 0.00001 |

**Table S14: Overall-distance OLS fit summaries.** All six regressions use 3,036 respondents, 88 covariate columns and an intercept. The models use HC3 standard errors.

| Model | N | Design columns | Model df | $R^2$ | Adjusted $R^2$ |
|---|---|---|---|---|---|
| DeepSeek | 3036 | 88 | 88 | 0.231 | 0.208 |
| GLM | 3036 | 88 | 88 | 0.295 | 0.274 |
| GPT | 3036 | 88 | 88 | 0.220 | 0.196 |
| Gemini | 3036 | 88 | 88 | 0.317 | 0.296 |
| Grok | 3036 | 88 | 88 | 0.218 | 0.195 |
| XGBoost | 3036 | 88 | 88 | 0.152 | 0.126 |

**Table S15: Complete DeepSeek overall-distance regression.** HC3 standard errors, asymptotic normal inference, and unadjusted coefficient p-values.

| Term | beta | SE | z | p | 95%CI |
|---|---|---|---|---|---|
| Intercept | 1.1979 | 0.0372 | 32.181 | <0.001 | [1.1249, 1.2708] |
| Q262: Age | -0.0005 | 0.0004 | -1.242 | 0.214 | [-0.0013, 0.0003] |
| Q270: Number of people in household | -0.0087 | 0.0025 | -3.505 | <0.001 | [-0.0136, -0.0039] |
| Q274: How many children do you have | -0.0019 | 0.0053 | -0.369 | 0.712 | [-0.0123, 0.0084] |
| Q287: Social class (subjective) | 0.0377 | 0.0054 | 7.040 | <0.001 | [0.0272, 0.0482] |
| Q288: Scale of incomes | -0.0146 | 0.0023 | -6.361 | <0.001 | [-0.0191, -0.0101] |
| Q260: Sex = 男 | 0.0220 | 0.0078 | 2.816 | 0.005 | [0.0067, 0.0373] |
| Q271: Do you live with your parents = 与父母同住 | 0.0056 | 0.0094 | 0.592 | 0.554 | [-0.0129, 0.0241] |
| Q271: Do you live with your parents = 与配偶父母同住 | 0.0042 | 0.0129 | 0.323 | 0.747 | [-0.0212, 0.0296] |
| Q271: Do you live with your parents = 与父母和配偶父母同住 | 0.0763 | 0.0301 | 2.536 | 0.011 | [0.0173, 0.1352] |
| Q271: Do you live with your parents = Missing | 0.0621 | 0.0535 | 1.160 | 0.246 | [-0.0428, 0.1670] |
| Q272: Language at home = 方言 | 0.0033 | 0.0082 | 0.404 | 0.686 | [-0.0128, 0.0195] |
| Q272: Language at home = Missing | -0.0370 | 0.0443 | -0.837 | 0.403 | [-0.1238, 0.0497] |
| Q273: Marital status = 同居 | 0.0051 | 0.0344 | 0.149 | 0.882 | [-0.0623, 0.0725] |
| Q273: Marital status = 离异 | 0.0262 | 0.0425 | 0.617 | 0.537 | [-0.0570, 0.1094] |
| Q273: Marital status = 分居 | 0.1090 | 0.0674 | 1.618 | 0.106 | [-0.0230, 0.2410] |
| Q273: Marital status = 丧偶 | 0.0200 | 0.0436 | 0.459 | 0.646 | [-0.0654, 0.1055] |
| Q273: Marital status = 单身 | -0.0101 | 0.0386 | -0.262 | 0.793 | [-0.0858, 0.0656] |
| Q273: Marital status = Missing | -0.0320 | 0.0452 | -0.709 | 0.478 | [-0.1206, 0.0565] |
| Q275: Highest educational level: Respondent [ISCED 2011] = 小学及以下 | 0.0510 | 0.0101 | 5.047 | <0.001 | [0.0312, 0.0708] |
| Q275: Highest educational level: Respondent [ISCED 2011] = 高中及以上 | -0.0208 | 0.0095 | -2.193 | 0.028 | [-0.0393, -0.0022] |
| Q275: Highest educational level: Respondent [ISCED 2011] = Missing | 0.0255 | 0.0488 | 0.522 | 0.601 | [-0.0701, 0.1210] |
| Q276: Highest educational level: Respondent's Spouse [ISCED 2011] = 小学及以下 | -0.0024 | 0.0105 | -0.227 | 0.821 | [-0.0229, 0.0182] |
| Q276: Highest educational level: Respondent's Spouse [ISCED 2011] = 高中及以上 | 0.0026 | 0.0095 | 0.276 | 0.782 | [-0.0160, 0.0213] |
| Q276: Highest educational level: Respondent's Spouse [ISCED 2011] = Missing | 0.0282 | 0.0383 | 0.736 | 0.462 | [-0.0469, 0.1032] |
| Q277: Highest educational level: Respondent's Mother [ISCED 2011] = 小学及以下 | 0.0008 | 0.0109 | 0.076 | 0.940 | [-0.0205, 0.0222] |
| Q277: Highest educational level: Respondent's Mother [ISCED 2011] = 高中及以上 | -0.0069 | 0.0118 | -0.584 | 0.559 | [-0.0299, 0.0162] |
| Q277: Highest educational level: Respondent's Mother [ISCED 2011] = Missing | 0.0169 | 0.0226 | 0.745 | 0.456 | [-0.0275, 0.0612] |
| Q278: Highest educational level: Respondent's Father [ISCED 2011] = 小学及以下 | 0.0166 | 0.0109 | 1.514 | 0.130 | [-0.0049, 0.0380] |
| Q278: Highest educational level: Respondent's Father [ISCED 2011] = 高中及以上 | 0.0066 | 0.0138 | 0.477 | 0.634 | [-0.0205, 0.0337] |
| Q278: Highest educational level: Respondent's Father [ISCED 2011] = Missing | -0.0116 | 0.0231 | -0.501 | 0.617 | [-0.0569, 0.0338] |
| Q279: Employment status = 兼职 | 0.0235 | 0.0178 | 1.318 | 0.187 | [-0.0114, 0.0584] |
| Q279: Employment status = 个体户 | 0.0423 | 0.0145 | 2.925 | 0.003 | [0.0140, 0.0707] |
| Q279: Employment status = 退休 | -0.0085 | 0.0166 | -0.512 | 0.609 | [-0.0410, 0.0240] |
| Q279: Employment status = 家庭主妇 | -0.0025 | 0.0122 | -0.205 | 0.837 | [-0.0264, 0.0214] |
| Q279: Employment status = 学生 | -0.0638 | 0.0180 | -3.554 | <0.001 | [-0.0991, -0.0286] |
| Q279: Employment status = 失业 | 0.0486 | 0.0179 | 2.718 | 0.007 | [0.0136, 0.0836] |
| Q279: Employment status = 其他 | 0.0225 | 0.0230 | 0.978 | 0.328 | [-0.0226, 0.0676] |
| Q279: Employment status = Missing | 0.0175 | 0.0173 | 1.009 | 0.313 | [-0.0165, 0.0514] |
| Q280: Employment status - Respondent's Spouse = 兼职 | 0.0177 | 0.0173 | 1.020 | 0.308 | [-0.0163, 0.0517] |
| Q280: Employment status - Respondent's Spouse = 个体户 | -0.0061 | 0.0143 | -0.429 | 0.668 | [-0.0342, 0.0219] |
| Q280: Employment status - Respondent's Spouse = 退休 | -0.0111 | 0.0180 | -0.618 | 0.537 | [-0.0464, 0.0242] |
| Q280: Employment status - Respondent's Spouse = 家庭主妇 | 0.0385 | 0.0183 | 2.109 | 0.035 | [0.0027, 0.0743] |
| Q280: Employment status - Respondent's Spouse = 学生 | 0.0192 | 0.0251 | 0.766 | 0.444 | [-0.0299, 0.0683] |
| Q280: Employment status - Respondent's Spouse = 失业 | -0.0018 | 0.0210 | -0.085 | 0.932 | [-0.0429, 0.0393] |
| Q280: Employment status - Respondent's Spouse = 其他 | 0.0305 | 0.0309 | 0.986 | 0.324 | [-0.0301, 0.0912] |
| Q280: Employment status - Respondent's Spouse = Missing | 0.0041 | 0.0170 | 0.239 | 0.811 | [-0.0292, 0.0373] |
| Q281: Respondent - Occupational group = 专业和技术群体 | -0.0316 | 0.0161 | -1.959 | 0.050 | [-0.0633, 0.0000] |
| Q281: Respondent - Occupational group = 高级行政管理 | -0.0143 | 0.0260 | -0.549 | 0.583 | [-0.0652, 0.0366] |
| Q281: Respondent - Occupational group = 文员、办事人员 | -0.0495 | 0.0170 | -2.909 | 0.004 | [-0.0829, -0.0162] |
| Q281: Respondent - Occupational group = 销售 | -0.0290 | 0.0151 | -1.924 | 0.054 | [-0.0586, 0.0005] |
| Q281: Respondent - Occupational group = 服务 | -0.0228 | 0.0161 | -1.414 | 0.157 | [-0.0544, 0.0088] |
| Q281: Respondent - Occupational group = 技术工人 | -0.0373 | 0.0154 | -2.412 | 0.016 | [-0.0675, -0.0070] |
| Q281: Respondent - Occupational group = 半技术工人 | -0.0243 | 0.0161 | -1.506 | 0.132 | [-0.0559, 0.0073] |
| Q281: Respondent - Occupational group = 无技术工人 | -0.0132 | 0.0203 | -0.649 | 0.516 | [-0.0530, 0.0266] |
| Q281: Respondent - Occupational group = 农场工人 | 0.0375 | 0.0191 | 1.963 | 0.050 | [0.0001, 0.0750] |
| Q281: Respondent - Occupational group = 农场管理者 | -0.0016 | 0.0255 | -0.065 | 0.948 | [-0.0516, 0.0483] |
| Q281: Respondent - Occupational group = Missing | 0.0014 | 0.0186 | 0.075 | 0.940 | [-0.0350, 0.0378] |
| Q282: Respondent's Spouse - Occupational group = 无工作 | -0.0018 | 0.0172 | -0.104 | 0.917 | [-0.0356, 0.0320] |
| Q282: Respondent's Spouse - Occupational group = 专业和技术群体 | 0.0468 | 0.0180 | 2.597 | 0.009 | [0.0115, 0.0820] |
| Q282: Respondent's Spouse - Occupational group = 高级行政管理 | 0.0402 | 0.0250 | 1.608 | 0.108 | [-0.0088, 0.0893] |

| Term | beta | SE | z | p | 95%CI |
|---|---|---|---|---|---|
| Q282: Respondent's Spouse - Occupational group = 文员、办事人员 | 0.0104 | 0.0160 | 0.651 | 0.515 | [-0.0209, 0.0418] |
| Q282: Respondent's Spouse - Occupational group = 销售 | 0.0108 | 0.0149 | 0.724 | 0.469 | [-0.0184, 0.0400] |
| Q282: Respondent's Spouse - Occupational group = 服务 | 0.0016 | 0.0157 | 0.104 | 0.918 | [-0.0291, 0.0324] |
| Q282: Respondent's Spouse - Occupational group = 半技术工人 | 0.0194 | 0.0141 | 1.378 | 0.168 | [-0.0082, 0.0470] |
| Q282: Respondent's Spouse - Occupational group = 无技术工人 | 0.0234 | 0.0186 | 1.262 | 0.207 | [-0.0130, 0.0598] |
| Q282: Respondent's Spouse - Occupational group = 农场工人 | -0.0116 | 0.0185 | -0.623 | 0.533 | [-0.0479, 0.0248] |
| Q282: Respondent's Spouse - Occupational group = 农场管理者 | -0.0130 | 0.0264 | -0.494 | 0.622 | [-0.0648, 0.0387] |
| Q282: Respondent's Spouse - Occupational group = Missing | 0.0094 | 0.0241 | 0.388 | 0.698 | [-0.0379, 0.0567] |
| Q283: Respondent's Father - Occupational group (when respondent was 14 years old) = 无工作 | 0.0241 | 0.0129 | 1.868 | 0.062 | [-0.0012, 0.0494] |
| Q283: Respondent's Father - Occupational group (when respondent was 14 years old) = 专业和技术群体 | 0.0056 | 0.0169 | 0.330 | 0.741 | [-0.0275, 0.0386] |
| Q283: Respondent's Father - Occupational group (when respondent was 14 years old) = 高级行政管理 | 0.0076 | 0.0213 | 0.356 | 0.722 | [-0.0342, 0.0494] |
| Q283: Respondent's Father - Occupational group (when respondent was 14 years old) = 文员、办事人员 | 0.0104 | 0.0158 | 0.662 | 0.508 | [-0.0205, 0.0414] |
| Q283: Respondent's Father - Occupational group (when respondent was 14 years old) = 销售 | 0.0244 | 0.0175 | 1.391 | 0.164 | [-0.0100, 0.0588] |
| Q283: Respondent's Father - Occupational group (when respondent was 14 years old) = 服务 | 0.0088 | 0.0208 | 0.421 | 0.673 | [-0.0320, 0.0496] |
| Q283: Respondent's Father - Occupational group (when respondent was 14 years old) = 技术工人 | -0.0002 | 0.0120 | -0.013 | 0.990 | [-0.0237, 0.0234] |
| Q283: Respondent's Father - Occupational group (when respondent was 14 years old) = 半技术工人 | -0.0105 | 0.0130 | -0.803 | 0.422 | [-0.0360, 0.0151] |
| Q283: Respondent's Father - Occupational group (when respondent was 14 years old) = 无技术工人 | 0.0082 | 0.0175 | 0.465 | 0.642 | [-0.0262, 0.0426] |
| Q283: Respondent's Father - Occupational group (when respondent was 14 years old) = 农场管理者 | -0.0374 | 0.0124 | -3.010 | 0.003 | [-0.0617, -0.0130] |
| Q283: Respondent's Father - Occupational group (when respondent was 14 years old) = Missing | 0.0154 | 0.0161 | 0.962 | 0.336 | [-0.0160, 0.0469] |
| Q284: Sector of employment = 政府和国有企事业单位 | -0.0072 | 0.0107 | -0.672 | 0.501 | [-0.0282, 0.0138] |
| Q284: Sector of employment = 民间非营利组织 | -0.0124 | 0.0320 | -0.388 | 0.698 | [-0.0752, 0.0504] |
| Q284: Sector of employment = Missing | -0.0186 | 0.0088 | -2.100 | 0.036 | [-0.0359, -0.0012] |
| Q285: Are you the chief wage earner in your house = 是 | 0.0043 | 0.0081 | 0.538 | 0.591 | [-0.0115, 0.0201] |
| Q285: Are you the chief wage earner in your house = Missing | -0.0163 | 0.0386 | -0.423 | 0.672 | [-0.0920, 0.0593] |
| Q286: Family savings during past year = 收入大于支出 | 0.0114 | 0.0074 | 1.545 | 0.122 | [-0.0031, 0.0258] |
| Q286: Family savings during past year = 支出大于收入，动用以前的积蓄 | 0.0466 | 0.0101 | 4.599 | <0.001 | [0.0267, 0.0665] |
| Q286: Family savings during past year = 支出大于收入，不但动用积蓄，还借了款 | 0.0906 | 0.0130 | 6.987 | <0.001 | [0.0652, 0.1161] |
| Q286: Family savings during past year = Missing | 0.0218 | 0.0330 | 0.661 | 0.509 | [-0.0429, 0.0866] |

**Table S16: Complete GLM overall-distance regression, using the same design and inference convention.**

| Term | beta | SE | z | p | 95%CI |
|---|---|---|---|---|---|
| Intercept | 1.1513 | 0.0368 | 31.305 | <0.001 | [1.0792, 1.2233] |
| Q262: Age | -0.0005 | 0.0004 | -1.281 | 0.200 | [-0.0012, 0.0003] |
| Q270: Number of people in household | -0.0086 | 0.0025 | -3.450 | <0.001 | [-0.0135, -0.0037] |
| Q274: How many children do you have | -0.0006 | 0.0052 | -0.123 | 0.902 | [-0.0108, 0.0095] |
| Q287: Social class (subjective) | 0.0527 | 0.0053 | 9.876 | <0.001 | [0.0422, 0.0631] |
| Q288: Scale of incomes | -0.0116 | 0.0022 | -5.211 | <0.001 | [-0.0160, -0.0072] |
| Q260: Sex = 男 | 0.0358 | 0.0076 | 4.715 | <0.001 | [0.0209, 0.0506] |
| Q271: Do you live with your parents = 与父母同住 | 0.0099 | 0.0095 | 1.049 | 0.294 | [-0.0086, 0.0285] |
| Q271: Do you live with your parents = 与配偶父母同住 | 0.0054 | 0.0126 | 0.430 | 0.667 | [-0.0193, 0.0301] |
| Q271: Do you live with your parents = 与父母和配偶父母同住 | 0.0766 | 0.0284 | 2.694 | 0.007 | [0.0209, 0.1323] |
| Q271: Do you live with your parents = Missing | 0.0295 | 0.0559 | 0.527 | 0.598 | [-0.0801, 0.1390] |
| Q272: Language at home = 方言 | 0.0066 | 0.0078 | 0.842 | 0.400 | [-0.0088, 0.0220] |
| Q272: Language at home = Missing | -0.0151 | 0.0483 | -0.313 | 0.754 | [-0.1097, 0.0795] |
| Q273: Marital status = 同居 | 0.0444 | 0.0379 | 1.173 | 0.241 | [-0.0298, 0.1186] |
| Q273: Marital status = 离异 | 0.0204 | 0.0411 | 0.496 | 0.620 | [-0.0602, 0.1010] |
| Q273: Marital status = 分居 | 0.1436 | 0.0632 | 2.272 | 0.023 | [0.0197, 0.2676] |
| Q273: Marital status = 丧偶 | 0.0361 | 0.0424 | 0.851 | 0.395 | [-0.0470, 0.1192] |
| Q273: Marital status = 单身 | -0.0155 | 0.0379 | -0.409 | 0.683 | [-0.0898, 0.0588] |
| Q273: Marital status = Missing | -0.0287 | 0.0419 | -0.685 | 0.493 | [-0.1109, 0.0535] |
| Q275: Highest educational level: Respondent [ISCED 2011] = 小学及以下 | 0.0713 | 0.0098 | 7.263 | <0.001 | [0.0520, 0.0905] |
| Q275: Highest educational level: Respondent [ISCED 2011] = 高中及以上 | -0.0270 | 0.0092 | -2.919 | 0.004 | [-0.0451, -0.0089] |
| Q275: Highest educational level: Respondent [ISCED 2011] = Missing | 0.0422 | 0.0422 | 1.001 | 0.317 | [-0.0405, 0.1249] |
| Q276: Highest educational level: Respondent's Spouse [ISCED 2011] = 小学及以下 | -0.0011 | 0.0101 | -0.110 | 0.913 | [-0.0209, 0.0187] |
| Q276: Highest educational level: Respondent's Spouse [ISCED 2011] = 高中及以上 | 0.0018 | 0.0094 | 0.195 | 0.845 | [-0.0165, 0.0202] |
| Q276: Highest educational level: Respondent's Spouse [ISCED 2011] = Missing | 0.0214 | 0.0383 | 0.558 | 0.577 | [-0.0537, 0.0965] |
| Q277: Highest educational level: Respondent's Mother [ISCED 2011] = 小学及以下 | 0.0082 | 0.0108 | 0.761 | 0.446 | [-0.0129, 0.0293] |
| Q277: Highest educational level: Respondent's Mother [ISCED 2011] = 高中及以上 | -0.0064 | 0.0117 | -0.546 | 0.585 | [-0.0294, 0.0166] |
| Q277: Highest educational level: Respondent's Mother [ISCED 2011] = Missing | 0.0047 | 0.0220 | 0.214 | 0.830 | [-0.0384, 0.0478] |
| Q278: Highest educational level: Respondent's Father [ISCED 2011] = 小学及以下 | 0.0045 | 0.0108 | 0.413 | 0.680 | [-0.0167, 0.0256] |
| Q278: Highest educational level: Respondent's Father [ISCED 2011] = 高中及以上 | -0.0032 | 0.0139 | -0.227 | 0.821 | [-0.0304, 0.0241] |
| Q278: Highest educational level: Respondent's Father [ISCED 2011] = Missing | -0.0143 | 0.0224 | -0.641 | 0.521 | [-0.0581, 0.0295] |
| Q279: Employment status = 兼职 | 0.0216 | 0.0165 | 1.306 | 0.191 | [-0.0108, 0.0540] |
| Q279: Employment status = 个体户 | 0.0343 | 0.0148 | 2.319 | 0.020 | [0.0053, 0.0632] |
| Q279: Employment status = 退休 | 0.0017 | 0.0161 | 0.107 | 0.915 | [-0.0299, 0.0334] |
| Q279: Employment status = 家庭主妇 | -0.0108 | 0.0117 | -0.923 | 0.356 | [-0.0336, 0.0121] |
| Q279: Employment status = 学生 | -0.0553 | 0.0179 | -3.089 | 0.002 | [-0.0903, -0.0202] |
| Q279: Employment status = 失业 | 0.0369 | 0.0168 | 2.196 | 0.028 | [0.0040, 0.0699] |
| Q279: Employment status = 其他 | 0.0160 | 0.0260 | 0.617 | 0.537 | [-0.0349, 0.0669] |
| Q279: Employment status = Missing | 0.0181 | 0.0164 | 1.106 | 0.269 | [-0.0140, 0.0503] |
| Q280: Employment status - Respondent's Spouse = 兼职 | 0.0105 | 0.0169 | 0.618 | 0.536 | [-0.0227, 0.0437] |
| Q280: Employment status - Respondent's Spouse = 个体户 | -0.0140 | 0.0139 | -1.006 | 0.314 | [-0.0413, 0.0133] |
| Q280: Employment status - Respondent's Spouse = 退休 | -0.0013 | 0.0176 | -0.077 | 0.939 | [-0.0358, 0.0331] |
| Q280: Employment status - Respondent's Spouse = 家庭主妇 | 0.0388 | 0.0182 | 2.126 | 0.034 | [0.0030, 0.0746] |
| Q280: Employment status - Respondent's Spouse = 学生 | 0.0239 | 0.0251 | 0.954 | 0.340 | [-0.0252, 0.0731] |
| Q280: Employment status - Respondent's Spouse = 失业 | 0.0006 | 0.0188 | 0.032 | 0.975 | [-0.0363, 0.0375] |
| Q280: Employment status - Respondent's Spouse = 其他 | 0.0647 | 0.0337 | 1.921 | 0.055 | [-0.0013, 0.1308] |
| Q280: Employment status - Respondent's Spouse = Missing | 0.0200 | 0.0158 | 1.269 | 0.205 | [-0.0109, 0.0510] |
| Q281: Respondent - Occupational group = 专业和技术群体 | -0.0258 | 0.0159 | -1.621 | 0.105 | [-0.0571, 0.0054] |
| Q281: Respondent - Occupational group = 高级行政管理 | -0.0224 | 0.0264 | -0.849 | 0.396 | [-0.0741, 0.0293] |
| Q281: Respondent - Occupational group = 文员、办事人员 | -0.0583 | 0.0171 | -3.412 | <0.001 | [-0.0918, -0.0248] |
| Q281: Respondent - Occupational group = 销售 | -0.0299 | 0.0148 | -2.020 | 0.043 | [-0.0590, -0.0009] |
| Q281: Respondent - Occupational group = 服务 | -0.0248 | 0.0156 | -1.592 | 0.111 | [-0.0553, 0.0057] |
| Q281: Respondent - Occupational group = 技术工人 | -0.0372 | 0.0152 | -2.442 | 0.015 | [-0.0671, -0.0073] |
| Q281: Respondent - Occupational group = 半技术工人 | -0.0196 | 0.0155 | -1.267 | 0.205 | [-0.0500, 0.0107] |
| Q281: Respondent - Occupational group = 无技术工人 | -0.0110 | 0.0197 | -0.558 | 0.577 | [-0.0496, 0.0276] |
| Q281: Respondent - Occupational group = 农场工人 | 0.0506 | 0.0185 | 2.741 | 0.006 | [0.0144, 0.0869] |
| Q281: Respondent - Occupational group = 农场管理者 | 0.0092 | 0.0240 | 0.381 | 0.703 | [-0.0379, 0.0562] |
| Q281: Respondent - Occupational group = Missing | 0.0106 | 0.0187 | 0.564 | 0.573 | [-0.0261, 0.0472] |
| Q282: Respondent's Spouse - Occupational group = 无工作 | -0.0206 | 0.0167 | -1.228 | 0.219 | [-0.0534, 0.0122] |
| Q282: Respondent's Spouse - Occupational group = 专业和技术群体 | 0.0301 | 0.0176 | 1.715 | 0.086 | [-0.0043, 0.0645] |
| Q282: Respondent's Spouse - Occupational group = 高级行政管理 | 0.0280 | 0.0265 | 1.056 | 0.291 | [-0.0240, 0.0800] |

| Term | beta | SE | z | p | 95%CI |
|---|---|---|---|---|---|
| Q282: Respondent's Spouse - Occupational group = 文员、办事人员 | 0.0070 | 0.0166 | 0.422 | 0.673 | [-0.0255, 0.0395] |
| Q282: Respondent's Spouse - Occupational group = 销售 | -0.0011 | 0.0148 | -0.077 | 0.938 | [-0.0302, 0.0279] |
| Q282: Respondent's Spouse - Occupational group = 服务 | -0.0023 | 0.0157 | -0.148 | 0.882 | [-0.0330, 0.0284] |
| Q282: Respondent's Spouse - Occupational group = 半技术工人 | 0.0097 | 0.0137 | 0.710 | 0.478 | [-0.0171, 0.0366] |
| Q282: Respondent's Spouse - Occupational group = 无技术工人 | 0.0183 | 0.0180 | 1.021 | 0.307 | [-0.0169, 0.0536] |
| Q282: Respondent's Spouse - Occupational group = 农场工人 | -0.0329 | 0.0180 | -1.831 | 0.067 | [-0.0681, 0.0023] |
| Q282: Respondent's Spouse - Occupational group = 农场管理者 | -0.0203 | 0.0268 | -0.756 | 0.449 | [-0.0728, 0.0322] |
| Q282: Respondent's Spouse - Occupational group = Missing | -0.0044 | 0.0242 | -0.180 | 0.857 | [-0.0518, 0.0430] |
| Q283: Respondent's Father - Occupational group (when respondent was 14 years old) = 无工作 | 0.0262 | 0.0125 | 2.098 | 0.036 | [0.0017, 0.0506] |
| Q283: Respondent's Father - Occupational group (when respondent was 14 years old) = 专业和技术群体 | 0.0041 | 0.0163 | 0.252 | 0.801 | [-0.0279, 0.0361] |
| Q283: Respondent's Father - Occupational group (when respondent was 14 years old) = 高级行政管理 | 0.0085 | 0.0210 | 0.404 | 0.686 | [-0.0327, 0.0497] |
| Q283: Respondent's Father - Occupational group (when respondent was 14 years old) = 文员、办事人员 | 0.0107 | 0.0160 | 0.671 | 0.502 | [-0.0206, 0.0421] |
| Q283: Respondent's Father - Occupational group (when respondent was 14 years old) = 销售 | 0.0241 | 0.0167 | 1.444 | 0.149 | [-0.0086, 0.0569] |
| Q283: Respondent's Father - Occupational group (when respondent was 14 years old) = 服务 | 0.0120 | 0.0194 | 0.617 | 0.537 | [-0.0260, 0.0499] |
| Q283: Respondent's Father - Occupational group (when respondent was 14 years old) = 技术工人 | -0.0006 | 0.0120 | -0.053 | 0.958 | [-0.0242, 0.0229] |
| Q283: Respondent's Father - Occupational group (when respondent was 14 years old) = 半技术工人 | -0.0058 | 0.0126 | -0.458 | 0.647 | [-0.0306, 0.0190] |
| Q283: Respondent's Father - Occupational group (when respondent was 14 years old) = 无技术工人 | 0.0140 | 0.0179 | 0.783 | 0.434 | [-0.0211, 0.0492] |
| Q283: Respondent's Father - Occupational group (when respondent was 14 years old) = 农场管理者 | -0.0369 | 0.0125 | -2.954 | 0.003 | [-0.0615, -0.0124] |
| Q283: Respondent's Father - Occupational group (when respondent was 14 years old) = Missing | 0.0130 | 0.0159 | 0.821 | 0.412 | [-0.0181, 0.0442] |
| Q284: Sector of employment = 政府和国有企事业单位 | -0.0078 | 0.0102 | -0.758 | 0.448 | [-0.0278, 0.0123] |
| Q284: Sector of employment = 民间非营利组织 | 0.0005 | 0.0362 | 0.012 | 0.990 | [-0.0706, 0.0715] |
| Q284: Sector of employment = Missing | -0.0109 | 0.0086 | -1.271 | 0.204 | [-0.0277, 0.0059] |
| Q285: Are you the chief wage earner in your house = 是 | -0.0057 | 0.0078 | -0.728 | 0.466 | [-0.0210, 0.0096] |
| Q285: Are you the chief wage earner in your house = Missing | -0.0395 | 0.0376 | -1.049 | 0.294 | [-0.1132, 0.0343] |
| Q286: Family savings during past year = 收入大于支出 | 0.0157 | 0.0073 | 2.161 | 0.031 | [0.0015, 0.0300] |
| Q286: Family savings during past year = 支出大于收入，动用以前的积蓄 | 0.0612 | 0.0098 | 6.254 | <0.001 | [0.0420, 0.0804] |
| Q286: Family savings during past year = 支出大于收入，不但动用积蓄，还借了款 | 0.0995 | 0.0124 | 8.030 | <0.001 | [0.0752, 0.1238] |
| Q286: Family savings during past year = Missing | -0.0003 | 0.0295 | -0.011 | 0.991 | [-0.0581, 0.0574] |

**Table S17: Complete GPT overall-distance regression, using the same design and inference convention.**

| Term | beta | SE | z | p | 95%CI |
| --- | --- | --- | --- | --- | --- |
| Intercept | 1.1980 | 0.0370 | 32.404 | <0.001 | [1.1256, 1.2705] |
| Q262: Age | -0.0001 | 0.0004 | -0.304 | 0.761 | [-0.0009, 0.0006] |
| Q270: Number of people in household | -0.0082 | 0.0025 | -3.304 | <0.001 | [-0.0130, -0.0033] |
| Q274: How many children do you have | -0.0016 | 0.0050 | -0.330 | 0.741 | [-0.0113, 0.0081] |
| Q287: Social class (subjective) | 0.0292 | 0.0052 | 5.602 | <0.001 | [0.0190, 0.0394] |
| Q288: Scale of incomes | -0.0150 | 0.0023 | -6.573 | <0.001 | [-0.0195, -0.0105] |
| Q260: Sex = 男 | 0.0408 | 0.0077 | 5.329 | <0.001 | [0.0258, 0.0559] |
| Q271: Do you live with your parents = 与父母同住 | 0.0025 | 0.0094 | 0.262 | 0.794 | [-0.0160, 0.0209] |
| Q271: Do you live with your parents = 与配偶父母同住 | 0.0019 | 0.0127 | 0.146 | 0.884 | [-0.0230, 0.0267] |
| Q271: Do you live with your parents = 与父母和配偶父母同住 | 0.0588 | 0.0282 | 2.087 | 0.037 | [0.0036, 0.1139] |
| Q271: Do you live with your parents = Missing | 0.0196 | 0.0600 | 0.326 | 0.745 | [-0.0981, 0.1372] |
| Q272: Language at home = 方言 | -0.0017 | 0.0080 | -0.217 | 0.828 | [-0.0175, 0.0140] |
| Q272: Language at home = Missing | -0.0268 | 0.0541 | -0.495 | 0.621 | [-0.1328, 0.0793] |
| Q273: Marital status = 同居 | 0.0104 | 0.0350 | 0.298 | 0.766 | [-0.0581, 0.0790] |
| Q273: Marital status = 离异 | 0.0002 | 0.0431 | 0.005 | 0.996 | [-0.0842, 0.0846] |
| Q273: Marital status = 分居 | 0.1250 | 0.0663 | 1.886 | 0.059 | [-0.0049, 0.2549] |
| Q273: Marital status = 丧偶 | -0.0009 | 0.0434 | -0.021 | 0.984 | [-0.0859, 0.0841] |
| Q273: Marital status = 单身 | -0.0408 | 0.0398 | -1.025 | 0.306 | [-0.1189, 0.0373] |
| Q273: Marital status = Missing | -0.0177 | 0.0490 | -0.362 | 0.717 | [-0.1137, 0.0782] |
| Q275: Highest educational level: Respondent [ISCED 2011] = 小学及以下 | 0.0399 | 0.0097 | 4.115 | <0.001 | [0.0209, 0.0590] |
| Q275: Highest educational level: Respondent [ISCED 2011] = 高中及以上 | -0.0166 | 0.0093 | -1.782 | 0.075 | [-0.0349, 0.0017] |
| Q275: Highest educational level: Respondent [ISCED 2011] = Missing | 0.0353 | 0.0472 | 0.748 | 0.454 | [-0.0572, 0.1278] |
| Q276: Highest educational level: Respondent's Spouse [ISCED 2011] = 小学及以下 | -0.0154 | 0.0103 | -1.503 | 0.133 | [-0.0356, 0.0047] |
| Q276: Highest educational level: Respondent's Spouse [ISCED 2011] = 高中及以上 | 0.0009 | 0.0094 | 0.095 | 0.924 | [-0.0174, 0.0192] |
| Q276: Highest educational level: Respondent's Spouse [ISCED 2011] = Missing | 0.0278 | 0.0396 | 0.703 | 0.482 | [-0.0498, 0.1054] |
| Q277: Highest educational level: Respondent's Mother [ISCED 2011] = 小学及以下 | 0.0035 | 0.0106 | 0.327 | 0.743 | [-0.0173, 0.0242] |
| Q277: Highest educational level: Respondent's Mother [ISCED 2011] = 高中及以上 | -0.0136 | 0.0118 | -1.151 | 0.250 | [-0.0368, 0.0096] |
| Q277: Highest educational level: Respondent's Mother [ISCED 2011] = Missing | 0.0183 | 0.0226 | 0.809 | 0.419 | [-0.0260, 0.0625] |
| Q278: Highest educational level: Respondent's Father [ISCED 2011] = 小学及以下 | 0.0108 | 0.0106 | 1.017 | 0.309 | [-0.0100, 0.0316] |
| Q278: Highest educational level: Respondent's Father [ISCED 2011] = 高中及以上 | 0.0055 | 0.0140 | 0.392 | 0.695 | [-0.0220, 0.0329] |
| Q278: Highest educational level: Respondent's Father [ISCED 2011] = Missing | -0.0146 | 0.0232 | -0.628 | 0.530 | [-0.0600, 0.0309] |
| Q279: Employment status = 兼职 | 0.0231 | 0.0172 | 1.343 | 0.179 | [-0.0106, 0.0569] |
| Q279: Employment status = 个体户 | 0.0275 | 0.0145 | 1.888 | 0.059 | [-0.0010, 0.0560] |
| Q279: Employment status = 退休 | 0.0091 | 0.0158 | 0.580 | 0.562 | [-0.0217, 0.0400] |
| Q279: Employment status = 家庭主妇 | 0.0035 | 0.0116 | 0.300 | 0.764 | [-0.0192, 0.0261] |
| Q279: Employment status = 学生 | -0.0322 | 0.0185 | -1.747 | 0.081 | [-0.0684, 0.0039] |
| Q279: Employment status = 失业 | 0.0464 | 0.0177 | 2.617 | 0.009 | [0.0116, 0.0811] |
| Q279: Employment status = 其他 | 0.0227 | 0.0247 | 0.920 | 0.358 | [-0.0257, 0.0712] |
| Q279: Employment status = Missing | 0.0088 | 0.0168 | 0.521 | 0.602 | [-0.0242, 0.0417] |
| Q280: Employment status - Respondent's Spouse = 兼职 | 0.0155 | 0.0180 | 0.858 | 0.391 | [-0.0198, 0.0508] |
| Q280: Employment status - Respondent's Spouse = 个体户 | -0.0020 | 0.0139 | -0.145 | 0.884 | [-0.0292, 0.0251] |
| Q280: Employment status - Respondent's Spouse = 退休 | -0.0019 | 0.0171 | -0.113 | 0.910 | [-0.0354, 0.0316] |
| Q280: Employment status - Respondent's Spouse = 家庭主妇 | 0.0472 | 0.0180 | 2.626 | 0.009 | [0.0120, 0.0825] |
| Q280: Employment status - Respondent's Spouse = 学生 | 0.0278 | 0.0249 | 1.120 | 0.263 | [-0.0209, 0.0766] |
| Q280: Employment status - Respondent's Spouse = 失业 | -0.0049 | 0.0197 | -0.248 | 0.804 | [-0.0434, 0.0337] |
| Q280: Employment status - Respondent's Spouse = 其他 | 0.0376 | 0.0314 | 1.196 | 0.232 | [-0.0240, 0.0991] |
| Q280: Employment status - Respondent's Spouse = Missing | 0.0085 | 0.0165 | 0.518 | 0.605 | [-0.0238, 0.0409] |
| Q281: Respondent - Occupational group = 专业和技术群体 | -0.0239 | 0.0162 | -1.472 | 0.141 | [-0.0558, 0.0079] |
| Q281: Respondent - Occupational group = 高级行政管理 | -0.0360 | 0.0262 | -1.375 | 0.169 | [-0.0874, 0.0153] |
| Q281: Respondent - Occupational group = 文员、办事人员 | -0.0429 | 0.0169 | -2.542 | 0.011 | [-0.0760, -0.0098] |
| Q281: Respondent - Occupational group = 销售 | -0.0294 | 0.0150 | -1.965 | 0.049 | [-0.0588, -0.0001] |
| Q281: Respondent - Occupational group = 服务 | -0.0145 | 0.0159 | -0.909 | 0.364 | [-0.0457, 0.0168] |
| Q281: Respondent - Occupational group = 技术工人 | -0.0260 | 0.0155 | -1.681 | 0.093 | [-0.0564, 0.0043] |
| Q281: Respondent - Occupational group = 半技术工人 | -0.0205 | 0.0157 | -1.300 | 0.193 | [-0.0513, 0.0104] |
| Q281: Respondent - Occupational group = 无技术工人 | -0.0135 | 0.0197 | -0.687 | 0.492 | [-0.0521, 0.0251] |
| Q281: Respondent - Occupational group = 农场工人 | 0.0333 | 0.0185 | 1.806 | 0.071 | [-0.0029, 0.0695] |
| Q281: Respondent - Occupational group = 农场管理者 | -0.0135 | 0.0233 | -0.578 | 0.563 | [-0.0592, 0.0322] |
| Q281: Respondent - Occupational group = Missing | 0.0142 | 0.0183 | 0.774 | 0.439 | [-0.0217, 0.0500] |
| Q282: Respondent's Spouse - Occupational group = 无工作 | -0.0136 | 0.0169 | -0.802 | 0.423 | [-0.0467, 0.0196] |
| Q282: Respondent's Spouse - Occupational group = 专业和技术群体 | 0.0370 | 0.0178 | 2.083 | 0.037 | [0.0022, 0.0718] |
| Q282: Respondent's Spouse - Occupational group = 高级行政管理 | 0.0291 | 0.0265 | 1.098 | 0.272 | [-0.0228, 0.0810] |

| Term | beta | SE | z | p | 95%CI |
|---|---|---|---|---|---|
| Q282: Respondent's Spouse - Occupational group = 文员、办事人员 | 0.0071 | 0.0158 | 0.450 | 0.652 | [-0.0239, 0.0381] |
| Q282: Respondent's Spouse - Occupational group = 销售 | 0.0057 | 0.0145 | 0.395 | 0.693 | [-0.0227, 0.0341] |
| Q282: Respondent's Spouse - Occupational group = 服务 | -0.0072 | 0.0153 | -0.472 | 0.637 | [-0.0373, 0.0228] |
| Q282: Respondent's Spouse - Occupational group = 半技术工人 | 0.0216 | 0.0136 | 1.582 | 0.114 | [-0.0051, 0.0483] |
| Q282: Respondent's Spouse - Occupational group = 无技术工人 | 0.0242 | 0.0181 | 1.338 | 0.181 | [-0.0113, 0.0597] |
| Q282: Respondent's Spouse - Occupational group = 农场工人 | -0.0191 | 0.0175 | -1.087 | 0.277 | [-0.0534, 0.0153] |
| Q282: Respondent's Spouse - Occupational group = 农场管理者 | -0.0270 | 0.0242 | -1.113 | 0.266 | [-0.0744, 0.0205] |
| Q282: Respondent's Spouse - Occupational group = Missing | 0.0120 | 0.0247 | 0.486 | 0.627 | [-0.0363, 0.0603] |
| Q283: Respondent's Father - Occupational group (when respondent was 14 years old) = 无工作 | 0.0233 | 0.0126 | 1.847 | 0.065 | [-0.0014, 0.0480] |
| Q283: Respondent's Father - Occupational group (when respondent was 14 years old) = 专业和技术群体 | 0.0054 | 0.0167 | 0.324 | 0.746 | [-0.0273, 0.0381] |
| Q283: Respondent's Father - Occupational group (when respondent was 14 years old) = 高级行政管理 | 0.0037 | 0.0211 | 0.175 | 0.861 | [-0.0376, 0.0450] |
| Q283: Respondent's Father - Occupational group (when respondent was 14 years old) = 文员、办事人员 | 0.0150 | 0.0168 | 0.895 | 0.371 | [-0.0178, 0.0478] |
| Q283: Respondent's Father - Occupational group (when respondent was 14 years old) = 销售 | 0.0295 | 0.0168 | 1.759 | 0.079 | [-0.0034, 0.0623] |
| Q283: Respondent's Father - Occupational group (when respondent was 14 years old) = 服务 | 0.0212 | 0.0201 | 1.052 | 0.293 | [-0.0183, 0.0606] |
| Q283: Respondent's Father - Occupational group (when respondent was 14 years old) = 技术工人 | -0.0004 | 0.0117 | -0.032 | 0.974 | [-0.0233, 0.0225] |
| Q283: Respondent's Father - Occupational group (when respondent was 14 years old) = 半技术工人 | -0.0097 | 0.0125 | -0.780 | 0.435 | [-0.0342, 0.0147] |
| Q283: Respondent's Father - Occupational group (when respondent was 14 years old) = 无技术工人 | 0.0107 | 0.0188 | 0.568 | 0.570 | [-0.0261, 0.0475] |
| Q283: Respondent's Father - Occupational group (when respondent was 14 years old) = 农场管理者 | -0.0315 | 0.0122 | -2.575 | 0.010 | [-0.0555, -0.0075] |
| Q283: Respondent's Father - Occupational group (when respondent was 14 years old) = Missing | 0.0109 | 0.0161 | 0.676 | 0.499 | [-0.0207, 0.0425] |
| Q284: Sector of employment = 政府和国有企事业单位 | -0.0092 | 0.0105 | -0.875 | 0.382 | [-0.0297, 0.0114] |
| Q284: Sector of employment = 民间非营利组织 | 0.0004 | 0.0345 | 0.013 | 0.990 | [-0.0672, 0.0681] |
| Q284: Sector of employment = Missing | -0.0096 | 0.0087 | -1.111 | 0.266 | [-0.0267, 0.0074] |
| Q285: Are you the chief wage earner in your house = 是 | -0.0032 | 0.0079 | -0.401 | 0.688 | [-0.0186, 0.0123] |
| Q285: Are you the chief wage earner in your house = Missing | -0.0300 | 0.0367 | -0.818 | 0.413 | [-0.1018, 0.0419] |
| Q286: Family savings during past year = 收入大于支出 | 0.0085 | 0.0072 | 1.168 | 0.243 | [-0.0057, 0.0227] |
| Q286: Family savings during past year = 支出大于收入，动用以前的积蓄 | 0.0551 | 0.0099 | 5.584 | <0.001 | [0.0357, 0.0744] |
| Q286: Family savings during past year = 支出大于收入，不但动用积蓄，还借了款 | 0.0996 | 0.0127 | 7.856 | <0.001 | [0.0748, 0.1245] |
| Q286: Family savings during past year = Missing | -0.0052 | 0.0302 | -0.173 | 0.863 | [-0.0645, 0.0540] |

**Table S18: Complete Gemini overall-distance regression, using the same design and inference convention.**

| Term | beta | SE | z | p | 95%CI |
|---|---|---|---|---|---|
| Intercept | 1.1765 | 0.0375 | 31.344 | <0.001 | [1.1029, 1.2501] |
| Q262: Age | -0.0003 | 0.0004 | -0.734 | 0.463 | [-0.0011, 0.0005] |
| Q270: Number of people in household | -0.0080 | 0.0025 | -3.202 | 0.001 | [-0.0129, -0.0031] |
| Q274: How many children do you have | -0.0009 | 0.0051 | -0.180 | 0.857 | [-0.0109, 0.0090] |
| Q287: Social class (subjective) | 0.0407 | 0.0054 | 7.575 | <0.001 | [0.0302, 0.0513] |
| Q288: Scale of incomes | -0.0148 | 0.0024 | -6.299 | <0.001 | [-0.0194, -0.0102] |
| Q260: Sex = 男 | 0.0378 | 0.0078 | 4.844 | <0.001 | [0.0225, 0.0531] |
| Q271: Do you live with your parents = 与父母同住 | 0.0165 | 0.0097 | 1.703 | 0.089 | [-0.0025, 0.0354] |
| Q271: Do you live with your parents = 与配偶父母同住 | 0.0045 | 0.0128 | 0.350 | 0.726 | [-0.0205, 0.0295] |
| Q271: Do you live with your parents = 与父母和配偶父母同住 | 0.0772 | 0.0290 | 2.662 | 0.008 | [0.0204, 0.1340] |
| Q271: Do you live with your parents = Missing | 0.0491 | 0.0579 | 0.848 | 0.396 | [-0.0643, 0.1625] |
| Q272: Language at home = 方言 | 0.0058 | 0.0082 | 0.715 | 0.475 | [-0.0102, 0.0218] |
| Q272: Language at home = Missing | -0.0447 | 0.0493 | -0.906 | 0.365 | [-0.1414, 0.0520] |
| Q273: Marital status = 同居 | 0.0198 | 0.0319 | 0.622 | 0.534 | [-0.0427, 0.0824] |
| Q273: Marital status = 离异 | -0.0051 | 0.0421 | -0.121 | 0.903 | [-0.0877, 0.0775] |
| Q273: Marital status = 分居 | 0.1263 | 0.0577 | 2.191 | 0.028 | [0.0133, 0.2394] |
| Q273: Marital status = 丧偶 | -0.0242 | 0.0434 | -0.558 | 0.577 | [-0.1093, 0.0609] |
| Q273: Marital status = 单身 | -0.0526 | 0.0383 | -1.374 | 0.169 | [-0.1276, 0.0224] |
| Q273: Marital status = Missing | -0.0257 | 0.0445 | -0.576 | 0.564 | [-0.1130, 0.0616] |
| Q275: Highest educational level: Respondent [ISCED 2011] = 小学及以下 | 0.0732 | 0.0101 | 7.249 | <0.001 | [0.0534, 0.0929] |
| Q275: Highest educational level: Respondent [ISCED 2011] = 高中及以上 | -0.0306 | 0.0095 | -3.206 | 0.001 | [-0.0493, -0.0119] |
| Q275: Highest educational level: Respondent [ISCED 2011] = Missing | 0.0422 | 0.0476 | 0.885 | 0.376 | [-0.0512, 0.1355] |
| Q276: Highest educational level: Respondent's Spouse [ISCED 2011] = 小学及以下 | -0.0029 | 0.0106 | -0.272 | 0.786 | [-0.0236, 0.0179] |
| Q276: Highest educational level: Respondent's Spouse [ISCED 2011] = 高中及以上 | -0.0010 | 0.0096 | -0.103 | 0.918 | [-0.0198, 0.0178] |
| Q276: Highest educational level: Respondent's Spouse [ISCED 2011] = Missing | 0.0325 | 0.0375 | 0.866 | 0.387 | [-0.0411, 0.1061] |
| Q277: Highest educational level: Respondent's Mother [ISCED 2011] = 小学及以下 | 0.0036 | 0.0108 | 0.334 | 0.738 | [-0.0175, 0.0247] |
| Q277: Highest educational level: Respondent's Mother [ISCED 2011] = 高中及以上 | -0.0080 | 0.0119 | -0.669 | 0.504 | [-0.0313, 0.0154] |
| Q277: Highest educational level: Respondent's Mother [ISCED 2011] = Missing | 0.0184 | 0.0231 | 0.799 | 0.425 | [-0.0268, 0.0636] |
| Q278: Highest educational level: Respondent's Father [ISCED 2011] = 小学及以下 | 0.0083 | 0.0110 | 0.760 | 0.447 | [-0.0132, 0.0298] |
| Q278: Highest educational level: Respondent's Father [ISCED 2011] = 高中及以上 | 0.0051 | 0.0142 | 0.360 | 0.719 | [-0.0227, 0.0329] |
| Q278: Highest educational level: Respondent's Father [ISCED 2011] = Missing | -0.0157 | 0.0239 | -0.659 | 0.510 | [-0.0626, 0.0311] |
| Q279: Employment status = 兼职 | 0.0267 | 0.0177 | 1.513 | 0.130 | [-0.0079, 0.0613] |
| Q279: Employment status = 个体户 | 0.0302 | 0.0146 | 2.069 | 0.039 | [0.0016, 0.0588] |
| Q279: Employment status = 退休 | 0.0078 | 0.0162 | 0.479 | 0.632 | [-0.0240, 0.0395] |
| Q279: Employment status = 家庭主妇 | 0.0202 | 0.0120 | 1.682 | 0.093 | [-0.0033, 0.0437] |
| Q279: Employment status = 学生 | -0.0417 | 0.0193 | -2.156 | 0.031 | [-0.0796, -0.0038] |
| Q279: Employment status = 失业 | 0.0653 | 0.0173 | 3.781 | <0.001 | [0.0315, 0.0992] |
| Q279: Employment status = 其他 | 0.0441 | 0.0254 | 1.737 | 0.082 | [-0.0057, 0.0938] |
| Q279: Employment status = Missing | 0.0308 | 0.0176 | 1.745 | 0.081 | [-0.0038, 0.0654] |
| Q280: Employment status - Respondent's Spouse = 兼职 | 0.0273 | 0.0177 | 1.539 | 0.124 | [-0.0075, 0.0621] |
| Q280: Employment status - Respondent's Spouse = 个体户 | -0.0045 | 0.0142 | -0.315 | 0.753 | [-0.0323, 0.0234] |
| Q280: Employment status - Respondent's Spouse = 退休 | -0.0136 | 0.0175 | -0.774 | 0.439 | [-0.0480, 0.0208] |
| Q280: Employment status - Respondent's Spouse = 家庭主妇 | 0.0478 | 0.0187 | 2.549 | 0.011 | [0.0110, 0.0845] |
| Q280: Employment status - Respondent's Spouse = 学生 | 0.0349 | 0.0255 | 1.369 | 0.171 | [-0.0151, 0.0849] |
| Q280: Employment status - Respondent's Spouse = 失业 | -0.0055 | 0.0196 | -0.282 | 0.778 | [-0.0439, 0.0329] |
| Q280: Employment status - Respondent's Spouse = 其他 | 0.0420 | 0.0304 | 1.382 | 0.167 | [-0.0176, 0.1016] |
| Q280: Employment status - Respondent's Spouse = Missing | 0.0103 | 0.0168 | 0.611 | 0.541 | [-0.0227, 0.0432] |
| Q281: Respondent - Occupational group = 专业和技术群体 | -0.0293 | 0.0167 | -1.752 | 0.080 | [-0.0620, 0.0035] |
| Q281: Respondent - Occupational group = 高级行政管理 | -0.0234 | 0.0268 | -0.875 | 0.382 | [-0.0759, 0.0291] |
| Q281: Respondent - Occupational group = 文员、办事人员 | -0.0610 | 0.0175 | -3.481 | <0.001 | [-0.0954, -0.0267] |
| Q281: Respondent - Occupational group = 销售 | -0.0222 | 0.0154 | -1.439 | 0.150 | [-0.0525, 0.0080] |
| Q281: Respondent - Occupational group = 服务 | -0.0218 | 0.0163 | -1.337 | 0.181 | [-0.0538, 0.0102] |
| Q281: Respondent - Occupational group = 技术工人 | -0.0435 | 0.0159 | -2.728 | 0.006 | [-0.0747, -0.0122] |
| Q281: Respondent - Occupational group = 半技术工人 | -0.0271 | 0.0164 | -1.653 | 0.098 | [-0.0592, 0.0050] |
| Q281: Respondent - Occupational group = 无技术工人 | -0.0088 | 0.0204 | -0.434 | 0.664 | [-0.0487, 0.0311] |
| Q281: Respondent - Occupational group = 农场工人 | 0.0492 | 0.0195 | 2.522 | 0.012 | [0.0110, 0.0875] |
| Q281: Respondent - Occupational group = 农场管理者 | -0.0052 | 0.0253 | -0.207 | 0.836 | [-0.0548, 0.0443] |
| Q281: Respondent - Occupational group = Missing | 0.0124 | 0.0193 | 0.645 | 0.519 | [-0.0254, 0.0503] |
| Q282: Respondent's Spouse - Occupational group = 无工作 | -0.0129 | 0.0175 | -0.736 | 0.462 | [-0.0471, 0.0214] |
| Q282: Respondent's Spouse - Occupational group = 专业和技术群体 | 0.0237 | 0.0182 | 1.300 | 0.194 | [-0.0120, 0.0594] |
| Q282: Respondent's Spouse - Occupational group = 高级行政管理 | 0.0279 | 0.0257 | 1.089 | 0.276 | [-0.0224, 0.0782] |

| Term | beta | SE | z | p | 95%CI |
| --- | --- | --- | --- | --- | --- |
| Q282: Respondent's Spouse - Occupational group = 文员、办事人员 | 0.0027 | 0.0162 | 0.167 | 0.868 | [-0.0291, 0.0345] |
| Q282: Respondent's Spouse - Occupational group = 销售 | -0.0102 | 0.0150 | -0.679 | 0.497 | [-0.0396, 0.0192] |
| Q282: Respondent's Spouse - Occupational group = 服务 | -0.0096 | 0.0156 | -0.617 | 0.537 | [-0.0401, 0.0209] |
| Q282: Respondent's Spouse - Occupational group = 半技术工人 | 0.0074 | 0.0139 | 0.532 | 0.595 | [-0.0199, 0.0346] |
| Q282: Respondent's Spouse - Occupational group = 无技术工人 | 0.0084 | 0.0186 | 0.455 | 0.649 | [-0.0279, 0.0448] |
| Q282: Respondent's Spouse - Occupational group = 农场工人 | -0.0351 | 0.0186 | -1.887 | 0.059 | [-0.0716, 0.0014] |
| Q282: Respondent's Spouse - Occupational group = 农场管理者 | 0.0007 | 0.0267 | 0.027 | 0.979 | [-0.0517, 0.0531] |
| Q282: Respondent's Spouse - Occupational group = Missing | 0.0152 | 0.0242 | 0.626 | 0.531 | [-0.0323, 0.0627] |
| Q283: Respondent's Father - Occupational group (when respondent was 14 years old) = 无工作 | 0.0237 | 0.0129 | 1.843 | 0.065 | [-0.0015, 0.0489] |
| Q283: Respondent's Father - Occupational group (when respondent was 14 years old) = 专业和技术群体 | 0.0057 | 0.0175 | 0.326 | 0.744 | [-0.0285, 0.0399] |
| Q283: Respondent's Father - Occupational group (when respondent was 14 years old) = 高级行政管理 | 0.0110 | 0.0222 | 0.495 | 0.621 | [-0.0326, 0.0546] |
| Q283: Respondent's Father - Occupational group (when respondent was 14 years old) = 文员、办事人员 | 0.0053 | 0.0166 | 0.318 | 0.750 | [-0.0273, 0.0378] |
| Q283: Respondent's Father - Occupational group (when respondent was 14 years old) = 销售 | 0.0263 | 0.0183 | 1.435 | 0.151 | [-0.0096, 0.0623] |
| Q283: Respondent's Father - Occupational group (when respondent was 14 years old) = 服务 | 0.0067 | 0.0203 | 0.328 | 0.743 | [-0.0332, 0.0465] |
| Q283: Respondent's Father - Occupational group (when respondent was 14 years old) = 技术工人 | -0.0051 | 0.0120 | -0.424 | 0.671 | [-0.0285, 0.0184] |
| Q283: Respondent's Father - Occupational group (when respondent was 14 years old) = 半技术工人 | -0.0174 | 0.0126 | -1.387 | 0.165 | [-0.0420, 0.0072] |
| Q283: Respondent's Father - Occupational group (when respondent was 14 years old) = 无技术工人 | 0.0097 | 0.0185 | 0.525 | 0.599 | [-0.0265, 0.0459] |
| Q283: Respondent's Father - Occupational group (when respondent was 14 years old) = 农场管理者 | -0.0514 | 0.0128 | -4.004 | <0.001 | [-0.0766, -0.0262] |
| Q283: Respondent's Father - Occupational group (when respondent was 14 years old) = Missing | -0.0019 | 0.0162 | -0.119 | 0.905 | [-0.0336, 0.0298] |
| Q284: Sector of employment = 政府和国有企事业单位 | 0.0007 | 0.0107 | 0.067 | 0.946 | [-0.0202, 0.0217] |
| Q284: Sector of employment = 民间非营利组织 | 0.0073 | 0.0326 | 0.223 | 0.823 | [-0.0566, 0.0712] |
| Q284: Sector of employment = Missing | -0.0188 | 0.0088 | -2.127 | 0.033 | [-0.0361, -0.0015] |
| Q285: Are you the chief wage earner in your house = 是 | 0.0025 | 0.0081 | 0.311 | 0.756 | [-0.0133, 0.0184] |
| Q285: Are you the chief wage earner in your house = Missing | 0.0043 | 0.0393 | 0.110 | 0.913 | [-0.0728, 0.0814] |
| Q286: Family savings during past year = 收入大于支出 | 0.0121 | 0.0075 | 1.620 | 0.105 | [-0.0025, 0.0268] |
| Q286: Family savings during past year = 支出大于收入，动用以前的积蓄 | 0.0827 | 0.0100 | 8.262 | <0.001 | [0.0631, 0.1023] |
| Q286: Family savings during past year = 支出大于收入，不但动用积蓄，还借了款 | 0.1434 | 0.0128 | 11.191 | <0.001 | [0.1183, 0.1686] |
| Q286: Family savings during past year = Missing | 0.0265 | 0.0305 | 0.870 | 0.384 | [-0.0332, 0.0863] |

**Table S19: Complete Grok overall-distance regression, using the same design and inference convention.**

| Term | beta | SE | z | p | 95%CI |
| --- | --- | --- | --- | --- | --- |
| Intercept | 1.2583 | 0.0417 | 30.167 | <0.001 | [1.1766, 1.3401] |
| Q262: Age | -0.0007 | 0.0004 | -1.661 | 0.097 | [-0.0015, 0.0001] |
| Q270: Number of people in household | -0.0066 | 0.0027 | -2.497 | 0.013 | [-0.0118, -0.0014] |
| Q274: How many children do you have | -0.0018 | 0.0052 | -0.351 | 0.726 | [-0.0121, 0.0084] |
| Q287: Social class (subjective) | 0.0273 | 0.0058 | 4.700 | <0.001 | [0.0159, 0.0386] |
| Q288: Scale of incomes | -0.0173 | 0.0024 | -7.096 | <0.001 | [-0.0221, -0.0125] |
| Q260: Sex = 男 | 0.0413 | 0.0084 | 4.895 | <0.001 | [0.0248, 0.0579] |
| Q271: Do you live with your parents = 与父母同住 | -0.0034 | 0.0103 | -0.327 | 0.744 | [-0.0236, 0.0168] |
| Q271: Do you live with your parents = 与配偶父母同住 | -0.0082 | 0.0131 | -0.622 | 0.534 | [-0.0339, 0.0176] |
| Q271: Do you live with your parents = 与父母和配偶父母同住 | 0.0460 | 0.0306 | 1.502 | 0.133 | [-0.0140, 0.1061] |
| Q271: Do you live with your parents = Missing | 0.0326 | 0.0616 | 0.529 | 0.596 | [-0.0881, 0.1533] |
| Q272: Language at home = 方言 | 0.0050 | 0.0087 | 0.574 | 0.566 | [-0.0121, 0.0222] |
| Q272: Language at home = Missing | -0.0040 | 0.0682 | -0.059 | 0.953 | [-0.1378, 0.1297] |
| Q273: Marital status = 同居 | 0.0519 | 0.0356 | 1.457 | 0.145 | [-0.0179, 0.1218] |
| Q273: Marital status = 离异 | 0.0030 | 0.0516 | 0.058 | 0.953 | [-0.0982, 0.1042] |
| Q273: Marital status = 分居 | 0.2284 | 0.0909 | 2.511 | 0.012 | [0.0501, 0.4066] |
| Q273: Marital status = 丧偶 | -0.0119 | 0.0549 | -0.217 | 0.828 | [-0.1196, 0.0957] |
| Q273: Marital status = 单身 | -0.0256 | 0.0480 | -0.533 | 0.594 | [-0.1198, 0.0686] |
| Q273: Marital status = Missing | -0.0198 | 0.0523 | -0.379 | 0.705 | [-0.1224, 0.0827] |
| Q275: Highest educational level: Respondent [ISCED 2011] = 小学及以下 | 0.0385 | 0.0107 | 3.601 | <0.001 | [0.0175, 0.0594] |
| Q275: Highest educational level: Respondent [ISCED 2011] = 高中及以上 | -0.0145 | 0.0101 | -1.430 | 0.153 | [-0.0343, 0.0054] |
| Q275: Highest educational level: Respondent [ISCED 2011] = Missing | 0.1160 | 0.0690 | 1.680 | 0.093 | [-0.0193, 0.2512] |
| Q276: Highest educational level: Respondent's Spouse [ISCED 2011] = 小学及以下 | -0.0155 | 0.0108 | -1.440 | 0.150 | [-0.0366, 0.0056] |
| Q276: Highest educational level: Respondent's Spouse [ISCED 2011] = 高中及以上 | 0.0083 | 0.0102 | 0.821 | 0.412 | [-0.0116, 0.0283] |
| Q276: Highest educational level: Respondent's Spouse [ISCED 2011] = Missing | 0.0342 | 0.0458 | 0.748 | 0.455 | [-0.0555, 0.1239] |
| Q277: Highest educational level: Respondent's Mother [ISCED 2011] = 小学及以下 | 0.0024 | 0.0119 | 0.203 | 0.839 | [-0.0209, 0.0257] |

| Term | beta | SE | z | p | 95%CI |
| --- | --- | --- | --- | --- | --- |
| Q277: Highest educational level: Respondent's Mother [ISCED 2011] = 高中及以上 | -0.0080 | 0.0133 | -0.605 | 0.545 | [-0.0340, 0.0180] |
| Q277: Highest educational level: Respondent's Mother [ISCED 2011] = Missing | 0.0171 | 0.0238 | 0.715 | 0.474 | [-0.0297, 0.0638] |
| Q278: Highest educational level: Respondent's Father [ISCED 2011] = 小学及以下 | 0.0043 | 0.0123 | 0.351 | 0.725 | [-0.0198, 0.0284] |
| Q278: Highest educational level: Respondent's Father [ISCED 2011] = 高中及以上 | -0.0031 | 0.0155 | -0.202 | 0.840 | [-0.0336, 0.0273] |
| Q278: Highest educational level: Respondent's Father [ISCED 2011] = Missing | -0.0137 | 0.0244 | -0.561 | 0.575 | [-0.0615, 0.0341] |
| Q279: Employment status = 兼职 | 0.0363 | 0.0176 | 2.068 | 0.039 | [0.0019, 0.0708] |
| Q279: Employment status = 个体户 | 0.0510 | 0.0168 | 3.030 | 0.002 | [0.0180, 0.0840] |
| Q279: Employment status = 退休 | 0.0171 | 0.0165 | 1.037 | 0.300 | [-0.0152, 0.0494] |
| Q279: Employment status = 家庭主妇 | 0.0033 | 0.0124 | 0.267 | 0.789 | [-0.0211, 0.0277] |
| Q279: Employment status = 学生 | -0.0444 | 0.0205 | -2.162 | 0.031 | [-0.0846, -0.0041] |
| Q279: Employment status = 失业 | 0.0655 | 0.0196 | 3.337 | <0.001 | [0.0270, 0.1039] |
| Q279: Employment status = 其他 | 0.0358 | 0.0250 | 1.435 | 0.151 | [-0.0131, 0.0848] |
| Q279: Employment status = Missing | 0.0365 | 0.0199 | 1.835 | 0.066 | [-0.0025, 0.0754] |
| Q280: Employment status - Respondent's Spouse = 兼职 | 0.0280 | 0.0192 | 1.453 | 0.146 | [-0.0098, 0.0657] |
| Q280: Employment status - Respondent's Spouse = 个体户 | -0.0056 | 0.0157 | -0.359 | 0.719 | [-0.0363, 0.0251] |
| Q280: Employment status - Respondent's Spouse = 退休 | -0.0129 | 0.0176 | -0.730 | 0.466 | [-0.0474, 0.0217] |
| Q280: Employment status - Respondent's Spouse = 家庭主妇 | 0.0529 | 0.0188 | 2.817 | 0.005 | [0.0161, 0.0897] |
| Q280: Employment status - Respondent's Spouse = 学生 | 0.0265 | 0.0256 | 1.035 | 0.301 | [-0.0237, 0.0767] |
| Q280: Employment status - Respondent's Spouse = 失业 | 0.0021 | 0.0212 | 0.097 | 0.923 | [-0.0396, 0.0437] |
| Q280: Employment status - Respondent's Spouse = 其他 | 0.0503 | 0.0340 | 1.481 | 0.138 | [-0.0163, 0.1169] |
| Q280: Employment status - Respondent's Spouse = Missing | 0.0146 | 0.0180 | 0.809 | 0.418 | [-0.0207, 0.0499] |
| Q281: Respondent - Occupational group = 专业和技术群体 | -0.0250 | 0.0176 | -1.422 | 0.155 | [-0.0596, 0.0095] |
| Q281: Respondent - Occupational group = 高级行政管理 | -0.0293 | 0.0280 | -1.049 | 0.294 | [-0.0841, 0.0255] |
| Q281: Respondent - Occupational group = 文员、办事人员 | -0.0404 | 0.0184 | -2.198 | 0.028 | [-0.0764, -0.0044] |
| Q281: Respondent - Occupational group = 销售 | -0.0123 | 0.0167 | -0.742 | 0.458 | [-0.0450, 0.0203] |
| Q281: Respondent - Occupational group = 服务 | 0.0025 | 0.0178 | 0.143 | 0.886 | [-0.0324, 0.0375] |
| Q281: Respondent - Occupational group = 技术工人 | -0.0200 | 0.0164 | -1.218 | 0.223 | [-0.0522, 0.0122] |
| Q281: Respondent - Occupational group = 半技术工人 | -0.0057 | 0.0172 | -0.330 | 0.741 | [-0.0394, 0.0280] |
| Q281: Respondent - Occupational group = 无技术工人 | 0.0030 | 0.0212 | 0.140 | 0.889 | [-0.0385, 0.0445] |
| Q281: Respondent - Occupational group = 农场工人 | 0.0522 | 0.0199 | 2.618 | 0.009 | [0.0131, 0.0913] |
| Q281: Respondent - Occupational group = 农场管理者 | 0.0020 | 0.0243 | 0.084 | 0.933 | [-0.0457, 0.0498] |
| Q281: Respondent - Occupational group = Missing | 0.0364 | 0.0212 | 1.718 | 0.086 | [-0.0051, 0.0778] |
| Q282: Respondent's Spouse - Occupational group = 无工作 | -0.0094 | 0.0179 | -0.525 | 0.600 | [-0.0445, 0.0257] |
| Q282: Respondent's Spouse - Occupational group = 专业和技术群体 | 0.0451 | 0.0185 | 2.444 | 0.015 | [0.0089, 0.0813] |
| Q282: Respondent's Spouse - Occupational group = 高级行政管理 | 0.0358 | 0.0273 | 1.309 | 0.191 | [-0.0178, 0.0894] |
| Q282: Respondent's Spouse - Occupational group = 文员、办事人员 | -0.0009 | 0.0166 | -0.052 | 0.959 | [-0.0334, 0.0317] |
| Q282: Respondent's Spouse - Occupational group = 销售 | 0.0071 | 0.0161 | 0.438 | 0.661 | [-0.0246, 0.0387] |
| Q282: Respondent's Spouse - Occupational group = 服务 | -0.0123 | 0.0164 | -0.753 | 0.452 | [-0.0445, 0.0198] |
| Q282: Respondent's Spouse - Occupational group = 半技术工人 | 0.0123 | 0.0145 | 0.850 | 0.395 | [-0.0160, 0.0406] |
| Q282: Respondent's Spouse - Occupational group = 无技术工人 | 0.0218 | 0.0190 | 1.147 | 0.251 | [-0.0154, 0.0591] |
| Q282: Respondent's Spouse - Occupational group = 农场工人 | -0.0267 | 0.0192 | -1.392 | 0.164 | [-0.0644, 0.0109] |
| Q282: Respondent's Spouse - Occupational group = 农场管理者 | -0.0183 | 0.0247 | -0.741 | 0.459 | [-0.0667, 0.0301] |
| Q282: Respondent's Spouse - Occupational group = Missing | 0.0021 | 0.0267 | 0.080 | 0.936 | [-0.0501, 0.0544] |
| Q283: Respondent's Father - Occupational group (when respondent was 14 years old) = 无工作 | 0.0276 | 0.0133 | 2.081 | 0.037 | [0.0016, 0.0536] |
| Q283: Respondent's Father - Occupational group (when respondent was 14 years old) = 专业和技术群体 | 0.0053 | 0.0173 | 0.305 | 0.760 | [-0.0286, 0.0391] |
| Q283: Respondent's Father - Occupational group (when respondent was 14 years old) = 高级行政管理 | 0.0141 | 0.0240 | 0.588 | 0.556 | [-0.0329, 0.0611] |
| Q283: Respondent's Father - Occupational group (when respondent was 14 years old) = 文员、办事人员 | 0.0188 | 0.0182 | 1.035 | 0.301 | [-0.0168, 0.0545] |
| Q283: Respondent's Father - Occupational group (when respondent was 14 years old) = 销售 | 0.0375 | 0.0192 | 1.954 | 0.051 | [-0.0001, 0.0751] |
| Q283: Respondent's Father - Occupational group (when respondent was 14 years old) = 服务 | 0.0167 | 0.0223 | 0.748 | 0.455 | [-0.0270, 0.0604] |
| Q283: Respondent's Father - Occupational group (when respondent was 14 years old) = 技术工人 | 0.0044 | 0.0130 | 0.342 | 0.733 | [-0.0210, 0.0299] |
| Q283: Respondent's Father - Occupational group (when respondent was 14 years old) = 半技术工人 | -0.0157 | 0.0138 | -1.141 | 0.254 | [-0.0428, 0.0113] |
| Q283: Respondent's Father - Occupational group (when respondent was 14 years old) = 无技术工人 | -0.0102 | 0.0192 | -0.532 | 0.594 | [-0.0478, 0.0274] |
| Q283: Respondent's Father - Occupational group (when respondent was 14 years old) = 农场管理者 | -0.0301 | 0.0136 | -2.208 | 0.027 | [-0.0568, -0.0034] |
| Q283: Respondent's Father - Occupational group (when respondent was 14 years old) = Missing | 0.0045 | 0.0182 | 0.245 | 0.807 | [-0.0312, 0.0401] |
| Q284: Sector of employment = 政府和国有企事业单位 | -0.0312 | 0.0111 | -2.820 | 0.005 | [-0.0529, -0.0095] |
| Q284: Sector of employment = 民间非营利组织 | 0.0156 | 0.0439 | 0.356 | 0.721 | [-0.0704, 0.1016] |
| Q284: Sector of employment = Missing | -0.0120 | 0.0095 | -1.260 | 0.208 | [-0.0307, 0.0067] |
| Q285: Are you the chief wage earner in your house = 是 | 0.0022 | 0.0086 | 0.260 | 0.795 | [-0.0146, 0.0191] |
| Q285: Are you the chief wage earner in your house = Missing | -0.0257 | 0.0570 | -0.450 | 0.653 | [-0.1374, 0.0861] |

| Term | beta | SE | z | p | 95%CI |
| --- | --- | --- | --- | --- | --- |
| Q286: Family savings during past year = 收入大于支出 | 0.0165 | 0.0080 | 2.080 | 0.038 | [0.0010, 0.0321] |
| Q286: Family savings during past year = 支出大于收入，动用以前的积蓄 | 0.0553 | 0.0106 | 5.233 | <0.001 | [0.0346, 0.0759] |
| Q286: Family savings during past year = 支出大于收入，不但动用积蓄，还借了款 | 0.1076 | 0.0139 | 7.720 | <0.001 | [0.0803, 0.1350] |
| Q286: Family savings during past year = Missing | 0.0192 | 0.0417 | 0.461 | 0.645 | [-0.0626, 0.1010] |

**Table S20: Median respondent-level distances by domain and for all 115 items.**

| Domain | DeepSeek | GLM | GPT | Gemini | Grok | XGBoost |
| --- | --- | --- | --- | --- | --- | --- |
| Corruption | 1.098 | 1.195 | 1.033 | 1.118 | 1.174 | 1.070 |
| Economic Values | 1.107 | 1.111 | 1.065 | 1.067 | 1.129 | 1.176 |
| Ethical values and norms | 1.065 | 1.005 | 1.041 | 1.063 | 1.067 | 0.979 |
| Overall (115 items) | 1.236 | 1.266 | 1.227 | 1.248 | 1.266 | 1.117 |
| Political culture and regimes | 1.421 | 1.390 | 1.399 | 1.340 | 1.262 | 1.117 |
| Religious Values | 1.092 | 1.083 | 1.131 | 1.092 | 1.083 | 1.065 |
| Science and technology | 0.962 | 0.948 | 1.004 | 0.982 | 1.079 | 1.008 |
| Security | 1.148 | 1.303 | 1.025 | 1.171 | 1.215 | 1.093 |
| Social capital, trust and membership | 1.227 | 1.295 | 1.216 | 1.220 | 1.349 | 1.036 |
| Social values, norms and stereotypes | 1.116 | 1.164 | 1.197 | 1.195 | 1.184 | 1.065 |

**Table S21: Fit of the within-respondent LLM-minus-XGBoost distance regressions.**

| LLM | N | $R^2$ |
| --- | --- | --- |
| DeepSeek | 3036 | 0.158 |
| GLM | 3036 | 0.247 |
| GPT | 3036 | 0.131 |
| Gemini | 3036 | 0.291 |
| Grok | 3036 | 0.139 |

**Table S22: Complete XGBoost overall-distance regression.** HC3 standard errors and 95% confidence intervals.

| Term | beta | SE | z | p | 95% CI |
|---|---|---|---|---|---|
| Intercept | 1.09080 | 0.03930 | 27.758 | <0.001 | [1.01378, 1.16782] |
| Q262: Age | 0.00033 | 0.00041 | 0.790 | 0.429 | [-0.00048, 0.00113] |
| Q270: Number of people in household | -0.00909 | 0.00259 | -3.514 | <0.001 | [-0.01416, -0.00402] |
| Q274: How many children do you have | -0.00396 | 0.00533 | -0.743 | 0.458 | [-0.01442, 0.00649] |
| Q287: Social class (subjective) | 0.01390 | 0.00552 | 2.519 | 0.012 | [0.00309, 0.02471] |
| Q288: Scale of incomes | -0.01365 | 0.00244 | -5.594 | <0.001 | [-0.01844, -0.00887] |
| Q260: Sex = 男 | 0.03210 | 0.00815 | 3.942 | <0.001 | [0.01614, 0.04807] |
| Q271: Do you live with your parents = 与父母同住 | 0.01688 | 0.01015 | 1.663 | 0.096 | [-0.00301, 0.03677] |
| Q271: Do you live with your parents = 与配偶父母同住 | 0.00831 | 0.01327 | 0.626 | 0.531 | [-0.01770, 0.03433] |
| Q271: Do you live with your parents = 与父母和配偶父母同住 | 0.08191 | 0.03460 | 2.368 | 0.018 | [0.01410, 0.14973] |
| Q271: Do you live with your parents = Missing | 0.02825 | 0.05507 | 0.513 | 0.608 | [-0.07968, 0.13619] |
| Q272: Language at home = 方言 | -0.00771 | 0.00865 | -0.892 | 0.372 | [-0.02466, 0.00924] |
| Q272: Language at home = Missing | -0.02025 | 0.05781 | -0.350 | 0.726 | [-0.13356, 0.09307] |
| Q273: Marital status = 同居 | 0.01616 | 0.03455 | 0.468 | 0.640 | [-0.05156, 0.08388] |
| Q273: Marital status = 离异 | 0.00832 | 0.04318 | 0.193 | 0.847 | [-0.07631, 0.09295] |
| Q273: Marital status = 分居 | 0.11418 | 0.05778 | 1.976 | 0.048 | [0.00093, 0.22743] |
| Q273: Marital status = 丧偶 | -0.00518 | 0.04286 | -0.121 | 0.904 | [-0.08919, 0.07883] |
| Q273: Marital status = 单身 | -0.04592 | 0.03841 | -1.196 | 0.232 | [-0.12119, 0.02936] |
| Q273: Marital status = Missing | -0.03365 | 0.04452 | -0.756 | 0.450 | [-0.12092, 0.05361] |
| Q275: Highest educational level: Respondent [ISCED 2011] = 小学及以下 | 0.03232 | 0.01062 | 3.043 | 0.002 | [0.01150, 0.05313] |
| Q275: Highest educational level: Respondent [ISCED 2011] = 高中及以上 | -0.00305 | 0.01000 | -0.306 | 0.760 | [-0.02265, 0.01654] |
| Q275: Highest educational level: Respondent [ISCED 2011] = Missing | 0.03969 | 0.04580 | 0.867 | 0.386 | [-0.05007, 0.12945] |
| Q276: Highest educational level: Respondent's Spouse [ISCED 2011] = 小学及以下 | -0.01493 | 0.01096 | -1.362 | 0.173 | [-0.03641, 0.00655] |
| Q276: Highest educational level: Respondent's Spouse [ISCED 2011] = 高中及以上 | 0.00135 | 0.01015 | 0.133 | 0.894 | [-0.01854, 0.02125] |
| Q276: Highest educational level: Respondent's Spouse [ISCED 2011] = Missing | 0.02087 | 0.03865 | 0.540 | 0.589 | [-0.05488, 0.09661] |
| Q277: Highest educational level: Respondent's Mother [ISCED 2011] = 小学及以下 | 0.01833 | 0.01164 | 1.575 | 0.115 | [-0.00448, 0.04115] |
| Q277: Highest educational level: Respondent's Mother [ISCED 2011] = 高中及以上 | -0.00052 | 0.01234 | -0.042 | 0.966 | [-0.02471, 0.02366] |
| Q277: Highest educational level: Respondent's Mother [ISCED 2011] = Missing | 0.03007 | 0.02382 | 1.262 | 0.207 | [-0.01662, 0.07677] |
| Q278: Highest educational level: Respondent's Father [ISCED 2011] = 小学及以下 | 0.00955 | 0.01161 | 0.822 | 0.411 | [-0.01321, 0.03232] |
| Q278: Highest educational level: Respondent's Father [ISCED 2011] = 高中及以上 | -0.00171 | 0.01469 | -0.116 | 0.907 | [-0.03050, 0.02708] |
| Q278: Highest educational level: Respondent's Father [ISCED 2011] = Missing | -0.02005 | 0.02439 | -0.822 | 0.411 | [-0.06786, 0.02776] |
| Q279: Employment status = 兼职 | 0.01105 | 0.01872 | 0.590 | 0.555 | [-0.02564, 0.04774] |
| Q279: Employment status = 个体户 | 0.03121 | 0.01633 | 1.910 | 0.056 | [-0.00081, 0.06322] |
| Q279: Employment status = 退休 | -0.00831 | 0.01580 | -0.526 | 0.599 | [-0.03928, 0.02266] |
| Q279: Employment status = 家庭主妇 | -0.00993 | 0.01248 | -0.796 | 0.426 | [-0.03438, 0.01452] |
| Q279: Employment status = 学生 | -0.00518 | 0.01923 | -0.269 | 0.788 | [-0.04288, 0.03251] |
| Q279: Employment status = 失业 | 0.03800 | 0.01968 | 1.931 | 0.053 | [-0.00057, 0.07657] |
| Q279: Employment status = 其他 | 0.02622 | 0.02539 | 1.032 | 0.302 | [-0.02356, 0.07599] |
| Q279: Employment status = Missing | 0.00580 | 0.01744 | 0.333 | 0.739 | [-0.02838, 0.03998] |
| Q280: Employment status - Respondent's Spouse = 兼职 | 0.02973 | 0.01808 | 1.645 | 0.100 | [-0.00570, 0.06516] |
| Q280: Employment status - Respondent's Spouse = 个体户 | -0.00434 | 0.01542 | -0.281 | 0.778 | [-0.03455, 0.02588] |
| Q280: Employment status - Respondent's Spouse = 退休 | -0.00188 | 0.01732 | -0.108 | 0.914 | [-0.03583, 0.03208] |
| Q280: Employment status - Respondent's Spouse = 家庭主妇 | 0.06436 | 0.01906 | 3.377 | <0.001 | [0.02701, 0.10171] |
| Q280: Employment status - Respondent's Spouse = 学生 | 0.03435 | 0.02479 | 1.385 | 0.166 | [-0.01424, 0.08293] |
| Q280: Employment status - Respondent's Spouse = 失业 | -0.02119 | 0.02203 | -0.962 | 0.336 | [-0.06437, 0.02198] |
| Q280: Employment status - Respondent's Spouse = 其他 | 0.05093 | 0.03429 | 1.485 | 0.137 | [-0.01627, 0.11814] |
| Q280: Employment status - Respondent's Spouse = Missing | 0.00420 | 0.01720 | 0.244 | 0.807 | [-0.02952, 0.03791] |
| Q281: Respondent - Occupational group = 专业和技术群体 | -0.00990 | 0.01754 | -0.564 | 0.572 | [-0.04427, 0.02447] |
| Q281: Respondent - Occupational group = 高级行政管理 | -0.02130 | 0.02743 | -0.776 | 0.437 | [-0.07506, 0.03247] |
| Q281: Respondent - Occupational group = 文员、办事人员 | -0.03572 | 0.01832 | -1.950 | 0.051 | [-0.07162, 0.00018] |
| Q281: Respondent - Occupational group = 销售 | -0.01402 | 0.01598 | -0.877 | 0.380 | [-0.04535, 0.01730] |
| Q281: Respondent - Occupational group = 服务 | -0.00766 | 0.01750 | -0.438 | 0.661 | [-0.04196, 0.02663] |
| Q281: Respondent - Occupational group = 技术工人 | -0.01922 | 0.01695 | -1.134 | 0.257 | [-0.05245, 0.01400] |
| Q281: Respondent - Occupational group = 半技术工人 | 0.00032 | 0.01743 | 0.018 | 0.986 | [-0.03385, 0.03449] |
| Q281: Respondent - Occupational group = 无技术工人 | 0.00708 | 0.02069 | 0.342 | 0.732 | [-0.03347, 0.04763] |
| Q281: Respondent - Occupational group = 农场工人 | 0.07574 | 0.01974 | 3.837 | <0.001 | [0.03706, 0.11443] |
| Q281: Respondent - Occupational group = 农场管理者 | 0.00978 | 0.02757 | 0.355 | 0.723 | [-0.04425, 0.06381] |
| Q281: Respondent - Occupational group = Missing | 0.01719 | 0.01948 | 0.883 | 0.377 | [-0.02098, 0.05536] |
| Q282: Respondent's Spouse - Occupational group = 无工作 | -0.01029 | 0.01848 | -0.557 | 0.578 | [-0.04650, 0.02593] |
| Q282: Respondent's Spouse - Occupational group = 专业和技术群体 | 0.04336 | 0.01949 | 2.225 | 0.026 | [0.00516, 0.08157] |
| Q282: Respondent's Spouse - Occupational group = 高级行政管理 | 0.04732 | 0.02719 | 1.740 | 0.082 | [-0.00598, 0.10062] |

| Term | beta | SE | z | p | 95% CI |
|---|---|---|---|---|---|
| Q282: Respondent's Spouse - Occupational group = 文员、办事人员 | -0.00119 | 0.01694 | -0.070 | 0.944 | [-0.03438, 0.03201] |
| Q282: Respondent's Spouse - Occupational group = 销售 | 0.01046 | 0.01607 | 0.651 | 0.515 | [-0.02104, 0.04195] |
| Q282: Respondent's Spouse - Occupational group = 服务 | 0.00548 | 0.01695 | 0.324 | 0.746 | [-0.02774, 0.03870] |
| Q282: Respondent's Spouse - Occupational group = 半技术工人 | 0.02809 | 0.01473 | 1.907 | 0.057 | [-0.00078, 0.05696] |
| Q282: Respondent's Spouse - Occupational group = 无技术工人 | 0.02034 | 0.01946 | 1.045 | 0.296 | [-0.01780, 0.05847] |
| Q282: Respondent's Spouse - Occupational group = 农场工人 | -0.02322 | 0.01916 | -1.212 | 0.226 | [-0.06078, 0.01434] |
| Q282: Respondent's Spouse - Occupational group = 农场管理者 | -0.02276 | 0.02623 | -0.868 | 0.385 | [-0.07417, 0.02865] |
| Q282: Respondent's Spouse - Occupational group = Missing | 0.01947 | 0.02515 | 0.774 | 0.439 | [-0.02982, 0.06876] |
| Q283: Respondent's Father - Occupational group (when respondent was 14 years old) = 无工作 | 0.04622 | 0.01383 | 3.343 | <0.001 | [0.01912, 0.07332] |
| Q283: Respondent's Father - Occupational group (when respondent was 14 years old) = 专业和技术群体 | 0.02452 | 0.01717 | 1.428 | 0.153 | [-0.00914, 0.05817] |
| Q283: Respondent's Father - Occupational group (when respondent was 14 years old) = 高级行政管理 | 0.02147 | 0.02292 | 0.937 | 0.349 | [-0.02344, 0.06639] |
| Q283: Respondent's Father - Occupational group (when respondent was 14 years old) = 文员、办事人员 | 0.02983 | 0.01696 | 1.759 | 0.079 | [-0.00341, 0.06306] |
| Q283: Respondent's Father - Occupational group (when respondent was 14 years old) = 销售 | 0.03800 | 0.01839 | 2.066 | 0.039 | [0.00195, 0.07404] |
| Q283: Respondent's Father - Occupational group (when respondent was 14 years old) = 服务 | 0.01548 | 0.02033 | 0.762 | 0.446 | [-0.02435, 0.05532] |
| Q283: Respondent's Father - Occupational group (when respondent was 14 years old) = 技术工人 | 0.01866 | 0.01282 | 1.456 | 0.145 | [-0.00646, 0.04377] |
| Q283: Respondent's Father - Occupational group (when respondent was 14 years old) = 半技术工人 | -0.00444 | 0.01328 | -0.334 | 0.738 | [-0.03047, 0.02159] |
| Q283: Respondent's Father - Occupational group (when respondent was 14 years old) = 无技术工人 | 0.01617 | 0.01992 | 0.812 | 0.417 | [-0.02287, 0.05521] |
| Q283: Respondent's Father - Occupational group (when respondent was 14 years old) = 农场管理者 | -0.03454 | 0.01400 | -2.467 | 0.014 | [-0.06199, -0.00709] |
| Q283: Respondent's Father - Occupational group (when respondent was 14 years old) = Missing | 0.01795 | 0.01640 | 1.095 | 0.274 | [-0.01419, 0.05010] |
| Q284: Sector of employment = 政府和国有企事业单位 | -0.00395 | 0.01094 | -0.361 | 0.718 | [-0.02540, 0.01749] |
| Q284: Sector of employment = 民间非营利组织 | 0.01588 | 0.03418 | 0.465 | 0.642 | [-0.05110, 0.08286] |
| Q284: Sector of employment = Missing | -0.02677 | 0.00941 | -2.844 | 0.004 | [-0.04521, -0.00832] |
| Q285: Are you the chief wage earner in your house = 是 | 0.00051 | 0.00849 | 0.060 | 0.952 | [-0.01613, 0.01716] |
| Q285: Are you the chief wage earner in your house = Missing | -0.01942 | 0.03659 | -0.531 | 0.596 | [-0.09114, 0.05230] |
| Q286: Family savings during past year = 收入大于支出 | 0.03073 | 0.00770 | 3.989 | <0.001 | [0.01563, 0.04583] |
| Q286: Family savings during past year = 支出大于收入，动用以前的积蓄 | 0.05036 | 0.01074 | 4.691 | <0.001 | [0.02932, 0.07141] |
| Q286: Family savings during past year = 支出大于收入，不但动用积蓄，还借了款 | 0.08063 | 0.01357 | 5.944 | <0.001 | [0.05404, 0.10722] |
| Q286: Family savings during past year = Missing | 0.01154 | 0.03471 | 0.332 | 0.740 | [-0.05650, 0.07957] |

**Table S23: Complete DeepSeek paired-distance regression.** HC3 standard errors and 95% confidence intervals.

| Term | beta | SE | z | p | 95% CI |
|---|---|---|---|---|---|
| Intercept | 0.10707 | 0.02198 | 4.870 | <0.001 | [0.06398, 0.15016] |
| Q262: Age | -0.00083 | 0.00023 | -3.685 | <0.001 | [-0.00128, -0.00039] |
| Q270: Number of people in household | 0.00034 | 0.00138 | 0.247 | 0.805 | [-0.00236, 0.00304] |
| Q274: How many children do you have | 0.00202 | 0.00281 | 0.717 | 0.473 | [-0.00349, 0.00753] |
| Q287: Social class (subjective) | 0.02384 | 0.00295 | 8.073 | <0.001 | [0.01805, 0.02962] |
| Q288: Scale of incomes | -0.00091 | 0.00125 | -0.728 | 0.467 | [-0.00337, 0.00154] |
| Q260: Sex = 男 | -0.01013 | 0.00428 | -2.369 | 0.018 | [-0.01851, -0.00175] |
| Q271: Do you live with your parents = 与父母同住 | -0.01129 | 0.00519 | -2.175 | 0.030 | [-0.02146, -0.00112] |
| Q271: Do you live with your parents = 与配偶父母同住 | -0.00413 | 0.00674 | -0.613 | 0.540 | [-0.01733, 0.00907] |
| Q271: Do you live with your parents = 与父母和配偶父母同住 | -0.00564 | 0.01456 | -0.387 | 0.699 | [-0.03416, 0.02289] |
| Q271: Do you live with your parents = Missing | 0.03385 | 0.02575 | 1.314 | 0.189 | [-0.01663, 0.08432] |
| Q272: Language at home = 方言 | 0.01104 | 0.00450 | 2.454 | 0.014 | [0.00222, 0.01986] |
| Q272: Language at home = Missing | -0.01679 | 0.04830 | -0.348 | 0.728 | [-0.11145, 0.07787] |
| Q273: Marital status = 同居 | -0.01103 | 0.02221 | -0.497 | 0.619 | [-0.05456, 0.03249] |
| Q273: Marital status = 离异 | 0.01789 | 0.02250 | 0.795 | 0.427 | [-0.02622, 0.06199] |
| Q273: Marital status = 分居 | -0.00518 | 0.02869 | -0.180 | 0.857 | [-0.06142, 0.05106] |
| Q273: Marital status = 丧偶 | 0.02521 | 0.02128 | 1.185 | 0.236 | [-0.01649, 0.06692] |
| Q273: Marital status = 单身 | 0.03579 | 0.01924 | 1.860 | 0.063 | [-0.00192, 0.07351] |
| Q273: Marital status = Missing | 0.00162 | 0.03183 | 0.051 | 0.959 | [-0.06076, 0.06400] |
| Q275: Highest educational level: Respondent [ISCED 2011] = 小学及以下 | 0.01865 | 0.00572 | 3.261 | 0.001 | [0.00744, 0.02986] |
| Q275: Highest educational level: Respondent [ISCED 2011] = 高中及以上 | -0.01770 | 0.00507 | -3.488 | <0.001 | [-0.02765, -0.00775] |
| Q275: Highest educational level: Respondent [ISCED 2011] = Missing | -0.01423 | 0.02504 | -0.568 | 0.570 | [-0.06332, 0.03486] |
| Q276: Highest educational level: Respondent's Spouse [ISCED 2011] = 小学及以下 | 0.01256 | 0.00588 | 2.134 | 0.033 | [0.00102, 0.02409] |
| Q276: Highest educational level: Respondent's Spouse [ISCED 2011] = 高中及以上 | 0.00128 | 0.00535 | 0.240 | 0.811 | [-0.00920, 0.01176] |
| Q276: Highest educational level: Respondent's Spouse [ISCED 2011] = Missing | 0.00731 | 0.01763 | 0.415 | 0.678 | [-0.02725, 0.04187] |
| Q277: Highest educational level: Respondent's Mother [ISCED 2011] = 小学及以下 | -0.01751 | 0.00597 | -2.934 | 0.003 | [-0.02920, -0.00581] |
| Q277: Highest educational level: Respondent's Mother [ISCED 2011] = 高中及以上 | -0.00635 | 0.00653 | -0.972 | 0.331 | [-0.01915, 0.00645] |
| Q277: Highest educational level: Respondent's Mother [ISCED 2011] = Missing | -0.01322 | 0.01123 | -1.177 | 0.239 | [-0.03522, 0.00878] |
| Q278: Highest educational level: Respondent's Father [ISCED 2011] = 小学及以下 | 0.00700 | 0.00621 | 1.127 | 0.260 | [-0.00517, 0.01918] |
| Q278: Highest educational level: Respondent's Father [ISCED 2011] = 高中及以上 | 0.00830 | 0.00808 | 1.026 | 0.305 | [-0.00755, 0.02414] |
| Q278: Highest educational level: Respondent's Father [ISCED 2011] = Missing | 0.00847 | 0.01201 | 0.705 | 0.481 | [-0.01506, 0.03200] |
| Q279: Employment status = 兼职 | 0.01242 | 0.00905 | 1.372 | 0.170 | [-0.00532, 0.03015] |
| Q279: Employment status = 个体户 | 0.01110 | 0.00820 | 1.354 | 0.176 | [-0.00497, 0.02718] |
| Q279: Employment status = 退休 | -0.00018 | 0.00833 | -0.021 | 0.983 | [-0.01651, 0.01615] |
| Q279: Employment status = 家庭主妇 | 0.00742 | 0.00723 | 1.026 | 0.305 | [-0.00676, 0.02160] |
| Q279: Employment status = 学生 | -0.05867 | 0.01115 | -5.261 | <0.001 | [-0.08053, -0.03681] |
| Q279: Employment status = 失业 | 0.01060 | 0.01073 | 0.987 | 0.323 | [-0.01044, 0.03163] |
| Q279: Employment status = 其他 | -0.00373 | 0.01365 | -0.273 | 0.785 | [-0.03047, 0.02302] |
| Q279: Employment status = Missing | 0.01168 | 0.00918 | 1.273 | 0.203 | [-0.00631, 0.02967] |
| Q280: Employment status - Respondent's Spouse = 兼职 | -0.01204 | 0.01004 | -1.199 | 0.231 | [-0.03172, 0.00764] |
| Q280: Employment status - Respondent's Spouse = 个体户 | -0.00180 | 0.00838 | -0.215 | 0.830 | [-0.01823, 0.01463] |
| Q280: Employment status - Respondent's Spouse = 退休 | -0.00924 | 0.00898 | -1.030 | 0.303 | [-0.02684, 0.00835] |
| Q280: Employment status - Respondent's Spouse = 家庭主妇 | -0.02585 | 0.00894 | -2.892 | 0.004 | [-0.04337, -0.00833] |
| Q280: Employment status - Respondent's Spouse = 学生 | -0.01516 | 0.01281 | -1.184 | 0.237 | [-0.04026, 0.00994] |
| Q280: Employment status - Respondent's Spouse = 失业 | 0.01940 | 0.01471 | 1.319 | 0.187 | [-0.00944, 0.04824] |
| Q280: Employment status - Respondent's Spouse = 其他 | -0.02041 | 0.01576 | -1.295 | 0.195 | [-0.05129, 0.01047] |
| Q280: Employment status - Respondent's Spouse = Missing | -0.00014 | 0.00816 | -0.017 | 0.986 | [-0.01612, 0.01585] |
| Q281: Respondent - Occupational group = 专业和技术群体 | -0.02172 | 0.00961 | -2.261 | 0.024 | [-0.04055, -0.00289] |
| Q281: Respondent - Occupational group = 高级行政管理 | 0.00703 | 0.01522 | 0.462 | 0.644 | [-0.02280, 0.03686] |
| Q281: Respondent - Occupational group = 文员、办事人员 | -0.01379 | 0.00986 | -1.399 | 0.162 | [-0.03311, 0.00552] |
| Q281: Respondent - Occupational group = 销售 | -0.01503 | 0.00881 | -1.706 | 0.088 | [-0.03229, 0.00224] |
| Q281: Respondent - Occupational group = 服务 | -0.01514 | 0.00930 | -1.627 | 0.104 | [-0.03337, 0.00310] |
| Q281: Respondent - Occupational group = 技术工人 | -0.01804 | 0.00893 | -2.020 | 0.043 | [-0.03554, -0.00054] |
| Q281: Respondent - Occupational group = 半技术工人 | -0.02460 | 0.00953 | -2.583 | 0.010 | [-0.04327, -0.00593] |
| Q281: Respondent - Occupational group = 无技术工人 | -0.02027 | 0.01241 | -1.634 | 0.102 | [-0.04459, 0.00405] |
| Q281: Respondent - Occupational group = 农场工人 | -0.03821 | 0.01081 | -3.536 | <0.001 | [-0.05939, -0.01703] |
| Q281: Respondent - Occupational group = 农场管理者 | -0.01143 | 0.01741 | -0.656 | 0.512 | [-0.04556, 0.02270] |
| Q281: Respondent - Occupational group = Missing | -0.01580 | 0.01016 | -1.555 | 0.120 | [-0.03571, 0.00412] |
| Q282: Respondent's Spouse - Occupational group = 无工作 | 0.00850 | 0.00969 | 0.877 | 0.380 | [-0.01049, 0.02748] |
| Q282: Respondent's Spouse - Occupational group = 专业和技术群体 | 0.00339 | 0.00920 | 0.369 | 0.712 | [-0.01464, 0.02143] |
| Q282: Respondent's Spouse - Occupational group = 高级行政管理 | -0.00709 | 0.01426 | -0.497 | 0.619 | [-0.03505, 0.02086] |

| Term | beta | SE | z | p | 95% CI |
|---|---|---|---|---|---|
| Q282: Respondent's Spouse - Occupational group = 文员、办事人员 | 0.01161 | 0.00903 | 1.287 | 0.198 | [-0.00608, 0.02931] |
| Q282: Respondent's Spouse - Occupational group = 销售 | 0.00032 | 0.00827 | 0.038 | 0.969 | [-0.01590, 0.01653] |
| Q282: Respondent's Spouse - Occupational group = 服务 | -0.00386 | 0.00835 | -0.462 | 0.644 | [-0.02022, 0.01250] |
| Q282: Respondent's Spouse - Occupational group = 半技术工人 | -0.00867 | 0.00825 | -1.051 | 0.293 | [-0.02484, 0.00750] |
| Q282: Respondent's Spouse - Occupational group = 无技术工人 | 0.00308 | 0.01034 | 0.298 | 0.766 | [-0.01718, 0.02334] |
| Q282: Respondent's Spouse - Occupational group = 农场工人 | 0.01167 | 0.01062 | 1.099 | 0.272 | [-0.00915, 0.03249] |
| Q282: Respondent's Spouse - Occupational group = 农场管理者 | 0.00973 | 0.01595 | 0.610 | 0.542 | [-0.02153, 0.04099] |
| Q282: Respondent's Spouse - Occupational group = Missing | -0.01011 | 0.01205 | -0.839 | 0.402 | [-0.03373, 0.01351] |
| Q283: Respondent's Father - Occupational group (when respondent was 14 years old) = 无工作 | -0.02211 | 0.00693 | -3.190 | 0.001 | [-0.03569, -0.00852] |
| Q283: Respondent's Father - Occupational group (when respondent was 14 years old) = 专业和技术群体 | -0.01895 | 0.00807 | -2.347 | 0.019 | [-0.03477, -0.00313] |
| Q283: Respondent's Father - Occupational group (when respondent was 14 years old) = 高级行政管理 | -0.01387 | 0.01367 | -1.015 | 0.310 | [-0.04067, 0.01292] |
| Q283: Respondent's Father - Occupational group (when respondent was 14 years old) = 文员、办事人员 | -0.01939 | 0.00927 | -2.091 | 0.037 | [-0.03756, -0.00121] |
| Q283: Respondent's Father - Occupational group (when respondent was 14 years old) = 销售 | -0.01359 | 0.01089 | -1.248 | 0.212 | [-0.03495, 0.00776] |
| Q283: Respondent's Father - Occupational group (when respondent was 14 years old) = 服务 | -0.00671 | 0.00926 | -0.725 | 0.469 | [-0.02486, 0.01144] |
| Q283: Respondent's Father - Occupational group (when respondent was 14 years old) = 技术工人 | -0.01881 | 0.00636 | -2.958 | 0.003 | [-0.03127, -0.00635] |
| Q283: Respondent's Father - Occupational group (when respondent was 14 years old) = 半技术工人 | -0.00603 | 0.00746 | -0.808 | 0.419 | [-0.02066, 0.00860] |
| Q283: Respondent's Father - Occupational group (when respondent was 14 years old) = 无技术工人 | -0.00801 | 0.00999 | -0.802 | 0.423 | [-0.02759, 0.01157] |
| Q283: Respondent's Father - Occupational group (when respondent was 14 years old) = 农场管理者 | -0.00282 | 0.00787 | -0.358 | 0.720 | [-0.01824, 0.01261] |
| Q283: Respondent's Father - Occupational group (when respondent was 14 years old) = Missing | -0.00251 | 0.00899 | -0.279 | 0.780 | [-0.02012, 0.01511] |
| Q284: Sector of employment = 政府和国有企事业单位 | -0.00324 | 0.00546 | -0.593 | 0.553 | [-0.01394, 0.00747] |
| Q284: Sector of employment = 民间非营利组织 | -0.02831 | 0.01591 | -1.779 | 0.075 | [-0.05949, 0.00288] |
| Q284: Sector of employment = Missing | 0.00820 | 0.00499 | 1.643 | 0.100 | [-0.00158, 0.01799] |
| Q285: Are you the chief wage earner in your house = 是 | 0.00382 | 0.00444 | 0.861 | 0.389 | [-0.00487, 0.01251] |
| Q285: Are you the chief wage earner in your house = Missing | 0.00308 | 0.02792 | 0.110 | 0.912 | [-0.05165, 0.05782] |
| Q286: Family savings during past year = 收入大于支出 | -0.01933 | 0.00396 | -4.881 | <0.001 | [-0.02710, -0.01157] |
| Q286: Family savings during past year = 支出大于收入，动用以前的积蓄 | -0.00375 | 0.00579 | -0.648 | 0.517 | [-0.01510, 0.00760] |
| Q286: Family savings during past year = 支出大于收入，不但动用积蓄，还借了款 | 0.01001 | 0.00796 | 1.257 | 0.209 | [-0.00560, 0.02562] |
| Q286: Family savings during past year = Missing | 0.01030 | 0.01977 | 0.521 | 0.602 | [-0.02845, 0.04906] |

**Table S24: Complete GLM paired-distance regression.** HC3 standard errors and 95% confidence intervals.

| Term | beta | SE | z | p | 95% CI |
| --- | --- | --- | --- | --- | --- |
| Intercept | 0.06046 | 0.02135 | 2.832 | 0.005 | [0.01861, 0.10230] |
| Q262: Age | -0.00081 | 0.00022 | -3.704 | <0.001 | [-0.00124, -0.00038] |
| Q270: Number of people in household | 0.00045 | 0.00147 | 0.305 | 0.760 | [-0.00244, 0.00333] |
| Q274: How many children do you have | 0.00333 | 0.00287 | 1.159 | 0.246 | [-0.00230, 0.00896] |
| Q287: Social class (subjective) | 0.03879 | 0.00297 | 13.064 | <0.001 | [0.03297, 0.04460] |
| Q288: Scale of incomes | 0.00204 | 0.00126 | 1.620 | 0.105 | [-0.00043, 0.00451] |
| Q260: Sex = 男 | 0.00365 | 0.00438 | 0.833 | 0.405 | [-0.00493, 0.01223] |
| Q271: Do you live with your parents = 与父母同住 | -0.00696 | 0.00542 | -1.283 | 0.199 | [-0.01759, 0.00367] |
| Q271: Do you live with your parents = 与配偶父母同住 | -0.00289 | 0.00717 | -0.403 | 0.687 | [-0.01695, 0.01117] |
| Q271: Do you live with your parents = 与父母和配偶父母同住 | -0.00535 | 0.01415 | -0.379 | 0.705 | [-0.03308, 0.02237] |
| Q271: Do you live with your parents = Missing | 0.00120 | 0.02449 | 0.049 | 0.961 | [-0.04680, 0.04921] |
| Q272: Language at home = 方言 | 0.01431 | 0.00459 | 3.119 | 0.002 | [0.00532, 0.02331] |
| Q272: Language at home = Missing | 0.00514 | 0.04407 | 0.117 | 0.907 | [-0.08123, 0.09152] |
| Q273: Marital status = 同居 | 0.02824 | 0.01908 | 1.480 | 0.139 | [-0.00916, 0.06563] |
| Q273: Marital status = 离异 | 0.01208 | 0.02141 | 0.564 | 0.573 | [-0.02988, 0.05404] |
| Q273: Marital status = 分居 | 0.02946 | 0.03005 | 0.980 | 0.327 | [-0.02944, 0.08836] |
| Q273: Marital status = 丧偶 | 0.04126 | 0.02178 | 1.895 | 0.058 | [-0.00142, 0.08394] |
| Q273: Marital status = 单身 | 0.03042 | 0.01931 | 1.576 | 0.115 | [-0.00742, 0.06826] |
| Q273: Marital status = Missing | 0.00492 | 0.03266 | 0.150 | 0.880 | [-0.05910, 0.06894] |
| Q275: Highest educational level: Respondent [ISCED 2011] = 小学及以下 | 0.03895 | 0.00576 | 6.759 | <0.001 | [0.02765, 0.05024] |
| Q275: Highest educational level: Respondent [ISCED 2011] = 高中及以上 | -0.02390 | 0.00524 | -4.563 | <0.001 | [-0.03417, -0.01364] |
| Q275: Highest educational level: Respondent [ISCED 2011] = Missing | 0.00253 | 0.02191 | 0.116 | 0.908 | [-0.04042, 0.04548] |
| Q276: Highest educational level: Respondent's Spouse [ISCED 2011] = 小学及以下 | 0.01382 | 0.00600 | 2.304 | 0.021 | [0.00206, 0.02558] |
| Q276: Highest educational level: Respondent's Spouse [ISCED 2011] = 高中及以上 | 0.00047 | 0.00530 | 0.089 | 0.929 | [-0.00991, 0.01085] |
| Q276: Highest educational level: Respondent's Spouse [ISCED 2011] = Missing | 0.00052 | 0.01764 | 0.029 | 0.977 | [-0.03406, 0.03509] |
| Q277: Highest educational level: Respondent's Mother [ISCED 2011] = 小学及以下 | -0.01013 | 0.00604 | -1.677 | 0.094 | [-0.02197, 0.00171] |
| Q277: Highest educational level: Respondent's Mother [ISCED 2011] = 高中及以上 | -0.00587 | 0.00639 | -0.919 | 0.358 | [-0.01840, 0.00665] |
| Q277: Highest educational level: Respondent's Mother [ISCED 2011] = Missing | -0.02536 | 0.01223 | -2.074 | 0.038 | [-0.04933, -0.00139] |
| Q278: Highest educational level: Respondent's Father [ISCED 2011] = 小学及以下 | -0.00510 | 0.00623 | -0.818 | 0.413 | [-0.01731, 0.00712] |
| Q278: Highest educational level: Respondent's Father [ISCED 2011] = 高中及以上 | -0.00144 | 0.00783 | -0.184 | 0.854 | [-0.01678, 0.01390] |
| Q278: Highest educational level: Respondent's Father [ISCED 2011] = Missing | 0.00572 | 0.01267 | 0.451 | 0.652 | [-0.01912, 0.03056] |
| Q279: Employment status = 兼职 | 0.01056 | 0.00906 | 1.166 | 0.244 | [-0.00719, 0.02831] |
| Q279: Employment status = 个体户 | 0.00305 | 0.00835 | 0.365 | 0.715 | [-0.01332, 0.01941] |
| Q279: Employment status = 退休 | 0.01003 | 0.00853 | 1.176 | 0.240 | [-0.00669, 0.02676] |
| Q279: Employment status = 家庭主妇 | -0.00084 | 0.00705 | -0.119 | 0.905 | [-0.01467, 0.01299] |
| Q279: Employment status = 学生 | -0.05008 | 0.01137 | -4.406 | <0.001 | [-0.07236, -0.02781] |
| Q279: Employment status = 失业 | -0.00108 | 0.01007 | -0.108 | 0.914 | [-0.02083, 0.01866] |
| Q279: Employment status = 其他 | -0.01022 | 0.01429 | -0.715 | 0.475 | [-0.03822, 0.01779] |
| Q279: Employment status = Missing | 0.01234 | 0.00944 | 1.307 | 0.191 | [-0.00616, 0.03084] |
| Q280: Employment status - Respondent's Spouse = 兼职 | -0.01926 | 0.01029 | -1.871 | 0.061 | [-0.03943, 0.00091] |
| Q280: Employment status - Respondent's Spouse = 个体户 | -0.00968 | 0.00810 | -1.195 | 0.232 | [-0.02555, 0.00620] |
| Q280: Employment status - Respondent's Spouse = 退休 | 0.00053 | 0.00939 | 0.056 | 0.955 | [-0.01787, 0.01893] |
| Q280: Employment status - Respondent's Spouse = 家庭主妇 | -0.02557 | 0.00897 | -2.851 | 0.004 | [-0.04315, -0.00799] |
| Q280: Employment status - Respondent's Spouse = 学生 | -0.01040 | 0.01334 | -0.779 | 0.436 | [-0.03655, 0.01575] |
| Q280: Employment status - Respondent's Spouse = 失业 | 0.02179 | 0.01278 | 1.705 | 0.088 | [-0.00325, 0.04684] |
| Q280: Employment status - Respondent's Spouse = 其他 | 0.01378 | 0.01537 | 0.897 | 0.370 | [-0.01634, 0.04390] |
| Q280: Employment status - Respondent's Spouse = Missing | 0.01583 | 0.00874 | 1.812 | 0.070 | [-0.00130, 0.03296] |
| Q281: Respondent - Occupational group = 专业和技术群体 | -0.01593 | 0.00931 | -1.710 | 0.087 | [-0.03418, 0.00233] |
| Q281: Respondent - Occupational group = 高级行政管理 | -0.00110 | 0.01567 | -0.070 | 0.944 | [-0.03181, 0.02961] |
| Q281: Respondent - Occupational group = 文员、办事人员 | -0.02256 | 0.00939 | -2.404 | 0.016 | [-0.04096, -0.00417] |
| Q281: Respondent - Occupational group = 销售 | -0.01591 | 0.00868 | -1.832 | 0.067 | [-0.03293, 0.00111] |
| Q281: Respondent - Occupational group = 服务 | -0.01714 | 0.00935 | -1.833 | 0.067 | [-0.03546, 0.00118] |
| Q281: Respondent - Occupational group = 技术工人 | -0.01801 | 0.00878 | -2.050 | 0.040 | [-0.03523, -0.00079] |
| Q281: Respondent - Occupational group = 半技术工人 | -0.01996 | 0.00912 | -2.190 | 0.029 | [-0.03783, -0.00209] |
| Q281: Respondent - Occupational group = 无技术工人 | -0.01806 | 0.01164 | -1.551 | 0.121 | [-0.04089, 0.00476] |
| Q281: Respondent - Occupational group = 农场工人 | -0.02510 | 0.01109 | -2.264 | 0.024 | [-0.04683, -0.00337] |
| Q281: Respondent - Occupational group = 农场管理者 | -0.00063 | 0.01682 | -0.037 | 0.970 | [-0.03360, 0.03234] |
| Q281: Respondent - Occupational group = Missing | -0.00663 | 0.01042 | -0.637 | 0.524 | [-0.02705, 0.01378] |
| Q282: Respondent's Spouse - Occupational group = 无工作 | -0.01027 | 0.00951 | -1.080 | 0.280 | [-0.02890, 0.00836] |
| Q282: Respondent's Spouse - Occupational group = 专业和技术群体 | -0.01325 | 0.00951 | -1.394 | 0.163 | [-0.03189, 0.00538] |
| Q282: Respondent's Spouse - Occupational group = 高级行政管理 | -0.01930 | 0.01457 | -1.325 | 0.185 | [-0.04786, 0.00926] |

| Term | beta | SE | z | p | 95% CI |
| --- | --- | --- | --- | --- | --- |
| Q282: Respondent's Spouse - Occupational group = 文员、办事人员 | 0.00818 | 0.00980 | 0.835 | 0.404 | [-0.01103, 0.02739] |
| Q282: Respondent's Spouse - Occupational group = 销售 | -0.01160 | 0.00822 | -1.411 | 0.158 | [-0.02772, 0.00452] |
| Q282: Respondent's Spouse - Occupational group = 服务 | -0.00780 | 0.00867 | -0.900 | 0.368 | [-0.02480, 0.00920] |
| Q282: Respondent's Spouse - Occupational group = 半技术工人 | -0.01837 | 0.00817 | -2.247 | 0.025 | [-0.03439, -0.00234] |
| Q282: Respondent's Spouse - Occupational group = 无技术工人 | -0.00199 | 0.01095 | -0.181 | 0.856 | [-0.02346, 0.01948] |
| Q282: Respondent's Spouse - Occupational group = 农场工人 | -0.00968 | 0.01073 | -0.902 | 0.367 | [-0.03070, 0.01135] |
| Q282: Respondent's Spouse - Occupational group = 农场管理者 | 0.00251 | 0.01644 | 0.152 | 0.879 | [-0.02973, 0.03474] |
| Q282: Respondent's Spouse - Occupational group = Missing | -0.02382 | 0.01243 | -1.917 | 0.055 | [-0.04818, 0.00053] |
| Q283: Respondent's Father - Occupational group (when respondent was 14 years old) = 无工作 | -0.02005 | 0.00715 | -2.805 | 0.005 | [-0.03405, -0.00604] |
| Q283: Respondent's Father - Occupational group (when respondent was 14 years old) = 专业和技术群体 | -0.02040 | 0.00858 | -2.378 | 0.017 | [-0.03722, -0.00359] |
| Q283: Respondent's Father - Occupational group (when respondent was 14 years old) = 高级行政管理 | -0.01299 | 0.01299 | -0.999 | 0.318 | [-0.03845, 0.01248] |
| Q283: Respondent's Father - Occupational group (when respondent was 14 years old) = 文员、办事人员 | -0.01909 | 0.00925 | -2.065 | 0.039 | [-0.03721, -0.00097] |
| Q283: Respondent's Father - Occupational group (when respondent was 14 years old) = 销售 | -0.01385 | 0.01042 | -1.329 | 0.184 | [-0.03428, 0.00658] |
| Q283: Respondent's Father - Occupational group (when respondent was 14 years old) = 服务 | -0.00353 | 0.00997 | -0.354 | 0.723 | [-0.02308, 0.01602] |
| Q283: Respondent's Father - Occupational group (when respondent was 14 years old) = 技术工人 | -0.01929 | 0.00667 | -2.894 | 0.004 | [-0.03235, -0.00623] |
| Q283: Respondent's Father - Occupational group (when respondent was 14 years old) = 半技术工人 | -0.00135 | 0.00703 | -0.192 | 0.848 | [-0.01512, 0.01243] |
| Q283: Respondent's Father - Occupational group (when respondent was 14 years old) = 无技术工人 | -0.00214 | 0.01009 | -0.212 | 0.832 | [-0.02193, 0.01764] |
| Q283: Respondent's Father - Occupational group (when respondent was 14 years old) = 农场管理者 | -0.00240 | 0.00796 | -0.302 | 0.763 | [-0.01799, 0.01319] |
| Q283: Respondent's Father - Occupational group (when respondent was 14 years old) = Missing | -0.00493 | 0.00869 | -0.567 | 0.571 | [-0.02196, 0.01211] |
| Q284: Sector of employment = 政府和国有企事业单位 | -0.00380 | 0.00553 | -0.686 | 0.493 | [-0.01465, 0.00705] |
| Q284: Sector of employment = 民间非营利组织 | -0.01543 | 0.01836 | -0.840 | 0.401 | [-0.05141, 0.02056] |
| Q284: Sector of employment = Missing | 0.01588 | 0.00503 | 3.156 | 0.002 | [0.00602, 0.02574] |
| Q285: Are you the chief wage earner in your house = 是 | -0.00622 | 0.00449 | -1.385 | 0.166 | [-0.01501, 0.00258] |
| Q285: Are you the chief wage earner in your house = Missing | -0.02005 | 0.02377 | -0.844 | 0.399 | [-0.06663, 0.02653] |
| Q286: Family savings during past year = 收入大于支出 | -0.01498 | 0.00410 | -3.650 | <0.001 | [-0.02303, -0.00694] |
| Q286: Family savings during past year = 支出大于收入，动用以前的积蓄 | 0.01083 | 0.00568 | 1.907 | 0.056 | [-0.00030, 0.02197] |
| Q286: Family savings during past year = 支出大于收入，不但动用积蓄，还借了款 | 0.01892 | 0.00766 | 2.471 | 0.013 | [0.00391, 0.03392] |
| Q286: Family savings during past year = Missing | -0.01185 | 0.01817 | -0.652 | 0.514 | [-0.04746, 0.02375] |

**Table S25: Complete GPT paired-distance regression.** HC3 standard errors and 95% confidence intervals.

| Term | beta | SE | z | p | 95% CI |
|---|---|---|---|---|---|
| Intercept | 0.10722 | 0.01962 | 5.465 | <0.001 | [0.06876, 0.14567] |
| Q262: Age | -0.00044 | 0.00020 | -2.231 | 0.026 | [-0.00084, -0.00005] |
| Q270: Number of people in household | 0.00092 | 0.00127 | 0.725 | 0.469 | [-0.00157, 0.00342] |
| Q274: How many children do you have | 0.00233 | 0.00245 | 0.950 | 0.342 | [-0.00247, 0.00713] |
| Q287: Social class (subjective) | 0.01530 | 0.00269 | 5.692 | <0.001 | [0.01003, 0.02056] |
| Q288: Scale of incomes | -0.00135 | 0.00118 | -1.139 | 0.255 | [-0.00367, 0.00097] |
| Q260: Sex = 男 | 0.00873 | 0.00400 | 2.184 | 0.029 | [0.00090, 0.01656] |
| Q271: Do you live with your parents = 与父母同住 | -0.01441 | 0.00500 | -2.885 | 0.004 | [-0.02421, -0.00462] |
| Q271: Do you live with your parents = 与配偶父母同住 | -0.00646 | 0.00654 | -0.988 | 0.323 | [-0.01928, 0.00636] |
| Q271: Do you live with your parents = 与父母和配偶父母同住 | -0.02315 | 0.01464 | -1.581 | 0.114 | [-0.05186, 0.00555] |
| Q271: Do you live with your parents = Missing | -0.00870 | 0.02842 | -0.306 | 0.760 | [-0.06439, 0.04700] |
| Q272: Language at home = 方言 | 0.00597 | 0.00418 | 1.427 | 0.154 | [-0.00223, 0.01417] |
| Q272: Language at home = Missing | -0.00651 | 0.03402 | -0.191 | 0.848 | [-0.07319, 0.06017] |
| Q273: Marital status = 同居 | -0.00573 | 0.02234 | -0.256 | 0.798 | [-0.04952, 0.03806] |
| Q273: Marital status = 离异 | -0.00811 | 0.02044 | -0.397 | 0.691 | [-0.04818, 0.03195] |
| Q273: Marital status = 分居 | 0.01083 | 0.02314 | 0.468 | 0.640 | [-0.03453, 0.05618] |
| Q273: Marital status = 丧偶 | 0.00429 | 0.01880 | 0.228 | 0.820 | [-0.03256, 0.04114] |
| Q273: Marital status = 单身 | 0.00508 | 0.01690 | 0.301 | 0.763 | [-0.02803, 0.03820] |
| Q273: Marital status = Missing | 0.01592 | 0.02426 | 0.656 | 0.512 | [-0.03164, 0.06347] |
| Q275: Highest educational level: Respondent [ISCED 2011] = 小学及以下 | 0.00762 | 0.00515 | 1.478 | 0.139 | [-0.00248, 0.01772] |
| Q275: Highest educational level: Respondent [ISCED 2011] = 高中及以上 | -0.01355 | 0.00495 | -2.737 | 0.006 | [-0.02325, -0.00385] |
| Q275: Highest educational level: Respondent [ISCED 2011] = Missing | -0.00439 | 0.02025 | -0.217 | 0.828 | [-0.04408, 0.03530] |
| Q276: Highest educational level: Respondent's Spouse [ISCED 2011] = 小学及以下 | -0.00050 | 0.00532 | -0.095 | 0.924 | [-0.01093, 0.00992] |
| Q276: Highest educational level: Respondent's Spouse [ISCED 2011] = 高中及以上 | -0.00047 | 0.00506 | -0.092 | 0.927 | [-0.01038, 0.00945] |
| Q276: Highest educational level: Respondent's Spouse [ISCED 2011] = Missing | 0.00694 | 0.01680 | 0.413 | 0.679 | [-0.02599, 0.03987] |
| Q277: Highest educational level: Respondent's Mother [ISCED 2011] = 小学及以下 | -0.01487 | 0.00550 | -2.702 | 0.007 | [-0.02566, -0.00408] |
| Q277: Highest educational level: Respondent's Mother [ISCED 2011] = 高中及以上 | -0.01309 | 0.00623 | -2.100 | 0.036 | [-0.02530, -0.00087] |
| Q277: Highest educational level: Respondent's Mother [ISCED 2011] = Missing | -0.01182 | 0.01133 | -1.043 | 0.297 | [-0.03402, 0.01038] |
| Q278: Highest educational level: Respondent's Father [ISCED 2011] = 小学及以下 | 0.00124 | 0.00570 | 0.217 | 0.828 | [-0.00994, 0.01241] |
| Q278: Highest educational level: Respondent's Father [ISCED 2011] = 高中及以上 | 0.00720 | 0.00757 | 0.951 | 0.342 | [-0.00764, 0.02203] |
| Q278: Highest educational level: Respondent's Father [ISCED 2011] = Missing | 0.00550 | 0.01211 | 0.454 | 0.650 | [-0.01823, 0.02922] |
| Q279: Employment status = 兼职 | 0.01209 | 0.00850 | 1.422 | 0.155 | [-0.00458, 0.02876] |
| Q279: Employment status = 个体户 | -0.00374 | 0.00781 | -0.479 | 0.632 | [-0.01904, 0.01157] |
| Q279: Employment status = 退休 | 0.01746 | 0.00756 | 2.310 | 0.021 | [0.00265, 0.03227] |
| Q279: Employment status = 家庭主妇 | 0.01340 | 0.00647 | 2.071 | 0.038 | [0.00072, 0.02608] |
| Q279: Employment status = 学生 | -0.02707 | 0.01017 | -2.661 | 0.008 | [-0.04700, -0.00713] |
| Q279: Employment status = 失业 | 0.00838 | 0.00994 | 0.843 | 0.399 | [-0.01110, 0.02787] |
| Q279: Employment status = 其他 | -0.00347 | 0.01246 | -0.278 | 0.781 | [-0.02789, 0.02095] |
| Q279: Employment status = Missing | 0.00295 | 0.00857 | 0.344 | 0.730 | [-0.01384, 0.01975] |
| Q280: Employment status - Respondent's Spouse = 兼职 | -0.01427 | 0.00900 | -1.586 | 0.113 | [-0.03190, 0.00336] |
| Q280: Employment status - Respondent's Spouse = 个体户 | 0.00232 | 0.00773 | 0.301 | 0.764 | [-0.01283, 0.01747] |
| Q280: Employment status - Respondent's Spouse = 退休 | -0.00005 | 0.00828 | -0.006 | 0.995 | [-0.01628, 0.01617] |
| Q280: Employment status - Respondent's Spouse = 家庭主妇 | -0.01711 | 0.00788 | -2.172 | 0.030 | [-0.03255, -0.00167] |
| Q280: Employment status - Respondent's Spouse = 学生 | -0.00650 | 0.01269 | -0.512 | 0.608 | [-0.03137, 0.01837] |
| Q280: Employment status - Respondent's Spouse = 失业 | 0.01631 | 0.01249 | 1.306 | 0.192 | [-0.00817, 0.04079] |
| Q280: Employment status - Respondent's Spouse = 其他 | -0.01337 | 0.01318 | -1.015 | 0.310 | [-0.03920, 0.01245] |
| Q280: Employment status - Respondent's Spouse = Missing | 0.00434 | 0.00790 | 0.549 | 0.583 | [-0.01115, 0.01983] |
| Q281: Respondent - Occupational group = 专业和技术群体 | -0.01401 | 0.00877 | -1.597 | 0.110 | [-0.03121, 0.00318] |
| Q281: Respondent - Occupational group = 高级行政管理 | -0.01474 | 0.01308 | -1.126 | 0.260 | [-0.04038, 0.01091] |
| Q281: Respondent - Occupational group = 文员、办事人员 | -0.00717 | 0.00878 | -0.816 | 0.414 | [-0.02438, 0.01004] |
| Q281: Respondent - Occupational group = 销售 | -0.01542 | 0.00811 | -1.902 | 0.057 | [-0.03132, 0.00047] |
| Q281: Respondent - Occupational group = 服务 | -0.00681 | 0.00868 | -0.785 | 0.433 | [-0.02382, 0.01020] |
| Q281: Respondent - Occupational group = 技术工人 | -0.00680 | 0.00799 | -0.852 | 0.394 | [-0.02246, 0.00885] |
| Q281: Respondent - Occupational group = 半技术工人 | -0.02078 | 0.00902 | -2.303 | 0.021 | [-0.03846, -0.00310] |
| Q281: Respondent - Occupational group = 无技术工人 | -0.02060 | 0.01046 | -1.969 | 0.049 | [-0.04110, -0.00010] |
| Q281: Respondent - Occupational group = 农场工人 | -0.04242 | 0.00983 | -4.314 | <0.001 | [-0.06169, -0.02315] |
| Q281: Respondent - Occupational group = 农场管理者 | -0.02328 | 0.01569 | -1.484 | 0.138 | [-0.05402, 0.00747] |
| Q281: Respondent - Occupational group = Missing | -0.00303 | 0.00963 | -0.315 | 0.753 | [-0.02190, 0.01584] |
| Q282: Respondent's Spouse - Occupational group = 无工作 | -0.00327 | 0.00887 | -0.368 | 0.713 | [-0.02065, 0.01412] |
| Q282: Respondent's Spouse - Occupational group = 专业和技术群体 | -0.00637 | 0.00876 | -0.728 | 0.467 | [-0.02354, 0.01079] |
| Q282: Respondent's Spouse - Occupational group = 高级行政管理 | -0.01825 | 0.01356 | -1.347 | 0.178 | [-0.04482, 0.00832] |

| Term | beta | SE | z | p | 95% CI |
|---|---|---|---|---|---|
| Q282: Respondent's Spouse - Occupational group = 文员、办事人员 | 0.00831 | 0.00917 | 0.907 | 0.365 | [-0.00966, 0.02629] |
| Q282: Respondent's Spouse - Occupational group = 销售 | -0.00474 | 0.00781 | -0.607 | 0.544 | [-0.02005, 0.01057] |
| Q282: Respondent's Spouse - Occupational group = 服务 | -0.01272 | 0.00841 | -1.512 | 0.130 | [-0.02920, 0.00377] |
| Q282: Respondent's Spouse - Occupational group = 半技术工人 | -0.00652 | 0.00784 | -0.832 | 0.405 | [-0.02189, 0.00884] |
| Q282: Respondent's Spouse - Occupational group = 无技术工人 | 0.00390 | 0.00926 | 0.421 | 0.673 | [-0.01425, 0.02206] |
| Q282: Respondent's Spouse - Occupational group = 农场工人 | 0.00415 | 0.00986 | 0.421 | 0.673 | [-0.01517, 0.02348] |
| Q282: Respondent's Spouse - Occupational group = 农场管理者 | -0.00419 | 0.01424 | -0.294 | 0.769 | [-0.03210, 0.02372] |
| Q282: Respondent's Spouse - Occupational group = Missing | -0.00748 | 0.01181 | -0.634 | 0.526 | [-0.03063, 0.01566] |
| Q283: Respondent's Father - Occupational group (when respondent was 14 years old) = 无工作 | -0.02295 | 0.00668 | -3.432 | <0.001 | [-0.03605, -0.00984] |
| Q283: Respondent's Father - Occupational group (when respondent was 14 years old) = 专业和技术群体 | -0.01911 | 0.00772 | -2.475 | 0.013 | [-0.03424, -0.00397] |
| Q283: Respondent's Father - Occupational group (when respondent was 14 years old) = 高级行政管理 | -0.01779 | 0.01290 | -1.379 | 0.168 | [-0.04309, 0.00750] |
| Q283: Respondent's Father - Occupational group (when respondent was 14 years old) = 文员、办事人员 | -0.01483 | 0.00898 | -1.652 | 0.098 | [-0.03243, 0.00276] |
| Q283: Respondent's Father - Occupational group (when respondent was 14 years old) = 销售 | -0.00853 | 0.00960 | -0.888 | 0.374 | [-0.02735, 0.01029] |
| Q283: Respondent's Father - Occupational group (when respondent was 14 years old) = 服务 | 0.00569 | 0.00948 | 0.601 | 0.548 | [-0.01288, 0.02427] |
| Q283: Respondent's Father - Occupational group (when respondent was 14 years old) = 技术工人 | -0.01903 | 0.00614 | -3.098 | 0.002 | [-0.03107, -0.00699] |
| Q283: Respondent's Father - Occupational group (when respondent was 14 years old) = 半技术工人 | -0.00531 | 0.00677 | -0.784 | 0.433 | [-0.01857, 0.00796] |
| Q283: Respondent's Father - Occupational group (when respondent was 14 years old) = 无技术工人 | -0.00550 | 0.00881 | -0.625 | 0.532 | [-0.02276, 0.01176] |
| Q283: Respondent's Father - Occupational group (when respondent was 14 years old) = 农场管理者 | 0.00301 | 0.00692 | 0.434 | 0.664 | [-0.01056, 0.01658] |
| Q283: Respondent's Father - Occupational group (when respondent was 14 years old) = Missing | -0.00706 | 0.00779 | -0.905 | 0.365 | [-0.02234, 0.00822] |
| Q284: Sector of employment = 政府和国有企事业单位 | -0.00522 | 0.00514 | -1.015 | 0.310 | [-0.01529, 0.00486] |
| Q284: Sector of employment = 民间非营利组织 | -0.01543 | 0.01276 | -1.209 | 0.227 | [-0.04045, 0.00958] |
| Q284: Sector of employment = Missing | 0.01712 | 0.00456 | 3.756 | <0.001 | [0.00818, 0.02605] |
| Q285: Are you the chief wage earner in your house = 是 | -0.00368 | 0.00411 | -0.895 | 0.371 | [-0.01173, 0.00438] |
| Q285: Are you the chief wage earner in your house = Missing | -0.01056 | 0.02277 | -0.464 | 0.643 | [-0.05519, 0.03407] |
| Q286: Family savings during past year = 收入大于支出 | -0.02227 | 0.00369 | -6.034 | <0.001 | [-0.02950, -0.01504] |
| Q286: Family savings during past year = 支出大于收入，动用以前的积蓄 | 0.00472 | 0.00523 | 0.901 | 0.368 | [-0.00554, 0.01497] |
| Q286: Family savings during past year = 支出大于收入，不但动用积蓄，还借了款 | 0.01901 | 0.00733 | 2.593 | 0.010 | [0.00464, 0.03338] |
| Q286: Family savings during past year = Missing | -0.01677 | 0.01724 | -0.973 | 0.331 | [-0.05055, 0.01701] |

**Table S26: Complete Gemini paired-distance regression.** HC3 standard errors and 95% confidence intervals.

| Term | beta | SE | z | p | 95% CI |
|---|---|---|---|---|---|
| Intercept | 0.08569 | 0.02027 | 4.227 | <0.001 | [0.04595, 0.12542] |
| Q262: Age | -0.00062 | 0.00022 | -2.853 | 0.004 | [-0.00104, -0.00019] |
| Q270: Number of people in household | 0.00110 | 0.00136 | 0.807 | 0.420 | [-0.00157, 0.00377] |
| Q274: How many children do you have | 0.00305 | 0.00269 | 1.132 | 0.258 | [-0.00223, 0.00833] |
| Q287: Social class (subjective) | 0.02685 | 0.00291 | 9.219 | <0.001 | [0.02114, 0.03256] |
| Q288: Scale of incomes | -0.00115 | 0.00125 | -0.918 | 0.359 | [-0.00360, 0.00131] |
| Q260: Sex = 男 | 0.00573 | 0.00430 | 1.333 | 0.182 | [-0.00269, 0.01415] |
| Q271: Do you live with your parents = 与父母同住 | -0.00040 | 0.00519 | -0.078 | 0.938 | [-0.01058, 0.00978] |
| Q271: Do you live with your parents = 与配偶父母同住 | -0.00385 | 0.00642 | -0.599 | 0.549 | [-0.01642, 0.00873] |
| Q271: Do you live with your parents = 与父母和配偶父母同住 | -0.00474 | 0.01551 | -0.306 | 0.760 | [-0.03513, 0.02565] |
| Q271: Do you live with your parents = Missing | 0.02084 | 0.02063 | 1.011 | 0.312 | [-0.01958, 0.06127] |
| Q272: Language at home = 方言 | 0.01355 | 0.00441 | 3.075 | 0.002 | [0.00491, 0.02218] |
| Q272: Language at home = Missing | -0.02447 | 0.04061 | -0.603 | 0.547 | [-0.10407, 0.05513] |
| Q273: Marital status = 同居 | 0.00368 | 0.01686 | 0.218 | 0.827 | [-0.02936, 0.03672] |
| Q273: Marital status = 离异 | -0.01344 | 0.02346 | -0.573 | 0.567 | [-0.05941, 0.03254] |
| Q273: Marital status = 分居 | 0.01215 | 0.01822 | 0.667 | 0.505 | [-0.02356, 0.04787] |
| Q273: Marital status = 丧偶 | -0.01904 | 0.02350 | -0.810 | 0.418 | [-0.06510, 0.02703] |
| Q273: Marital status = 单身 | -0.00666 | 0.02114 | -0.315 | 0.753 | [-0.04809, 0.03477] |
| Q273: Marital status = Missing | 0.00798 | 0.03175 | 0.251 | 0.802 | [-0.05424, 0.07020] |
| Q275: Highest educational level: Respondent [ISCED 2011] = 小学及以下 | 0.04084 | 0.00565 | 7.233 | <0.001 | [0.02977, 0.05190] |
| Q275: Highest educational level: Respondent [ISCED 2011] = 高中及以上 | -0.02753 | 0.00522 | -5.276 | <0.001 | [-0.03775, -0.01730] |
| Q275: Highest educational level: Respondent [ISCED 2011] = Missing | 0.00247 | 0.02225 | 0.111 | 0.912 | [-0.04115, 0.04608] |
| Q276: Highest educational level: Respondent's Spouse [ISCED 2011] = 小学及以下 | 0.01205 | 0.00586 | 2.057 | 0.040 | [0.00057, 0.02353] |
| Q276: Highest educational level: Respondent's Spouse [ISCED 2011] = 高中及以上 | -0.00234 | 0.00531 | -0.441 | 0.659 | [-0.01275, 0.00806] |
| Q276: Highest educational level: Respondent's Spouse [ISCED 2011] = Missing | 0.01164 | 0.02009 | 0.580 | 0.562 | [-0.02773, 0.05102] |
| Q277: Highest educational level: Respondent's Mother [ISCED 2011] = 小学及以下 | -0.01474 | 0.00585 | -2.517 | 0.012 | [-0.02621, -0.00326] |
| Q277: Highest educational level: Respondent's Mother [ISCED 2011] = 高中及以上 | -0.00744 | 0.00649 | -1.146 | 0.252 | [-0.02017, 0.00529] |
| Q277: Highest educational level: Respondent's Mother [ISCED 2011] = Missing | -0.01165 | 0.01245 | -0.936 | 0.349 | [-0.03605, 0.01274] |
| Q278: Highest educational level: Respondent's Father [ISCED 2011] = 小学及以下 | -0.00121 | 0.00599 | -0.203 | 0.839 | [-0.01296, 0.01053] |
| Q278: Highest educational level: Respondent's Father [ISCED 2011] = 高中及以上 | 0.00681 | 0.00824 | 0.827 | 0.408 | [-0.00933, 0.02295] |
| Q278: Highest educational level: Respondent's Father [ISCED 2011] = Missing | 0.00431 | 0.01311 | 0.329 | 0.742 | [-0.02139, 0.03001] |
| Q279: Employment status = 兼职 | 0.01566 | 0.00937 | 1.670 | 0.095 | [-0.00271, 0.03403] |
| Q279: Employment status = 个体户 | -0.00099 | 0.00809 | -0.123 | 0.902 | [-0.01685, 0.01486] |
| Q279: Employment status = 退休 | 0.01606 | 0.00849 | 1.893 | 0.058 | [-0.00057, 0.03269] |
| Q279: Employment status = 家庭主妇 | 0.03013 | 0.00686 | 4.392 | <0.001 | [0.01669, 0.04358] |
| Q279: Employment status = 学生 | -0.03653 | 0.01133 | -3.225 | 0.001 | [-0.05873, -0.01433] |
| Q279: Employment status = 失业 | 0.02730 | 0.01050 | 2.601 | 0.009 | [0.00673, 0.04788] |
| Q279: Employment status = 其他 | 0.01784 | 0.01563 | 1.142 | 0.254 | [-0.01279, 0.04848] |
| Q279: Employment status = Missing | 0.02498 | 0.00932 | 2.681 | 0.007 | [0.00672, 0.04324] |
| Q280: Employment status - Respondent's Spouse = 兼职 | -0.00242 | 0.01123 | -0.215 | 0.830 | [-0.02443, 0.01960] |
| Q280: Employment status - Respondent's Spouse = 个体户 | -0.00014 | 0.00800 | -0.018 | 0.986 | [-0.01581, 0.01553] |
| Q280: Employment status - Respondent's Spouse = 退休 | -0.01170 | 0.00884 | -1.323 | 0.186 | [-0.02903, 0.00563] |
| Q280: Employment status - Respondent's Spouse = 家庭主妇 | -0.01661 | 0.00880 | -1.888 | 0.059 | [-0.03385, 0.00063] |
| Q280: Employment status - Respondent's Spouse = 学生 | 0.00055 | 0.01277 | 0.043 | 0.966 | [-0.02447, 0.02557] |
| Q280: Employment status - Respondent's Spouse = 失业 | 0.01567 | 0.01387 | 1.130 | 0.259 | [-0.01151, 0.04285] |
| Q280: Employment status - Respondent's Spouse = 其他 | -0.00892 | 0.01575 | -0.566 | 0.571 | [-0.03980, 0.02195] |
| Q280: Employment status - Respondent's Spouse = Missing | 0.00606 | 0.00891 | 0.679 | 0.497 | [-0.01142, 0.02353] |
| Q281: Respondent - Occupational group = 专业和技术群体 | -0.01938 | 0.00944 | -2.052 | 0.040 | [-0.03789, -0.00087] |
| Q281: Respondent - Occupational group = 高级行政管理 | -0.00211 | 0.01468 | -0.144 | 0.886 | [-0.03089, 0.02667] |
| Q281: Respondent - Occupational group = 文员、办事人员 | -0.02531 | 0.00936 | -2.704 | 0.007 | [-0.04365, -0.00696] |
| Q281: Respondent - Occupational group = 销售 | -0.00821 | 0.00864 | -0.951 | 0.342 | [-0.02514, 0.00872] |
| Q281: Respondent - Occupational group = 服务 | -0.01415 | 0.00943 | -1.500 | 0.134 | [-0.03263, 0.00434] |
| Q281: Respondent - Occupational group = 技术工人 | -0.02423 | 0.00894 | -2.710 | 0.007 | [-0.04176, -0.00671] |
| Q281: Respondent - Occupational group = 半技术工人 | -0.02740 | 0.00942 | -2.908 | 0.004 | [-0.04587, -0.00893] |
| Q281: Respondent - Occupational group = 无技术工人 | -0.01592 | 0.01155 | -1.379 | 0.168 | [-0.03856, 0.00671] |
| Q281: Respondent - Occupational group = 农场工人 | -0.02652 | 0.01079 | -2.457 | 0.014 | [-0.04767, -0.00536] |
| Q281: Respondent - Occupational group = 农场管理者 | -0.01502 | 0.01710 | -0.878 | 0.380 | [-0.04854, 0.01850] |
| Q281: Respondent - Occupational group = Missing | -0.00474 | 0.01083 | -0.438 | 0.662 | [-0.02598, 0.01649] |
| Q282: Respondent's Spouse - Occupational group = 无工作 | -0.00257 | 0.00897 | -0.286 | 0.775 | [-0.02015, 0.01501] |
| Q282: Respondent's Spouse - Occupational group = 专业和技术群体 | -0.01968 | 0.00882 | -2.230 | 0.026 | [-0.03697, -0.00239] |
| Q282: Respondent's Spouse - Occupational group = 高级行政管理 | -0.01939 | 0.01279 | -1.516 | 0.130 | [-0.04446, 0.00569] |

| Term | beta | SE | z | p | 95% CI |
|---|---|---|---|---|---|
| Q282: Respondent's Spouse - Occupational group = 文员、办事人员 | 0.00389 | 0.00983 | 0.395 | 0.692 | [-0.01538, 0.02316] |
| Q282: Respondent's Spouse - Occupational group = 销售 | -0.02065 | 0.00779 | -2.649 | 0.008 | [-0.03592, -0.00537] |
| Q282: Respondent's Spouse - Occupational group = 服务 | -0.01510 | 0.00859 | -1.757 | 0.079 | [-0.03194, 0.00174] |
| Q282: Respondent's Spouse - Occupational group = 半技术工人 | -0.02070 | 0.00799 | -2.589 | 0.010 | [-0.03637, -0.00503] |
| Q282: Respondent's Spouse - Occupational group = 无技术工人 | -0.01189 | 0.01071 | -1.111 | 0.267 | [-0.03288, 0.00909] |
| Q282: Respondent's Spouse - Occupational group = 农场工人 | -0.01191 | 0.01092 | -1.091 | 0.275 | [-0.03331, 0.00949] |
| Q282: Respondent's Spouse - Occupational group = 农场管理者 | 0.02348 | 0.01573 | 1.492 | 0.136 | [-0.00735, 0.05431] |
| Q282: Respondent's Spouse - Occupational group = Missing | -0.00428 | 0.01226 | -0.349 | 0.727 | [-0.02830, 0.01974] |
| Q283: Respondent's Father - Occupational group (when respondent was 14 years old) = 无工作 | -0.02252 | 0.00707 | -3.187 | 0.001 | [-0.03637, -0.00867] |
| Q283: Respondent's Father - Occupational group (when respondent was 14 years old) = 专业和技术群体 | -0.01882 | 0.00846 | -2.226 | 0.026 | [-0.03540, -0.00225] |
| Q283: Respondent's Father - Occupational group (when respondent was 14 years old) = 高级行政管理 | -0.01047 | 0.01295 | -0.808 | 0.419 | [-0.03586, 0.01492] |
| Q283: Respondent's Father - Occupational group (when respondent was 14 years old) = 文员、办事人员 | -0.02454 | 0.00913 | -2.686 | 0.007 | [-0.04244, -0.00663] |
| Q283: Respondent's Father - Occupational group (when respondent was 14 years old) = 销售 | -0.01166 | 0.01065 | -1.095 | 0.274 | [-0.03254, 0.00922] |
| Q283: Respondent's Father - Occupational group (when respondent was 14 years old) = 服务 | -0.00882 | 0.00944 | -0.934 | 0.350 | [-0.02733, 0.00969] |
| Q283: Respondent's Father - Occupational group (when respondent was 14 years old) = 技术工人 | -0.02373 | 0.00654 | -3.627 | <0.001 | [-0.03656, -0.01091] |
| Q283: Respondent's Father - Occupational group (when respondent was 14 years old) = 半技术工人 | -0.01298 | 0.00700 | -1.854 | 0.064 | [-0.02670, 0.00074] |
| Q283: Respondent's Father - Occupational group (when respondent was 14 years old) = 无技术工人 | -0.00646 | 0.00948 | -0.682 | 0.495 | [-0.02504, 0.01211] |
| Q283: Respondent's Father - Occupational group (when respondent was 14 years old) = 农场管理者 | -0.01687 | 0.00789 | -2.139 | 0.032 | [-0.03233, -0.00141] |
| Q283: Respondent's Father - Occupational group (when respondent was 14 years old) = Missing | -0.01988 | 0.00873 | -2.277 | 0.023 | [-0.03699, -0.00277] |
| Q284: Sector of employment = 政府和国有企事业单位 | 0.00467 | 0.00548 | 0.853 | 0.394 | [-0.00607, 0.01541] |
| Q284: Sector of employment = 民间非营利组织 | -0.00860 | 0.01801 | -0.477 | 0.633 | [-0.04390, 0.02670] |
| Q284: Sector of employment = Missing | 0.00800 | 0.00493 | 1.624 | 0.104 | [-0.00165, 0.01766] |
| Q285: Are you the chief wage earner in your house = 是 | 0.00200 | 0.00448 | 0.448 | 0.654 | [-0.00677, 0.01078] |
| Q285: Are you the chief wage earner in your house = Missing | 0.02373 | 0.02984 | 0.795 | 0.426 | [-0.03475, 0.08220] |
| Q286: Family savings during past year = 收入大于支出 | -0.01860 | 0.00399 | -4.661 | <0.001 | [-0.02642, -0.01078] |
| Q286: Family savings during past year = 支出大于收入，动用以前的积蓄 | 0.03234 | 0.00552 | 5.854 | <0.001 | [0.02151, 0.04316] |
| Q286: Family savings during past year = 支出大于收入，不但动用积蓄，还借了款 | 0.06282 | 0.00776 | 8.090 | <0.001 | [0.04760, 0.07803] |
| Q286: Family savings during past year = Missing | 0.01498 | 0.02121 | 0.706 | 0.480 | [-0.02660, 0.05656] |

**Table S27: Complete Grok paired-distance regression.** HC3 standard errors and 95% confidence intervals.

| Term | beta | SE | z | p | 95% CI |
|---|---|---|---|---|---|
| Intercept | 0.16753 | 0.02589 | 6.470 | <0.001 | [0.11678, 0.21828] |
| Q262: Age | -0.00103 | 0.00026 | -4.002 | <0.001 | [-0.00154, -0.00053] |
| Q270: Number of people in household | 0.00247 | 0.00166 | 1.486 | 0.137 | [-0.00079, 0.00572] |
| Q274: How many children do you have | 0.00213 | 0.00311 | 0.685 | 0.493 | [-0.00396, 0.00822] |
| Q287: Social class (subjective) | 0.01336 | 0.00348 | 3.841 | <0.001 | [0.00654, 0.02018] |
| Q288: Scale of incomes | -0.00363 | 0.00144 | -2.524 | 0.012 | [-0.00645, -0.00081] |
| Q260: Sex = 男 | 0.00923 | 0.00520 | 1.776 | 0.076 | [-0.00096, 0.01941] |
| Q271: Do you live with your parents = 与父母同住 | -0.02025 | 0.00647 | -3.130 | 0.002 | [-0.03294, -0.00757] |
| Q271: Do you live with your parents = 与配偶父母同住 | -0.01649 | 0.00776 | -2.124 | 0.034 | [-0.03170, -0.00128] |
| Q271: Do you live with your parents = 与父母和配偶父母同住 | -0.03590 | 0.01828 | -1.964 | 0.050 | [-0.07173, -0.00007] |
| Q271: Do you live with your parents = Missing | 0.00436 | 0.03011 | 0.145 | 0.885 | [-0.05466, 0.06338] |
| Q272: Language at home = 方言 | 0.01273 | 0.00521 | 2.442 | 0.015 | [0.00251, 0.02295] |
| Q272: Language at home = Missing | 0.01624 | 0.04080 | 0.398 | 0.691 | [-0.06373, 0.09620] |
| Q273: Marital status = 同居 | 0.03576 | 0.02520 | 1.419 | 0.156 | [-0.01362, 0.08515] |
| Q273: Marital status = 离异 | -0.00531 | 0.03238 | -0.164 | 0.870 | [-0.06877, 0.05816] |
| Q273: Marital status = 分居 | 0.11419 | 0.04712 | 2.423 | 0.015 | [0.02183, 0.20654] |
| Q273: Marital status = 丧偶 | -0.00675 | 0.03177 | -0.212 | 0.832 | [-0.06902, 0.05552] |
| Q273: Marital status = 单身 | 0.02033 | 0.02780 | 0.731 | 0.465 | [-0.03417, 0.07482] |
| Q273: Marital status = Missing | 0.01382 | 0.04168 | 0.332 | 0.740 | [-0.06788, 0.09552] |
| Q275: Highest educational level: Respondent [ISCED 2011] = 小学及以下 | 0.00615 | 0.00652 | 0.944 | 0.345 | [-0.00663, 0.01893] |
| Q275: Highest educational level: Respondent [ISCED 2011] = 高中及以上 | -0.01143 | 0.00618 | -1.848 | 0.065 | [-0.02355, 0.00069] |
| Q275: Highest educational level: Respondent [ISCED 2011] = Missing | 0.07626 | 0.04358 | 1.750 | 0.080 | [-0.00915, 0.16168] |
| Q276: Highest educational level: Respondent's Spouse [ISCED 2011] = 小学及以下 | -0.00057 | 0.00653 | -0.088 | 0.930 | [-0.01338, 0.01223] |
| Q276: Highest educational level: Respondent's Spouse [ISCED 2011] = 高中及以上 | 0.00699 | 0.00622 | 1.124 | 0.261 | [-0.00520, 0.01919] |
| Q276: Highest educational level: Respondent's Spouse [ISCED 2011] = Missing | 0.01335 | 0.02456 | 0.544 | 0.587 | [-0.03478, 0.06148] |
| Q277: Highest educational level: Respondent's Mother [ISCED 2011] = 小学及以下 | -0.01592 | 0.00710 | -2.241 | 0.025 | [-0.02984, -0.00199] |
| Q277: Highest educational level: Respondent's Mother [ISCED 2011] = 高中及以上 | -0.00750 | 0.00809 | -0.926 | 0.354 | [-0.02336, 0.00837] |
| Q277: Highest educational level: Respondent's Mother [ISCED 2011] = Missing | -0.01302 | 0.01326 | -0.982 | 0.326 | [-0.03901, 0.01296] |
| Q278: Highest educational level: Respondent's Father [ISCED 2011] = 小学及以下 | -0.00523 | 0.00759 | -0.689 | 0.491 | [-0.02011, 0.00965] |
| Q278: Highest educational level: Respondent's Father [ISCED 2011] = 高中及以上 | -0.00143 | 0.00972 | -0.147 | 0.883 | [-0.02049, 0.01763] |
| Q278: Highest educational level: Respondent's Father [ISCED 2011] = Missing | 0.00637 | 0.01447 | 0.440 | 0.660 | [-0.02199, 0.03474] |
| Q279: Employment status = 兼职 | 0.02530 | 0.01015 | 2.493 | 0.013 | [0.00541, 0.04518] |
| Q279: Employment status = 个体户 | 0.01979 | 0.01167 | 1.696 | 0.090 | [-0.00308, 0.04267] |
| Q279: Employment status = 退休 | 0.02541 | 0.00895 | 2.838 | 0.005 | [0.00786, 0.04295] |
| Q279: Employment status = 家庭主妇 | 0.01326 | 0.00762 | 1.740 | 0.082 | [-0.00167, 0.02819] |
| Q279: Employment status = 学生 | -0.03919 | 0.01355 | -2.892 | 0.004 | [-0.06575, -0.01263] |
| Q279: Employment status = 失业 | 0.02745 | 0.01190 | 2.308 | 0.021 | [0.00414, 0.05077] |
| Q279: Employment status = 其他 | 0.00961 | 0.01717 | 0.560 | 0.576 | [-0.02404, 0.04326] |
| Q279: Employment status = Missing | 0.03066 | 0.01186 | 2.585 | 0.010 | [0.00741, 0.05390] |
| Q280: Employment status - Respondent's Spouse = 兼职 | -0.00177 | 0.01244 | -0.142 | 0.887 | [-0.02615, 0.02262] |
| Q280: Employment status - Respondent's Spouse = 个体户 | -0.00129 | 0.01022 | -0.126 | 0.900 | [-0.02132, 0.01874] |
| Q280: Employment status - Respondent's Spouse = 退休 | -0.01098 | 0.00960 | -1.144 | 0.253 | [-0.02979, 0.00784] |
| Q280: Employment status - Respondent's Spouse = 家庭主妇 | -0.01144 | 0.01056 | -1.083 | 0.279 | [-0.03215, 0.00927] |
| Q280: Employment status - Respondent's Spouse = 学生 | -0.00785 | 0.01448 | -0.542 | 0.588 | [-0.03624, 0.02053] |
| Q280: Employment status - Respondent's Spouse = 失业 | 0.02325 | 0.01557 | 1.493 | 0.135 | [-0.00727, 0.05377] |
| Q280: Employment status - Respondent's Spouse = 其他 | -0.00062 | 0.01672 | -0.037 | 0.970 | [-0.03339, 0.03215] |
| Q280: Employment status - Respondent's Spouse = Missing | 0.01039 | 0.01031 | 1.008 | 0.313 | [-0.00981, 0.03060] |
| Q281: Respondent - Occupational group = 专业和技术群体 | -0.01515 | 0.01113 | -1.361 | 0.174 | [-0.03697, 0.00667] |
| Q281: Respondent - Occupational group = 高级行政管理 | -0.00802 | 0.01714 | -0.468 | 0.640 | [-0.04162, 0.02558] |
| Q281: Respondent - Occupational group = 文员、办事人员 | -0.00468 | 0.01110 | -0.422 | 0.673 | [-0.02643, 0.01707] |
| Q281: Respondent - Occupational group = 销售 | 0.00168 | 0.01042 | 0.161 | 0.872 | [-0.01875, 0.02211] |
| Q281: Respondent - Occupational group = 服务 | 0.01021 | 0.01105 | 0.924 | 0.355 | [-0.01144, 0.03186] |
| Q281: Respondent - Occupational group = 技术工人 | -0.00078 | 0.01032 | -0.076 | 0.939 | [-0.02102, 0.01945] |
| Q281: Respondent - Occupational group = 半技术工人 | -0.00600 | 0.01105 | -0.543 | 0.587 | [-0.02766, 0.01566] |
| Q281: Respondent - Occupational group = 无技术工人 | -0.00412 | 0.01298 | -0.317 | 0.751 | [-0.02957, 0.02132] |
| Q281: Respondent - Occupational group = 农场工人 | -0.02351 | 0.01174 | -2.002 | 0.045 | [-0.04653, -0.00050] |
| Q281: Respondent - Occupational group = 农场管理者 | -0.00773 | 0.01697 | -0.456 | 0.649 | [-0.04099, 0.02552] |
| Q281: Respondent - Occupational group = Missing | 0.01917 | 0.01352 | 1.417 | 0.156 | [-0.00734, 0.04567] |
| Q282: Respondent's Spouse - Occupational group = 无工作 | 0.00088 | 0.01095 | 0.081 | 0.936 | [-0.02059, 0.02235] |
| Q282: Respondent's Spouse - Occupational group = 专业和技术群体 | 0.00175 | 0.01020 | 0.172 | 0.864 | [-0.01823, 0.02173] |
| Q282: Respondent's Spouse - Occupational group = 高级行政管理 | -0.01155 | 0.01628 | -0.709 | 0.478 | [-0.04346, 0.02037] |

| Term | beta | SE | z | p | 95% CI |
|---|---|---|---|---|---|
| Q282: Respondent's Spouse - Occupational group = 文员、办事人员 | 0.00033 | 0.01014 | 0.033 | 0.974 | [-0.01954, 0.02021] |
| Q282: Respondent's Spouse - Occupational group = 销售 | -0.00338 | 0.00974 | -0.347 | 0.729 | [-0.02247, 0.01572] |
| Q282: Respondent's Spouse - Occupational group = 服务 | -0.01783 | 0.00969 | -1.840 | 0.066 | [-0.03682, 0.00117] |
| Q282: Respondent's Spouse - Occupational group = 半技术工人 | -0.01581 | 0.00895 | -1.766 | 0.077 | [-0.03336, 0.00173] |
| Q282: Respondent's Spouse - Occupational group = 无技术工人 | 0.00148 | 0.01114 | 0.133 | 0.895 | [-0.02036, 0.02331] |
| Q282: Respondent's Spouse - Occupational group = 农场工人 | -0.00352 | 0.01136 | -0.310 | 0.757 | [-0.02579, 0.01875] |
| Q282: Respondent's Spouse - Occupational group = 农场管理者 | 0.00448 | 0.01627 | 0.275 | 0.783 | [-0.02742, 0.03637] |
| Q282: Respondent's Spouse - Occupational group = Missing | -0.01732 | 0.01575 | -1.100 | 0.272 | [-0.04820, 0.01355] |
| Q283: Respondent's Father - Occupational group (when respondent was 14 years old) = 无工作 | -0.01861 | 0.00821 | -2.267 | 0.023 | [-0.03469, -0.00252] |
| Q283: Respondent's Father - Occupational group (when respondent was 14 years old) = 专业和技术群体 | -0.01925 | 0.00952 | -2.021 | 0.043 | [-0.03791, -0.00058] |
| Q283: Respondent's Father - Occupational group (when respondent was 14 years old) = 高级行政管理 | -0.00737 | 0.01456 | -0.506 | 0.613 | [-0.03591, 0.02117] |
| Q283: Respondent's Father - Occupational group (when respondent was 14 years old) = 文员、办事人员 | -0.01101 | 0.01034 | -1.064 | 0.287 | [-0.03128, 0.00926] |
| Q283: Respondent's Father - Occupational group (when respondent was 14 years old) = 销售 | -0.00051 | 0.01246 | -0.041 | 0.967 | [-0.02493, 0.02392] |
| Q283: Respondent's Father - Occupational group (when respondent was 14 years old) = 服务 | 0.00119 | 0.01324 | 0.090 | 0.928 | [-0.02476, 0.02715] |
| Q283: Respondent's Father - Occupational group (when respondent was 14 years old) = 技术工人 | -0.01422 | 0.00753 | -1.890 | 0.059 | [-0.02897, 0.00053] |
| Q283: Respondent's Father - Occupational group (when respondent was 14 years old) = 半技术工人 | -0.01130 | 0.00809 | -1.396 | 0.163 | [-0.02717, 0.00456] |
| Q283: Respondent's Father - Occupational group (when respondent was 14 years old) = 无技术工人 | -0.02639 | 0.01181 | -2.235 | 0.025 | [-0.04953, -0.00324] |
| Q283: Respondent's Father - Occupational group (when respondent was 14 years old) = 农场管理者 | 0.00446 | 0.00853 | 0.523 | 0.601 | [-0.01226, 0.02119] |
| Q283: Respondent's Father - Occupational group (when respondent was 14 years old) = Missing | -0.01350 | 0.01074 | -1.257 | 0.209 | [-0.03454, 0.00755] |
| Q284: Sector of employment = 政府和国有企事业单位 | -0.02724 | 0.00625 | -4.358 | <0.001 | [-0.03950, -0.01499] |
| Q284: Sector of employment = 民间非营利组织 | -0.00024 | 0.02360 | -0.010 | 0.992 | [-0.04649, 0.04602] |
| Q284: Sector of employment = Missing | 0.01476 | 0.00613 | 2.409 | 0.016 | [0.00275, 0.02677] |
| Q285: Are you the chief wage earner in your house = 是 | 0.00172 | 0.00515 | 0.333 | 0.739 | [-0.00838, 0.01182] |
| Q285: Are you the chief wage earner in your house = Missing | -0.00624 | 0.04196 | -0.149 | 0.882 | [-0.08847, 0.07600] |
| Q286: Family savings during past year = 收入大于支出 | -0.01419 | 0.00466 | -3.047 | 0.002 | [-0.02331, -0.00506] |
| Q286: Family savings during past year = 支出大于收入，动用以前的积蓄 | 0.00489 | 0.00643 | 0.761 | 0.447 | [-0.00771, 0.01749] |
| Q286: Family savings during past year = 支出大于收入，不但动用积蓄，还借了款 | 0.02700 | 0.00943 | 2.864 | 0.004 | [0.00852, 0.04547] |
| Q286: Family savings during past year = Missing | 0.00770 | 0.02705 | 0.285 | 0.776 | [-0.04531, 0.06072] |